\documentclass[
  reprint,
  prx,
  aps,
  amsmath,amssymb,
  superscriptaddress,
  longbibliography,
  floatfix,
]{revtex4-2}

\usepackage{graphicx}
\usepackage{amssymb,amsmath,amsthm,amsfonts}
\usepackage{bm}
\usepackage[inline]{enumitem}
\usepackage{tensor}
\usepackage[linktocpage]{hyperref}
\usepackage[caption=false]{subfig}
\usepackage[usenames,dvipsnames]{xcolor}
\usepackage{booktabs}
\usepackage{url}
\usepackage[normalem]{ulem}

\usepackage{xspace}
\usepackage{comment}
\usepackage{cancel}
\usepackage{multirow}

\def\fS{f_{S}}
\def\fB{f_{B}}
\def\rS{r_{S}}
\def\rB{r_{B}}
\def\lamCS{\lambda_{\rm CS}}

\def\d{{\partial}}
\def\B{\mathcal{B}}

\def\E{\mathcal{E}}

\def\H{{\cal H}}
\def\M{{\cal M}}
\def\W{$\mathcal{W}$}

\def\CE{{\cal C}_E}
\def\CB{{\cal C}_B}
\def\CLam{{\cal C}_\Lambda}
\def\CtA{{\cal C}_{A}}
\def\Cdet{{\cal C}_{\rm det}}
\def\hgam{\hat{\gamma}}
\def\tgam{\tilde{\gamma}}
\def\bgam{\bar{\gamma}}
\def\tA{\tilde{A}}
\def\bA{\bar{A}}
\def\tLam{\tilde{\Lambda}}
\def\tGam{\tilde{\Gamma}}
\def\hGam{\hat{\Gamma}}
\def\tE{\tilde{E}}
\def\Lie{{\cal L}}
\def\hD{\hat{D}}
\def\tD{\tilde{D}}

\newcommand{\TF}[1]{\left[#1\right]^{\mathrm{TF}}}

\NewDocumentCommand{\he}{o o}{%
  \hat{e}\IfValueT{#1}{^{(#1)}}\IfValueT{#2}{{}_{#2}}%
}
\NewDocumentCommand{\hu}{o o}{%
  \hat{e}\IfValueT{#1}{_{(#1)}}\IfValueT{#2}{{}^{#2}}%
}

\newcommand{\appropto}{\mathrel{\vcenter{
  \offinterlineskip\halign{\hfil$##$\cr
    \propto\cr\noalign{\kern2pt}\sim\cr\noalign{\kern-2pt}}}}}

\makeatletter
\def\l@subsubsection#1#2{}
\def\l@acknowledgements#1#2{}
\makeatother

\def\newacronym#1#2#3{\gdef#1{\gdef#1{#2\xspace}#3 (#2)\xspace}}
\newacronym{\bh}{BH}{black hole}
\def\bs#1{black string#1 (BS#1)\gdef\bs{BS}}
\def\bc#1{boundary condition#1 (BC#1)\gdef\bc{BC}}

\newcommand{\sapienza}{Dipartimento di Fisica, Sapienza Università di Roma, Piazzale Aldo Moro 5, 00185, Roma, Italy}
\newcommand{\infn}{INFN, Sezione di Roma, Piazzale Aldo Moro 2, 00185, Roma, Italy}

\newcommand{\centra}{CENTRA, Departamento de Física, Instituto Superior Técnico – IST, Universidade de Lisboa – UL, Avenida Rovisco Pais 1, 1049-001 Lisboa, Portugal}

\begin{document}

\title{
Nonlinear dynamics of black-hole microstates
}

\author{Alexandru Dima}
\email{alexandru.dima@uniroma1.it}
\affiliation{\sapienza}
\affiliation{\infn}

\author{Marco Melis}
\email{marco.melis@tecnico.lisboa.it}
\affiliation{\centra}

\author{Paolo Pani}
\email{paolo.pani@uniroma1.it}
\affiliation{\sapienza}
\affiliation{\infn}

\begin{abstract}
The fuzzball paradigm of string theory replaces the black-hole horizon with an ensemble of smooth, horizonless microstate geometries, accounting for the Bekenstein--Hawking entropy without singularities or information loss. For this picture to describe real black holes, microstates must not only share the charges of a black hole but also be dynamically viable---a question so far addressed only at the linear level.
We perform the first nonlinear evolutions of black-hole microstate geometries in supergravity, combining numerical-relativity simulations of five-dimensional solitons with new solutions and an analytic turning-point criterion for their stability.
All known non-supersymmetric solitons that share the charges of a black hole are unstable: their Kaluza--Klein bubble expands, migrates to a stable horizonless branch, or collapses into a black string, in some cases with universal growth rates and end states fixed by hidden dualities of the reduced theory. These fast, burst-like instabilities reveal the highly coherent nature of these states, which makes them poor models of long-lived black holes.
We then study axion-dressed topological stars in five-dimensional Einstein--Maxwell theory and show, through nonlinear evolutions, that they include the first non-supersymmetric microstate geometries that share the conserved charges of a black string and are radially stable. When ultracompact, they ring down with long-lived modes and echoes. Their Chern--Simons counterpart in minimal supergravity is analytical and lies just outside the black-string region.
Unstable microstates emit strong monopolar scalar bursts, forbidden in General Relativity, which source a breathing-mode gravitational-wave signal potentially observable by current and future detectors. These results open a new frontier for numerical relativity in supergravity, from stability surveys of microstates to their binary coalescence.
\end{abstract}

\maketitle

\tableofcontents

\section{Introduction}
\label{sec:intro}
Black holes (BHs) are at once the simplest macroscopic objects in General Relativity and the sharpest probes of its limits. Classically, a stationary BH is fully specified by a handful of charges. Semiclassically, it carries an enormous Bekenstein--Hawking entropy, proportional to its horizon area~\cite{Bekenstein:1973ur,Hawking:1975vcx}, and it evaporates thermally. If the horizon is featureless, evaporation appears to destroy the information that fell in, giving rise to Hawking's information-loss paradox~\cite{Hawking:1976ra,Mathur:2009hf,Almheiri:2012rt}. Any consistent quantum theory of gravity must therefore say which microscopic degrees of freedom the entropy counts and where they reside. At the same time, gravitational-wave observations now test BHs near their horizons with increasing precision~\cite{LIGOScientific:2025epi,LIGOScientific:2025wao,Berti:2025hly}, and future detectors and very-long-baseline imaging will sharpen these tests further~\cite{LISA:2024hlh,ET:2025xjr,Ayzenberg:2023hfw,Cardoso:2019rvt}.

String theory gives a concrete answer to the entropy problem. For supersymmetric BHs, the microstates can be counted exactly with D-branes, and the count reproduces the BH entropy~\cite{Strominger:1996sh}. The fuzzball proposal~\cite{Lunin:2001jy,Mathur:2005zp,Bena:2022rna} goes further. In the regime where gravity is strong, individual microstates are described by smooth, horizonless geometries with the same mass and charges as the BH, and the classical BH emerges only as a coarse-grained description of the ensemble~\cite{Mathur:2009hf,Bena:2022ldq}. Since no horizon forms, information is not lost. Since the geometries are regular, the curvature singularity is resolved. Extra dimensions are essential to this construction. What prevents the horizon-scale structure from collapsing is topology: compact directions shrink smoothly to zero size and form ``bubbles'', which are held up by fluxes of the gauge fields~\cite{Gibbons:2013tqa,Bena:2007kg,Bena:2025pcy}. After reduction to four dimensions, the smooth cap appears as a curvature singularity dressed with Kaluza--Klein scalars and vectors~\cite{Dima:2024cok,Dima:2025zot}. A faithful dynamical study must therefore be done in the higher-dimensional theory.

Large families of microstate geometries have been constructed in supergravity~\cite{Bena:2005va,Bena:2007kg,Bena:2016ypk,Warner:2019jll,Bena:2025pcy}, most of them supersymmetric and extremal. More recently, the program has been extended to non-extremal and even neutral configurations~\cite{Bah:2020ogh,Bah:2020pdz,Bah:2021owp,Bah:2022yji,Bah:2023ows,Heidmann:2021cms,Chakraborty:2025ger}, which are the ones relevant for astrophysical BHs. The simplest examples live in five dimensions, with one compact circle that closes off at a bubble. Topological stars (TSs) are held up by a magnetic flux through the bubble~\cite{Bah:2020ogh,Bah:2020pdz}. $\mathcal{W}$-solitons are held up by a Wilson line along the circle, possibly combined with a Kaluza--Klein monopole and electromagnetic fluxes, and include a configuration that is neutral in four dimensions~\cite{Chakraborty:2025ger,Dima:2025tjz}. Both families are spherically symmetric and translation invariant along the circle.

For such geometries to describe BHs, two requirements must be met simultaneously. A microstate must share the conserved charges of a BH, and it must be dynamically viable, i.e., stable, or at least long-lived on astrophysical timescales. Neither requirement is trivial. Horizonless ultracompact objects can have stable light rings and long-lived trapped modes, which have long been suspected to trigger nonlinear instabilities~\cite{Keir:2014oka,Cardoso:2014sna}. Compact extra dimensions bring instabilities of their own: the Kaluza--Klein vacuum can decay through a bubble of nothing~\cite{Witten:1981gj}, and black strings are subject to the Gregory--Laflamme instability~\cite{Gregory:1993vy}. So far, the dynamics of microstate geometries has been studied mostly perturbatively~\cite{Ikeda:2021uvc,Bianchi:2022qph,Bah:2021irr,Heidmann:2023ojf,Bianchi:2023sfs,Cipriani:2024ygw,Bena:2024hoh,Dima:2024cok,Dima:2025zot,Dima:2025tjz,Tyukov:2017uig,Bena:2020iyw,Martinec:2020cml,Bena:2020yii,Chakrabarty:2021sff,Heidmann:2025yzd}. 
These studies established the linear stability of TSs only in part of their parameter space~\cite{Bah:2021irr,Dima:2024cok,Dima:2025zot}, while the radial stability of the general neutral $\mathcal{W}$-soliton family and of charged $\mathcal{W}$-solitons has not been studied, beyond test fields~\cite{Dima:2025tjz}. In the case of TSs, the solutions that share the charges of a black string turn out to be unstable. Moreover, linear analysis cannot decide what an unstable microstate turns into, nor whether a linearly stable one survives finite perturbations. Nor can it tell whether non-supersymmetric solitons that are both stable and BH-like exist at all. Answering these questions requires a systematic study of the dynamics, at both the linear and the nonlinear level, and an exploration of the space of solutions beyond the known families.

Numerical relativity has made such questions tractable for BHs. Since the first binary-BH evolutions~\cite{Pretorius:2005gq,Campanelli:2005dd,Baker:2005vv}, it has been extended to higher dimensions~\cite{Zilhao:2010sr,Cardoso:2014uka}, where it settled the nonlinear fate of black strings and black rings~\cite{Lehner:2010pn,Figueras:2015hkb}, to gravity with scalar and gauge fields~\cite{Hirschmann:2017psw,Tomie:2026bcq,Bozzola:2020mjx}, and to horizonless compact objects such as boson stars~\cite{Palenzuela:2007dm,Palenzuela:2017kcg,Siemonsen:2020hcg,Bezares:2022obu,Siemonsen:2024snb,Siemonsen:2025fne,Siemonsen:2025ucx}. Nonlinear evolutions of Kaluza--Klein bubbles supported by a Wilson line were performed two or even three decades ago~\cite{Corley:1994mc,Sarbach:2003dz,Sarbach:2004rm}, revealing their collapse to black strings and critical behavior. These spacetimes were not interpreted as BH microstates, however. Other solitons, such as magnetically supported TSs, charged $\mathcal{W}$-solitons, and the novel stable microstate solutions constructed here, have never been evolved nonlinearly, and in several cases not even their linear radial stability was known.

In this work, we perform a broad analysis of the linear and nonlinear dynamics of BH microstate geometries in five dimensions. We write the field equations in Baumgarte--Shapiro--Shibata--Nakamura (BSSN) form~\cite{Shibata:1995we,Baumgarte:1998te} and impose $SO(3)\times U(1)$ symmetry, which reduces the problem to $1+1$ dimensions while keeping the full five-dimensional geometry smooth at the bubble. We combine these evolutions with the construction of new solutions and with an analytic criterion, based on turning points, that suggests their radial stability. Our main results are the following:
\begin{enumerate}[label=(\roman*),leftmargin=*]
    \item \emph{Nonlinear stability of TSs.} 
    TSs within their stability window are stable against finite-amplitude perturbations. Their response features the long-lived quasinormal modes and echoes~\cite{Cardoso:2016rao,Cardoso:2016oxy,Cardoso:2017cqb,Cardoso:2019rvt,Abedi:2020ujo,Maggio:2020jml} predicted by linear theory~\cite{Heidmann:2023ojf,Bianchi:2023sfs,Dima:2024cok,Dima:2025zot}.
    \item \emph{Fate of unstable bubbles.} Outside this window, the Kaluza--Klein bubble either expands without bound, as in Witten's bubble of nothing~\cite{Witten:1981gj}, or shrinks. A shrinking bubble collapses into a black string or migrates to the stable branch. In the case of migration, the end state and the radiated mass are fixed analytically by conservation of the magnetic charge and compactification radius.
    \item \emph{Instability and universality of $\mathcal{W}$-solitons.} We establish, at the linear and nonlinear level, the radial instability of the whole family of (neutral and charged) $\mathcal{W}$-solitons, including the member with exactly the charges of the Schwarzschild black string.  We show that not only the instability timescale but also the end state and the radiated energy are universal, because hidden dualities of the reduced theory map the whole family onto reference solitons, the static Kaluza--Klein bubble and the Taub-bolt soliton~\cite{Page:1978tb,Gibbons:1979xm}. These smooth horizonless geometries thus dynamically develop the very horizon they were built to avoid.
    \item \emph{New stable microstates.} We construct a new family of \emph{axionic TSs}, supported by both a magnetic flux and a Wilson line, which interpolates between TSs and neutral $\mathcal{W}$-solitons (see also~\cite{Bah:talk2026,Bah_InPrep}). In five-dimensional Einstein--Maxwell theory, part of this family is \emph{both} stable against radial perturbations and shares the conserved charges of a black string. We determine their stability both linearly, through a turning-point analysis of the full family, and nonlinearly, through numerical evolutions. To our knowledge, these are the first non-supersymmetric microstate geometries with both these remarkable properties.
    \item \emph{Radiation and observability.} Unlike in four-dimensional General Relativity, the nonlinear dynamics generates strong monopolar bursts of scalar radiation, carrying up to $\approx23\%$ of the mass. These bursts source a breathing-mode gravitational-wave signal, which we estimate to be potentially observable by current and future detectors.
\end{enumerate}

Taken together, these results show that nonlinear evolution can decide which microstate geometries are dynamically viable, identify their end states, and predict the radiation they emit. 
They also show that being smooth and sharing the charges of a BH is not enough for a microstate geometry to be a viable model of a long-lived BH, and that viability depends on the theory in which the microstate is embedded. Finally, they show that the collapse of an unstable horizonless object need not form a horizon: when enough structure supports the bubble, the geometry reorganizes into another horizonless configuration.

This work is a first step. The same framework can be applied to rotating and multi-bubble microstates, and extended beyond spherical symmetry toward collisions and binary coalescences of microstate geometries. Such simulations would provide first-principles gravitational-wave predictions for a quantum-gravity model of BHs, which current and future detectors could test~\cite{Mayerson:2020tpn,Cardoso:2019rvt,Barausse:2020rsu,Maggio:2021ans,Bambi:2025wjx}.

The rest of the paper is organized as follows. In Sec.~\ref{sec:methods}, we review the solitons, construct the axionic TSs, introduce the turning-point criterion, and present our $SO(3)\times U(1)$-reduced BSSN formulation and numerical framework. Section~\ref{sec:results} contains our results: the nonlinear stability and ringdown of TSs, the expansion, collapse and migration of unstable bubbles, the universal instability of $\mathcal{W}$-solitons (Sec.~\ref{sec:Wsol}), the nonlinear stability of axionic TSs (Sec.~\ref{sec:axionTS}), and the emitted radiation. In Sec.~\ref{sec:discussion}, we discuss the implications for the fuzzball program and outline future directions. %
The supergravity axionic TSs are constructed analytically in Appendix~\ref{app:axTS_sugra}. The BSSN formulation and the details of our numerical implementation are given in Appendices~\ref{app:BSSN} and~\ref{app:numerics}, respectively. Appendix~\ref{app:Wsol_linear} derives the linear perturbation equations of neutral and charged $\mathcal{W}$-solitons, from which we obtain their growth rates.

We adopt geometrized units $G_4=c=1$, where $G_4$ is the four-dimensional Newton constant. 
We use lowercase Latin letters from the beginning of the alphabet, $a,b,c,\ldots=0,\ldots,4$, for five-dimensional spacetime indices, and lowercase letters from the middle of the alphabet, $i,j,k,\ldots=1,\ldots,4$, for spatial indices in a coordinate basis. The same letters in round brackets $(i),(j),(k),\ldots$ denote spatial indices in the non-coordinate (orthonormal) frame introduced in Sec.~\ref{sec:BSSN}.

\section{Theoretical and numerical framework}
\label{sec:methods}
We consider a truncation of $\mathcal{N}=2$ five-dimensional supergravity to minimal supergravity. This is Einstein--Maxwell gravity with a single $U(1)$ gauge field and a Chern--Simons term, and it arises from the compactification of M-theory on a rigid six-dimensional torus. The action is 
\begin{align}
    \mathcal{S}=\frac{1}{16\pi G_5}\int d^5x\,\sqrt{-g} \Big[& R_5-\frac{3}{4}F_{ab}F^{ab} \nonumber\\
    &+\frac{\lamCS}{4}\,\epsilon^{abcde}F_{ab}F_{cd}A_e\Big]\,,
    \label{eq:D5EMCS_action}
\end{align}
where $G_5$ is the five-dimensional Newton constant, $F=dA$ is the field strength of the gauge field $A$, and $R_5$ is the Ricci scalar. In minimal supergravity, the Chern--Simons topological term, $A\wedge F\wedge F$, features a coupling $\lamCS=-1$. The Levi-Civita tensor, $\epsilon^{abcde}$, is defined according to the convention $\epsilon^{01234}=-1/\sqrt{-g}$ in coordinates $(t,r,\theta,\phi,w)$.
To perturb the solutions, we either slightly deform the bubble or add a minimally coupled scalar field $\xi$ with action $\mathcal{S}_\xi=-\frac{1}{32\pi G_5}\int d^5x\sqrt{-g}\,g^{ab}\partial_a\xi\,\partial_b\xi$~\footnote{Notice that, for convenience, we normalized the scalar field consistently with the Einstein and Maxwell sectors of the theory.}. The field equations are
\begin{align}
    G_{ab}=\frac{3}{2}\left(F_{ac}F_{b}{}^{c}-\frac{1}{4}g_{ab}F_{cd}F^{cd}\right)&+\frac{1}{2}\,T^{(\xi)}_{ab}\,,\label{eq:D5EMCS_fieldeqs_einstein}\\
    \nabla_b F^{ba}+\frac{\lamCS}{4}\epsilon^{abcde}F_{bc}F_{de}&= 0\,,\label{eq:D5EMCS_fieldeqs_maxwell}\\
    \Box\xi&=0\,,\label{eq:D5EMCS_fieldeqs_scalar}
\end{align}
with $T^{(\xi)}_{ab}=\partial_a\xi\partial_b\xi-\frac{1}{2}g_{ab}(\partial\xi)^2$.
The extra direction is compactified on a circle of radius $R_w$, so that the spacetime asymptotically approaches $\mathbb{R}^{1,3}\times S^1$, and the four-dimensional Newton constant is $G_4=G_5/(2\pi R_w)$.

\begin{table*}[t]
\centering
\includegraphics[width=\textwidth]{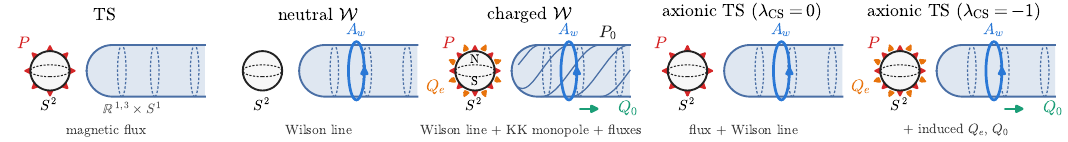}\\[4pt]
\small
\setlength{\tabcolsep}{5pt}
\renewcommand{\arraystretch}{1.2}
\begin{tabular}{lccccc}
\hline\hline
Family & Charges & Theory & Analytic & Stable branch & Stable + black-string charges \\
\hline
TS                            & $M,P$           & both  & yes             & $\rB<2\rS$    & no \\
neutral $\mathcal{W}$-soliton & $M$             & both  & yes             & none          & no \\
charged $\mathcal{W}$-soliton & $M,P_0,P,Q_e,Q_0$ & sugra & yes             & only extremal & no \\
axionic TS ($\lamCS=0$)       & $M,P$           & EM    & no              & yes           & yes \\
axionic TS ($\lamCS=-1$)      & $M,P,Q_e,Q_0$     & sugra & yes$^{\dagger}$ & yes           & no \\
\hline\hline
\end{tabular}
\caption{Static, spherically symmetric solitons considered in this work. Top: schematic view of each family. The compact circle closes off smoothly at the bubble, where a finite two-sphere remains; arrows and loops indicate the fields supporting the bubble. Bottom: main properties. ``Theory'' indicates whether the solution exists in Einstein--Maxwell theory (EM, $\lamCS=0$), in minimal supergravity (sugra, $\lamCS=-1$), or in both, which happens when $F\wedge F=0$, so that the Chern--Simons term plays no role. Stability refers to radial perturbations with zero Kaluza--Klein momentum. The last column indicates whether stable solitons with the same conserved charges as a black string exist. $^{\dagger}$See Appendix~\ref{app:axTS_sugra}.}
\label{tab:solitons}
\end{table*}

\subsection{Smooth horizonless solitons in five dimensions}
\label{sec:solitons}
The theory~\eqref{eq:D5EMCS_action} admits smooth, horizonless, static solitons with the same asymptotic mass and charges as black strings~\cite{Bah:2020ogh,Bah:2020pdz,Chakraborty:2025ger}. In all of them, the horizon is replaced by a Kaluza--Klein bubble: a locus where the compact circle smoothly shrinks to zero size, so that the spacetime ends there without a singularity. Such a bubble would normally collapse. Here it is held up by the gauge field, either through a magnetic flux threading it or through a Wilson line wrapping the circle. These solitons therefore realize, in the simplest setting, the topological mechanism underlying microstate geometries in string theory~\cite{Gibbons:2013tqa,Bena:2025pcy}.

We use coordinates $(t,r,\theta,\phi,w)$, with $w\sim w+2\pi R_w$. All solitons considered here are static (or stationary in the charged \W-soliton case) and invariant under $SO(3)\times U(1)$, i.e., rotations of the two-sphere and translations along $w$, a symmetry preserved by the reduced evolution equations of Sec.~\ref{sec:BSSN}. We describe each family in the same way:
\begin{enumerate*}[label=(\roman*)]
\item the fields;
\item the location ${\rB}$ of the bubble and its areal radius $R_b$;
\item the regularity condition, which ensures that the $(r,w)$ plane is locally a smooth $\mathbb{R}^2$ (or an $\mathbb{R}^2/\mathbb{Z}_k$ orbifold) at the bubble and fixes $R_w$ in terms of the parameters;
\item the conserved charges, read off at large distance.
\end{enumerate*}
In every case, the black object with the same conserved charges is a five-dimensional black string, i.e., a horizon with $S^2\times S^1$ topology extended along $w$. The five families and their main properties are summarized in Table~\ref{tab:solitons}.

\subsubsection{Topological stars and ${\cal W}$-solitons}\label{subsec:TS-Wsol}
\paragraph*{Topological stars.}
The TS solution reads~\cite{Bah:2020ogh,Bah:2020pdz}
\begin{align}
    ds^2&=-\fS\,dt^2+\fB\,dw^2+\frac{dr^2}{\fB\fS}+r^2d\Omega_2^2\,,\label{eq:TS_metric}\\
    A&=-\sqrt{\rB\rS}\,\cos\theta\,d\phi\,,\label{eq:TS_gauge}
\end{align}
where $r$ is the areal radius and we defined
\begin{equation}
    \fS=1-\frac{\rS}{r}\,,\qquad \fB=1-\frac{\rB}{r}\,.
\end{equation}
For $\rB>\rS$, the circle shrinks at $r=\rB$, with $R_b=\rB$, and the bubble is threaded by magnetic flux. Regularity requires
\begin{equation}
    k R_w=\frac{2\rB}{\sqrt{1-\rS/\rB}}\,,\qquad k\in\mathbb{N}\,,
    \label{eq:TS_regularity}
\end{equation}
which gives a smooth geometry for $k=1$ and a $\mathbb{Z}_k$ orbifold otherwise~\cite{Bah:2020ogh,Bah:2020pdz}. The conserved charges (mass and magnetic charge) are
\begin{equation}
    M=\frac{2\rS+\rB}{4}\,,\qquad P=\sqrt{\rS\rB}\,.
    \label{eq:TS_charges}
\end{equation}
For $\rB\leq\rS$, Eqs.~\eqref{eq:TS_metric}--\eqref{eq:TS_gauge} instead describe a magnetized black string with a horizon at $r=\rS$. Its charge-to-mass ratio is bounded by $P/M\leq4/3$, whereas TSs reach $P/M=\sqrt2$ at $\rB=2\rS$. Following Refs.~\cite{Bah:2020ogh,Dima:2024cok}, we call TSs with $\rB/\rS>3/2$ first kind and those with $1<\rB/\rS<3/2$ second kind. Second-kind TSs have a pair of photon spheres, a stable one and an unstable one, and hence long-lived trapped modes~\cite{Heidmann:2023ojf,Bianchi:2023sfs,Dima:2024cok}. TSs with $\rB/\rS>2$ are unstable to radial perturbations through the bubble counterpart of the Gregory--Laflamme instability~\cite{Gregory:1993vy,Bah:2021irr,Dima:2024cok}. In the limit $\rS\to0$, the TS reduces to the static Kaluza--Klein bubble~\cite{Witten:1981gj}, which is unstable.

\paragraph*{Neutral $\mathcal{W}$-solitons.}
The neutral $\mathcal{W}$-solitons are supported by a Wilson line rather than by a flux~\cite{Chakraborty:2025ger,Dima:2025tjz}:
\begin{align}
    ds^2&=-\fS\,dt^2+\frac{\fB}{\fS^{2}}\,dw^2+\frac{\fS}{\fB}\,dr^2+r^2\fS\,d\Omega_2^2\,,\label{eq:WS_metric}\\
    A&=\frac{\sqrt{\rS(\rB-\rS)}}{r\,\fS}\,dw\,,\label{eq:WS_neutral}
\end{align}
with $0\leq\rS<\rB$~\footnote{Equations~\eqref{eq:WS_metric}--\eqref{eq:WS_neutral} generalize the neutral solution of Refs.~\cite{Chakraborty:2025ger,Dima:2025tjz}, which corresponds to $\rB=2\rS$. The general family is contained in the class of electrically supported bubbles of Ref.~\cite{Sarbach:2004rm}.}. Note that here $r$ is not the areal radius, which is $r\sqrt{\fS}$. The gauge field plays the role of an axion in the four-dimensional reduction~\cite{Dima:2025tjz}. The circle shrinks at $r=\rB$, with $R_b=\sqrt{\rB(\rB-\rS)}$. Regularity requires
\begin{equation}
    k R_w=2\rB\left(1-\frac{\rS}{\rB}\right)^{3/2}\,,\qquad k\in\mathbb{N}\,.
    \label{eq:WS_regularity}
\end{equation}
The only conserved charge is the mass, $M=\rB/4$. Since $g_{ww}=1+(2\rS-\rB)/r+\mathcal{O}(r^{-2})$, the solution generically also carries a (non-conserved) Kaluza--Klein scalar charge. The black object with the same conserved charges is the Schwarzschild black string. The family contains two notable members: (i)~For $\rS=0$, the axion vanishes and we recover the static Kaluza--Klein bubble; (ii)~For $\rB=2\rS$, the scalar charge vanishes and we recover the neutral $\mathcal{W}$-soliton of Refs.~\cite{Chakraborty:2025ger,Dima:2025tjz}. Its exterior agrees with Schwarzschild up to $\mathcal{O}(M^2/r^2)$ corrections.

Unlike smooth TSs, for which Eq.~\eqref{eq:TS_regularity} implies $\rB\leq R_w/2$, neutral $\mathcal{W}$-solitons can be parametrically larger than the compact dimension even when smooth ($k=1$). For $\rS\to\rB$, one finds $M=R_w/[8(1-\rS/\rB)^{3/2}]\gg R_w$. As we discuss in Sec.~\ref{sec:Wsol}, the whole family is related to the static Kaluza--Klein bubble by a duality of the reduced theory, and it is therefore unstable.

\paragraph*{Charged $\mathcal{W}$-solitons.}
Within this family, the charges are accompanied by a Kaluza--Klein monopole and activate the Chern--Simons term. Restricting the eight-charge solutions of Ref.~\cite{Chakraborty:2025ger} to minimal supergravity, by setting all their rotation angles equal to $\alpha$, we obtain the family
\begin{align}
    ds^2&=H\left(-dt^2+\frac{dr^2+\Sigma\,d\Omega_2^2}{\Delta}\right)\nonumber\\
    &+\frac{\Delta}{H^2}\left(dw+P_0\cos\theta\,d\phi+\varpi\,dt\right)^2,\nonumber\\
    A&=A_w\left(dw+P_0\cos\theta\,d\phi+\varpi\,dt\right)+A_t\,dt-P\cos\theta\,d\phi\,,\label{eq:WS_charged_gen}
\end{align}
with $\Delta=1-\frac{4(Mr-Q^2)}{r^2-2Q^2}$, $\Sigma=r^2-4Mr+2Q^2$, and 
\begin{align}
     A_t&=\frac{\sqrt{2}Q(r-2M)\sin\alpha\sin2\alpha}{r^2-2Q^2}\,,\nonumber \\
    A_w&=\frac{2(Mr-Q^2)\sin2\alpha}{r(r-2M)+2(Mr-Q^2)\cos2\alpha}
    \,,\nonumber\\
    \varpi&=\frac{2\sqrt{2}Q(r-2M)\sin^3\alpha}{r^2-2Q^2}\,,\nonumber\\
    H&=1-\frac{4(Mr-Q^2)\sin^2\alpha}{r^2-2Q^2}\,.\nonumber
\end{align}
The circle shrinks at the largest root of $\Delta=(r-r_+)(r-r_-)/(r^2-2Q^2)$, with $r_\pm=2M\pm\sqrt{2(2M^2-Q^2)}$, so that ${\rB}=r_+$ and the family exists for $|Q|\leq\sqrt2M$. The areal radius of the bubble is $R_b=2\cos\alpha\sqrt{M{\rB}-Q^2}$, which reduces to $R_b=4M\cos\alpha$ for $Q=0$ and vanishes at extremality. Regularity, together with the quantization of the monopole charge, requires~\cite{Chakraborty:2025ger}
\begin{equation}
    kR_w=2{\rB}\cos^3\alpha\,,\quad P_0=\frac{N_0}{2}R_w\,,\quad (k,N_0)\in\mathbb{N}\times\mathbb{Z}\,.
\end{equation}
The conserved charges are the mass $M$ and four charges $(P_0,\,P,\,Q_e,\,Q_0)= 2\sqrt{2}\,Q\,(\cos^3\alpha,\,\cos^2\alpha\sin\alpha,\,\cos\alpha\sin^2\alpha,\,\sin^3\alpha)$,
respectively Kaluza--Klein monopole, magnetic, electric and Kaluza--Klein momentum charges. This pattern is a compact duality rotation of a pure Kaluza--Klein monopole charge. For $\alpha=\pi/4$ all charges are equal in magnitude, and we recover the charged $\mathcal{W}$-soliton of Ref.~\cite{Chakraborty:2025ger}, with the same charges as a non-extremal charged black string. For $Q\to0$ at fixed $\alpha$, one recovers the neutral family~\eqref{eq:WS_metric}--\eqref{eq:WS_neutral}. At extremality, $|Q|=\sqrt2M$, the bolt degenerates into a Gibbons--Hawking center~\cite{Gibbons:1978tef}, and the solution becomes supersymmetric~\cite{Gauntlett:2002nw,Bena:2007kg,Chakraborty:2025ger}.

\begin{figure}[t]
  \centering
  \includegraphics[width=1.05\columnwidth]{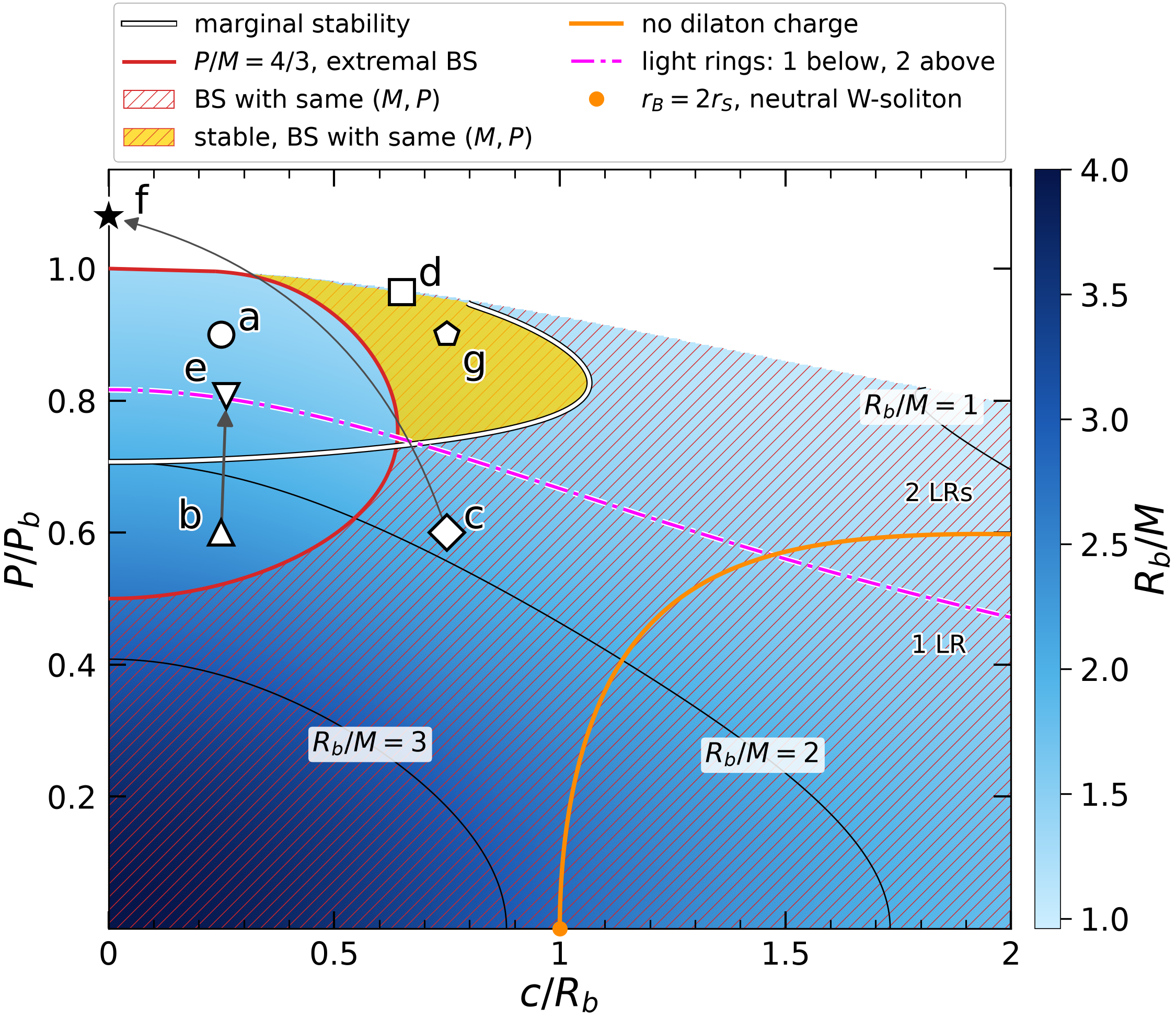}
  \caption{Stable black-hole microstates. Axionic TSs in five-dimensional Einstein--Maxwell theory at fixed $R_w$, as a function of the normalized axion charge $c/R_b$ and magnetic charge $P/P_b$, with color showing $R_b/M$. The family interpolates between TSs ($c=0$) and neutral $\mathcal{W}$-solitons ($P=0$); no regular solutions exist in the white region. Solitons in the region enclosed by the turning-point curve (white double line) are stable. Those outside the red curve ($P/M<4/3$, hatched) share the conserved charges of a magnetized black string. In the yellow region, both conditions hold: these are the first non-supersymmetric microstate geometries that are both stable and black-hole-like. The magenta line separates solutions with one light ring (below) from those with two (above), and the orange curve has vanishing dilaton charge. 
  Markers are evolved in Sec.~\ref{sec:axionTS}: (a), (d) and (g) remain stable, (b) migrates to (e), and (c) collapses to the magnetized black string (f).}
  \label{fig:axionTS_map}
\end{figure}

\subsubsection{New axionic topological stars}
TSs and neutral $\mathcal{W}$-solitons are supported by different ingredients: a magnetic flux and a Wilson line, respectively. We now construct a family in which both are present\footnote{
Solutions in this family were independently constructed by Bah~\cite{Bah:talk2026} in the context of $\mathrm{spin}^c$ structures on bubbling geometries~\cite{Bah_InPrep}. Here we focus on their charges relative to black strings, their radial stability and their nonlinear dynamics.
}. 
We consider the ansatz
\begin{align}
    ds^2&=-T(r)\,dt^2+S(r)\,dw^2+\frac{dr^2}{S(r)N(r)}+r^2d\Omega_2^2\,,\label{eq:axTS_metric}\\
    A&=-P\cos\theta\,d\phi+a(r)\,dw\,,\label{eq:axTS_gauge}
\end{align}
where $r$ is the areal radius. The circle shrinks at $r={{R_b}}$, where $S({{R_b}})=0$ while $T$, $N$ and $S'$ remain finite and positive. The ansatz contains TSs ($a'=0$) and neutral $\mathcal{W}$-solitons ($P=0$) as special cases.

For this field content, $F\wedge F\propto F_{\theta\phi}F_{rw}\neq0$, so, unlike for TSs and neutral $\mathcal{W}$-solitons, the Chern--Simons term is active even in spherical symmetry. The $t$ component of Eq.~\eqref{eq:D5EMCS_fieldeqs_maxwell} acquires a source $\propto\lamCS P\,a'$, which induces an electric field. Integrating from the bubble, where the electric flux vanishes because the circle shrinks, gives an electric charge $Q_e\propto\lamCS P\,\Delta a$, where $\Delta a\equiv a(\infty)-a({{R_b}})$ is the Wilson line, $\oint_{S^1}A=2\pi R_w\Delta a$. The crossed fields $F_{tr}F_{rw}$ then source a $g_{tw}$ component carrying Kaluza--Klein momentum. We therefore treat the two theories separately.

\emph{Einstein--Maxwell ($\lamCS=0$).} The ansatz~\eqref{eq:axTS_metric}--\eqref{eq:axTS_gauge} is consistent, and Maxwell's equations reduce to the first integral
\begin{equation}
    r^2\sqrt{TN}\,a'=c\,,
    \label{eq:axTS_firstintegral}
\end{equation}
where $c$ is the axionic charge. Eliminating $a'$, the Einstein equations give two second-order equations,
\begin{align}
    &2rNT\,T''-rN\,T'^2+rT\,N'T'+4T^2N'=0\,,
    \label{eq:axTS_T}\\
    &2r^4NT\,S''+r^4\left(TN'-NT'\right)S'\nonumber\\
    &+4r^3\left(NT\,S'-NS\,T'+ST\,N'\right)+6c^2=0\,,
    \label{eq:axTS_S}
\end{align}
and the Hamiltonian constraint
\begin{equation}
    \frac{1}{r^2}+\frac{T'}{rT}+\frac{S'}{rS}+\frac{S'T'}{4ST}+\frac{3P^2}{4NSr^4}-\frac{1}{NSr^2}-\frac{3c^2}{4NSTr^4}=0\,.
    \label{eq:axTS_constraint}
\end{equation}
Regularity at the bubble, together with Eq.~\eqref{eq:axTS_constraint}, requires
\begin{align}
    {{R_b}}^3N_bS_b'&={{R_b}}^2-P^2+\frac{c^2}{2T_b}\,,\label{eq:axTS_bubble0}\\
    {{R_b}}^3N_bS_b'\left(4+\frac{{{R_b}}T_b'}{T_b}\right)&=4{{R_b}}^2-3P^2+\frac{3c^2}{T_b}\,,
    \label{eq:axTS_bubble}
\end{align}
which fix $S_b'$ and $T_b'$; the subscript $b$ denotes evaluation at ${{R_b}}$. Up to rescalings of $t$ and $w$, the free parameters are therefore $({{R_b}},P,c)$, subject to ${{R_b}}^2-P^2+c^2/(2T_b)>0$.

No closed-form solution is known, so we integrate these equations numerically. We set $T_b=1$, start at $r={{R_b}}(1+\varepsilon)$, $\varepsilon\ll1$, with a second-order Frobenius expansion satisfying Eq.~\eqref{eq:axTS_bubble}, and integrate outward with a high-order adaptive Runge--Kutta scheme up to $r\sim10^5{{R_b}}$. Profiles in which $T$ or $S$ vanishes at $r>{{R_b}}$ are discarded, since this signals a horizon or a singularity. Regular profiles approach $\mathbb{R}^{1,3}\times S^1$, with $SN\to1$ as required by Eq.~\eqref{eq:axTS_constraint}. We then rescale $t$ and $w$ so that $T,S\to1$ as $r\to\infty$, fix the gauge $a({{R_b}})=0$, and extract:
\begin{itemize}
    \item the mass $M=(2c_t+c_w)/4$, from the large-$r$ expansion $T\simeq1-c_t/r$ and $S\simeq1-c_w/r$;
    \item the circle radius $R_w=2/(S_b'\sqrt{N_b})$, from the absence of a conical singularity at the bubble, with $S_b'$ evaluated after the rescaling. Note that also in this case there are solutions with $R_w\ll M$;
    \item the Wilson line $\Delta a=a(\infty)=\int_{{{R_b}}}^\infty c\,dr/(r^2\sqrt{TN})$.
\end{itemize}
The procedure reproduces TSs for $c=0$ and neutral $\mathcal{W}$-solitons for $P=0$. The conserved charges are $M$ and $P$, while the Wilson line $\Delta a$ is not a conserved charge. No electric charge can arise for $\lamCS=0$: the circle shrinks at the bubble, so $S^2\times S^1$ is contractible and the electric flux through it vanishes.

At fixed $R_w$, the solutions form a two-parameter family, shown in Fig.~\ref{fig:axionTS_map}. We parametrize it by $c/R_b$ and $P/P_b$, where $P_b=\sqrt{{{R_b}}^2+c^2/(2 T_b)}$ is the maximal magnetic charge allowed by Eq.~\eqref{eq:axTS_bubble0}. No regular solutions exist above a critical $P/P_b$, which decreases with $c/R_b$. The edges $c=0$ and $P=0$ of the parameter space are, respectively, the TSs and the neutral $\mathcal{W}$-solitons, so axionic TSs continuously interpolate between the two analytical families. The magenta dot-dashed curve in Fig.~\ref{fig:axionTS_map} separates solutions with one light ring (below) from solutions with two light rings (above), one of which is stable. A stable light ring traps perturbations and supports long-lived modes, as for second-kind TSs (Sec.~\ref{subsec:TS-Wsol}), and such modes have been suggested to trigger nonlinear instabilities of ultracompact objects~\cite{Keir:2014oka,Cardoso:2014sna}. Part of the stable, black-string-like region (yellow) lies above this curve, so the corresponding axionic TSs are ultracompact. Our nonlinear evolutions show that they remain (at least radially) stable, but their response is dominated by long-lived trapped modes (Sec.~\ref{sec:axionTS}). The orange curve of vanishing dilaton charge, $c_w=0$, ends on the neutral $\mathcal{W}$-soliton with $\rB=2\rS$, at $c/R_b=1$.

\emph{Minimal supergravity ($\lamCS=-1$).} Reducing along $t$ and $w$ gives a three-dimensional sigma model on a symmetric space, $SO(4,4)/[SO(2,2)\times SO(2,2)]$ for the STU model, or its $G_{2(2)}/[SL(2,\mathbb{R})\times SL(2,\mathbb{R})]$ truncation for minimal supergravity~\cite{Chakraborty:2025ger}. Stationary solutions can then be generated by acting with the symmetry group on a seed. In this way, we obtain the supergravity axionic TSs analytically from the static Kaluza--Klein bubble (see Appendix~\ref{app:axTS_sugra}). Besides $M$ and $P$, they carry an induced electric charge $Q_e=2P\Delta a$ and Kaluza--Klein momentum $Q_0$, but no Kaluza--Klein monopole charge.

\subsubsection{Turning points and co-existence with black strings}
%
Along a family of static solutions, the stability of the fundamental radial mode can change only where its frequency crosses zero, i.e., where a static perturbation exists that leaves the asymptotic data unchanged. This happens at turning points, where the asymptotic data stop determining the solution uniquely, as at the maximum mass of neutron stars~\cite{Sorkin:1982ut,Shapiro:1983du}. For axionic TSs at fixed $R_w$, the asymptotic data are the magnetic charge $P$ and the asymptotic Wilson line $\Delta a$. Turning points are therefore located where
\begin{equation}
    \mathcal{J}\equiv\det\frac{\partial(P/R_w,\,\Delta a)}{\partial(c/R_b,\,P/P_b)}=0\,,
    \label{eq:turningpoint}
\end{equation}
shown as the white double line in Fig.~\ref{fig:axionTS_map}.

The criterion reproduces the known limits. Since $\Delta a$ is odd under $c\to-c$, while $P$ is even, at $c=0$ Eq.~\eqref{eq:turningpoint} reduces to $\partial P/\partial(P/P_b)=0$ at fixed $R_w$. For TSs, $P/R_w\propto\sqrt{(\rS/\rB)(1-\rS/\rB)}$ is maximal at $\rB=2\rS$, which is also where $P/M=\sqrt2$ is maximal and where stability is known to change~\cite{Bah:2021irr,Dima:2024cok}: stable TSs have $\rB<2\rS$, unstable ones $\rB>2\rS$. As $c/R_b$ increases, the turning point moves to higher $P/P_b$, until the curve folds back at
$c/R_b\simeq1.07$, $P/P_b\simeq0.83$. Beyond this value of $c/R_b$ there are no stable solutions. Similarly, since $P$ is odd under $P\to-P$ while $\Delta a$ is even, at $P=0$ the criterion reduces to $\partial\Delta a/\partial c=0$. For neutral $\mathcal{W}$-solitons, $|\Delta a|=\sqrt{\rS/(\rB-\rS)}$ is monotonic along the family, so there is no turning point. Neutral $\mathcal{W}$-solitons therefore all lie on the unstable side, consistently with the analysis of electrically supported bubbles in Refs.~\cite{Sarbach:2003dz,Sarbach:2004rm} and with our linear and nonlinear analyses discussed below.

The same result, together with which side is stable, follows from an off-shell argument~\cite{Elvang:2006dd,Emparan:2025ymx}: keeping the charges and $R_w$ fixed, one moves the bubble away from equilibrium and examines the sign of the conical defect that develops there. It also follows from energetics~\cite{Stotyn:2011tv}: along constraint-satisfying data at fixed $(P,R_w)$, stable and unstable TSs are respectively a local minimum and a local maximum of the ADM energy. The energy is unbounded from below at large bubble radius, since smooth bubbles evade the Kaluza--Klein positive-energy theorem~\cite{Witten:1981gj}. Stable TSs are therefore local, not global, minima, separated from the expanding branch by a finite barrier equal to the migration mass gap, Eq.~\eqref{eq:migration_DM} below.

A magnetized black string can carry the same magnetic charge, any constant Wilson line, and any $R_w$. It therefore shares the conserved charges of an axionic TS whenever $P/M\le4/3$, its maximal charge-to-mass ratio, i.e., outside the red curve (hatched region) in Fig.~\ref{fig:axionTS_map}. The stable part of this region is shown in yellow. For pure TSs, the whole stable branch has $4/3<P/M\le\sqrt2$, so no stable TS shares the charges of a black string. For sufficiently large $c/R_b$, instead, the stable side of the turning-point curve extends into the region $P/M<4/3$~\footnote{We also note that macroscopic solutions with $k=1$ and $M\gg R_w$ exist only when $c\gg R_b$, which is always in the unstable region.}. To our knowledge, axionic TSs in this region are the first non-supersymmetric, smooth, horizonless solutions that are both stable \emph{and} share the conserved charges of a black string. The turning-point criterion is confirmed by the nonlinear evolutions of Sec.~\ref{sec:axionTS}. These solitons carry dilaton and axion scalar charges that differ from those of the black string. Scalar charges are not conserved, however, so this is compatible with a microstate interpretation.

The picture changes in minimal supergravity ($\lamCS=-1$). There, the Chern--Simons term induces an electric charge $Q_e=2P\Delta a$ and Kaluza--Klein momentum, and the corresponding solutions can be constructed analytically (see Appendix~\ref{app:axTS_sugra}). The turning-point curve again starts at the TS point and moves inward as the axion increases. However, the induced charges raise the extremality bound of the corresponding black strings \emph{faster} than the soliton mass. 
A numerical exploration shows that the stable branch then lies just outside the black-string region: the gap in charge-to-mass ratio is largest near the turning point, $\simeq6\%$, and closes asymptotically deep in the stable branch, where the solitons approach the extremal magnetized black string (Appendix~\ref{app:axTS_sugra}).
The window of stable solitons with black-hole charges found in Einstein--Maxwell theory is therefore closed, albeit only marginally, by the Chern--Simons coupling.
%
\subsection{BSSN formulation with $SO(3)\times U(1)$ reduction} \label{sec:BSSN}
%

To evolve the solitons nonlinearly, we write the field equations of five-dimensional Einstein--Maxwell--Chern--Simons theory in BSSN form and impose an $SO(3)\times U(1)$ symmetry, which reduces the problem to $1+1$ dimensions. Since the compact circle shrinks to zero size at the bubble, we use a non-coordinate frame adapted to it, which keeps the evolution regular there. We summarize the main steps below; the full equations are given in Appendix~\ref{app:BSSN}.

\subsubsection{4+1 ADM decomposition}

We foliate spacetime into four-dimensional spatial hypersurfaces $\Sigma_t$ with future-directed unit normal $n^a$, $n_an^a=-1$. The induced metric and the projector onto $\Sigma_t$ are $\gamma_{ab}=g_{ab}+n_an_b$ and $\gamma_a{}^b=\delta_a{}^b+n_an^b$, and the extrinsic curvature is $K_{ab}=-\gamma_a{}^c\nabla_cn_b$. In adapted coordinates, the line element reads
\begin{equation}
    ds_5^2=-\alpha^2dt^2+\gamma_{ij}\left(dx^i+\beta^idt\right)\left(dx^j+\beta^jdt\right),
\end{equation}
where $\alpha$ and $\beta^i$ are the lapse and shift. The Maxwell field is decomposed into the electric field $E^i=\gamma^{ia}n^bF_{ab}$ and the magnetic two-form $B_{ij}=\gamma_i{}^a\gamma_j{}^bF_{ab}$. The stress-energy tensor $T_{ab}=T^{(F)}_{ab}+\tfrac13T^{(\xi)}_{ab}$ contains the Maxwell field and the scalar $\xi$ used to perturb the solitons, where the factor $1/3$ accounts for the relative normalization in Eq.~\eqref{eq:D5EMCS_fieldeqs_einstein}, so that $G_{ab}=\tfrac32T_{ab}$. It is decomposed into the energy density $\rho=n^an^bT_{ab}$, the momentum density $S_i=-\gamma_i{}^an^bT_{ab}$, and the stress tensor $S_{ij}=\gamma_i{}^a\gamma_j{}^bT_{ab}$. The Maxwell contributions are
\begin{align}
    \rho^{(F)}&=\tfrac12E^2+\tfrac14B^2\,,\qquad
    S_i^{(F)}=E^jB_{ij}\,,\nonumber\\
    S_{ij}^{(F)}&=-E_iE_j+B_{ik}B_j{}^k+\tfrac12\gamma_{ij}\left(E^2-\tfrac12B^2\right),
\end{align}
with $E^2=E_iE^i$ and $B^2=B_{ij}B^{ij}$. The $4+1$ generalization of the ADM equations~\cite{Arnowitt:1959ah,Arnowitt:1961zz,Arnowitt:1962hi} then reads
\begin{align}
  \d_t \gamma_{ij} &= \Lie_\beta \gamma_{ij} -2\alpha K_{ij}
  \,,
  \label{eq:ADM_gamma}\\
  \d_t K_{ij} &= \Lie_\beta K_{ij} -D_iD_j\alpha
     +\alpha\Big[R_{ij}+K K_{ij}-2K_{ik}K^k{}_j\Big]
     \nonumber\\
     &\quad-\frac32\alpha\Big[S_{ij}-\frac{S-\rho}{3}\gamma_{ij}\Big]
     \,,
  \label{eq:ADM_kappa}
  \\
  \d_t E^i &= \Lie_\beta E^i +\alpha K E^i - D_j\left(\alpha B^{ji}\right)+\lamCS\,\alpha\,\epsilon^{ijkl}E_jB_{kl}
  \,,
  \label{eq:ADM_E}
  \\
  \d_t B_{ij} &= \Lie_\beta B_{ij} -2D_{[i}\left(\alpha E_{j]}\right)
  \,,
  \label{eq:ADM_B}
\end{align}
where $D_i$ and $R_{ij}$ are the covariant derivative and Ricci tensor of $\gamma_{ij}$, traces are taken with $\gamma^{ij}$ ($K=\gamma^{ij}K_{ij}$, $S=\gamma^{ij}S_{ij}$), and $\epsilon^{ijkl}=n_a\epsilon^{aijkl}$ is the spatial Levi-Civita tensor. 
The evolution equations are supplemented by the Hamiltonian, momentum and Maxwell constraints,
\begin{align}
  \H &=R+K^2-K_{ij}K^{ij}-3\rho=0
  \,,\label{eq:con_H}\\
  \M_i &=D_jK_i{}^j-D_iK-\frac32 S_i=0
  \,,\label{eq:con_M}\\
  \CE &=D_iE^i+\frac{\lamCS}{4}\epsilon^{ijkl}B_{ij}B_{kl}=0
  \,,\label{eq:con_E}\\
  \CB &=D_{[i}B_{jk]}=0
  \,.
  \label{eq:adm-con}
\end{align}

\subsubsection{Covariant and conformal decomposition}

We now derive a five-dimensional generalization of the covariant, reference-metric BSSN formulation~\cite{Shibata:1995we,Baumgarte:1998te,Brown:2009dd,Alcubierre:2011pkc,Montero:2012yr,Baumgarte:2012xy}. We introduce a time-independent reference metric $\hgam_{ij}$, adapted to the coordinates, and decompose the physical spatial metric into a conformal factor and a conformal metric,
\begin{equation}
    \tgam_{ij}=\chi^2\gamma_{ij}\,,\qquad
    \chi=\left(\frac{\det\hgam}{\det\gamma}\right)^{1/8},
    \label{eq:conformal_metric}
\end{equation}
so that $\det\tgam=\det\hgam$. We adopt the Lagrangian choice, in which this condition is preserved during the evolution, i.e., $\Cdet\equiv\det\tgam-\det\hgam=0$~\cite{Brown:2009dd,Alcubierre:2011pkc}. We also introduce the conformal connection functions $\tLam^i$, subject to the constraint
\begin{equation}
    \CLam\equiv\tLam^i-\Delta^i=0\,,\qquad
    \Delta^i=\tgam^{kl}\left(\tGam^i_{kl}-\hGam^i_{kl}\right),
\end{equation}
where $\tGam^i_{kl}$ and $\hGam^i_{kl}$ are the Christoffel symbols of $\tgam_{ij}$ and $\hgam_{ij}$. Since $\Delta^i$ is a difference of connections, it is a tensor, which makes the formulation covariant. The extrinsic curvature is split into its trace and a conformal traceless part,
\begin{equation}
    K_{ij}=\chi^{-2}\left(\tA_{ij}+\tfrac14\tgam_{ij}K\right),\qquad
    \CtA\equiv\tgam^{ij}\tA_{ij}=0\,.
\end{equation}
The evolved variables are then
\begin{equation}
    \lbrace\alpha,\,\beta^i,\,\chi,\,\tgam_{ij},\,K,\,\tA_{ij},\,\tLam^i\rbrace\,,
\end{equation}
supplemented by the Maxwell variables $\lbrace\tE^i,\,B_{ij}\rbrace$, with $\tE^i=\chi^{-4}E^i$, and by the scalar variables $\lbrace\xi,\,K_\xi\rbrace$, with $K_\xi=\Lie_n\xi$. Applying this decomposition to the $4+1$ ADM equations~\eqref{eq:ADM_gamma}--\eqref{eq:ADM_B} yields the BSSN formulation of five-dimensional Einstein--Maxwell--Chern--Simons theory, which we give in Appendix~\ref{app:BSSN}.

\subsubsection{Non-coordinate frame and regularity conditions}

To deal with the coordinate singularities of the soliton spacetimes, we adopt the same strategy introduced in~\cite{Ruchlin:2017com} to deal with curvilinear coordinates. We introduce a non-coordinate basis $\he^{(i)}$, with $i=1,2,3,4$, such that the reference metric corresponds to the flat one in this frame:
\begin{align}
    \he[i]:\hspace{1em}\hgam_{ij}dx^idx^j=\eta_{(i)(j)}\he[i]\he[j]
    \,.
    \label{eq:noncoord_reference}
\end{align}
The key idea is to solve the dynamics of the BSSN formulation in a convenient non-coordinate frame that can factor out the coordinate singularities of the specific chart used in each problem. For example, in~\cite{Ruchlin:2017com} the non-coordinate frame is tailored to ``regularize'' the coordinate singularities of curvilinear coordinate charts (e.g., $1/r$ and $1/\sin\theta$ terms in polar spherical coordinates).

We introduce the non-coordinate frame components:
\begin{align}
  &\epsilon_{(i)(j)} = \hu[i][k]\hu[j][l]\,\left(\tgam_{kl}-\hgam_{kl}\right)
  \,,
  \nonumber\\
  &a_{(i)(j)} = \hu[i][k]\hu[j][l]\,\Big(\chi^{2}K_{kl}-\tfrac14\tgam_{kl}K\Big) 
  \,,
  \nonumber\\
  &
  b^{(i)} = \he[i][j]\,\beta^j
 \,, \hspace{1em}
  \lambda^{(i)} = \he[i][j]\,\tLam^j 
  \,,
  \nonumber\\
  &\E^{(i)} = \chi^{-4}\he[i][j]\,\,E^j 
  \,,  \hspace{1em}
  \B_{(i)(j)} = \hu[i][k]\hu[j][l]\,B_{kl} 
  \,,
\end{align}
which are explicitly regular quantities to evolve in our simulations, provided we choose appropriately the non-coordinate basis.

\subsubsection{$SO(3)\times U(1)$ symmetry reduction}
Imposing $SO(3)\times U(1)$ symmetry, all fields depend only on the coordinates $(t,\varrho)$ of the two-dimensional orbit space, where $\varrho$ is a regular radial coordinate adapted to each soliton, defined such that the bubble sits at $\varrho=0$ and the proper distance from the bubble is $\sim\varrho$ near it. For TSs, $\varrho^2=4r(r-\rB)/\rB^2$; the other cases are given in Appendix~\ref{app:initialdata}. From here on we use the rescaled coordinate $w\to w/R_w$, with period $2\pi$, so that $R_w$ appears explicitly in the metric. The reference metric then takes the general form
\begin{align}
  d\hat l^2&=\hgam_{\varrho\varrho}(\varrho)\,d\varrho^2+\hgam_{\theta\theta}(\varrho)\left(d\theta^2+\sin^2\theta\,d\phi^2\right)\nonumber\\
  &\quad+\hgam_{ww}(\varrho)\left(dw+\frac{P_0}{R_w}\cos\theta\,d\phi\right)^2,
  \label{eq:refmet_u1so3}
\end{align}
where the off-diagonal term, proportional to the Kaluza--Klein monopole charge $P_0$, is needed only for charged $\mathcal{W}$-solitons. To remove the resulting $\theta$-dependence and obtain a $1+1$ problem, we use the adapted frame
\begin{align}
  \he[\varrho]&=\sqrt{\hgam_{\varrho\varrho}}\,d\varrho\,,\qquad
  \he[w]=\sqrt{\hgam_{ww}}\left(dw+\frac{P_0}{R_w}\cos\theta\,d\phi\right),\nonumber\\
  \he[\theta]&=\sqrt{\hgam_{\theta\theta}}\,d\theta\,,\qquad
  \he[\phi]=\sqrt{\hgam_{\theta\theta}}\sin\theta\,d\phi\,,
  \label{eq:gen_frame}
\end{align}
in which the reference metric is the identity. This frame is key to stable evolutions. Since the circle shrinks at the bubble, $\hgam_{ww}\propto\varrho^2$ as $\varrho\to0$, and $\he[w]$ absorbs this degenerate factor, so that the evolved frame components remain regular at $\varrho=0$.

Only $\{\E^w,\B_{\varrho w}\}$ carry independent dynamics: they describe the axion $A_w$ and its radiation. The remaining components are fixed by the constraints: $\B_{\theta\phi}$ by the conserved magnetic charge $P$, through the Bianchi identity, and $\E^\varrho$ by the Gauss constraint~\eqref{eq:con_E}, which makes it vanish for $\lamCS=0$ and gives the induced electric charge $Q_e\propto\lamCS P\,\Delta a$ otherwise.

\subsection{Numerical framework}
\subsubsection{Initial data}\label{sec:initial_data}
We evolve the solitons of Sec.~\ref{sec:solitons}, written in a radial coordinate $\varrho$ in which the bubble sits at $\varrho=0$ and the metric is manifestly regular. Near the bubble, $(\varrho,w)$ behave as polar coordinates on a plane, and the absence of a conical singularity reproduces the regularity conditions of each family. TSs and neutral $\mathcal{W}$-solitons give time-symmetric initial data. Charged $\mathcal{W}$-solitons carry Kaluza--Klein momentum, so they have a shift along the circle and a nonvanishing, traceless extrinsic curvature. For axionic TSs, we integrate the field equations of Sec.~\ref{sec:solitons} directly in $\varrho$. Explicit expressions are given in Appendix~\ref{app:initialdata}.

We perturb the solitons in two ways. To model accretion and to test the response in both the linear and the nonlinear regime, we add an initially static Gaussian shell of the scalar $\xi$. It is usually centered on the bubble, with amplitude $\xi_0=0.01$--$1$ and width $\sigma=0.2$--$1$. To trigger either branch of the bubble instability, we instead deform the proper length of the circle, $\gamma_{ww}\to(1+\delta)\gamma_{ww}$, with a profile that vanishes at the bubble so that the regularity of the cap is unaffected. Stretching the circle ($\delta_0>0$) makes unstable bubbles shrink, and compressing it ($\delta_0<0$) makes them expand. In both cases, we solve the Hamiltonian constraint for a conformal factor. The momentum, Gauss and Bianchi constraints, as well as the magnetic charge, are preserved by construction, and the resulting data satisfy the constraints up to truncation error (see Appendix~\ref{app:initialpert}).

\subsubsection{Reference metric and non-coordinate frame}

We choose the reference metric $\hgam_{ij}$ to have the same topology as the evolved spacetime. Specifically, we use a soliton spacetime as reference metric, with the circle shrinking smoothly at $\varrho=0$. We also tested a flat reference metric, $\mathbb{R}^3\times S^1$ in spherical coordinates. This choice leads to unstable evolutions even for solitons that are physically stable. In a flat reference metric the circle never shrinks, so the conformal metric $\tgam_{ij}$, and the non-coordinate frame built from $\hgam_{ij}$, become degenerate at the bubble. In contrast, a soliton reference metric absorbs the singular behavior $\gamma_{ww}\propto\varrho^2$ into the frame, so the evolved variables remain regular at $\varrho=0$.

\paragraph{Topological stars.} The frame associated with the TS reference metric~\eqref{eq:TS_ID} is
\begin{align}
  \he[\varrho]&=\frac{\rB}{2}\,\frac{G^{3/2}}{g\sqrt{\mathcal{A}}}\,d\varrho\,,\qquad
  \he[w]=R_w\,\frac{\varrho}{G}\,dw\,,\nonumber\\
  \he[\theta]&=\frac{\rB}{2}\,G\,d\theta\,,\qquad
  \he[\phi]=\frac{\rB}{2}\,G\sin\theta\,d\phi\,,
\end{align}
where $G$ and $g$ are defined in Appendix~\ref{app:initialdata}.
As reference metric, we use either the evolved TS itself, the marginally stable TS ($\rB=2\rS$), or the static Kaluza--Klein bubble ($\rS=0$). The choice only affects the dynamics of the conformal factor, which is a gauge effect, and leaves gauge-invariant observables unchanged. We verified that our results are robust against this choice.

\paragraph{Charged $\mathcal{W}$-solitons.} The metric~\eqref{eq:chargedWsol_ID} is not diagonal, because the circle is fibered over the $S^2$. We therefore use a frame adapted to the fibration,
\begin{align}
  \he[\varrho]&=\frac{\sqrt{\mathcal{P}}}{g}\,d\varrho\,,\qquad
  \he[\theta]=\sqrt{\mathcal{P}}\,d\theta\,,\quad
  \he[\phi]=\sqrt{\mathcal{P}}\sin\theta\,d\phi\,,\nonumber\\
  \he[w]&=\frac{\sqrt{\Delta}}{H}\left(R_w\,dw+P_0\cos\theta\,d\phi\right),
\end{align}
in which the metric is diagonal and the explicit dependence on $\theta$ drops out of the evolution equations. This requires the reference metric to be the evolved charged $\mathcal{W}$-soliton itself. A reference metric with a different twist, i.e., a different $\gamma_{w\phi}$, would reintroduce $\theta$-dependent terms, which can only be handled in a $2+1$ framework.

\paragraph{Axionic topological stars.} Although TS metrics ($c=0$) can also be used as reference metrics, we typically use the axionic TS itself~\eqref{eq:axionTS_ID}, with frame
\begin{align}
  \he[\varrho]&=\frac{2\lambda\sqrt{S_\infty}}{g\,G\,S'\sqrt{N}}\,d\varrho\,,\qquad
  \he[w]=R_w\,\frac{\varrho}{G}\,dw\,,\nonumber\\
  \he[\theta]&=\lambda\,r\,d\theta\,,\qquad
  \he[\phi]=\lambda\,r\sin\theta\,d\phi\,,
\end{align}
where the constant $\lambda$ rescales the solution to unit mass.

\subsubsection{Boundary conditions}

In all our solitons, the circle shrinks to zero size at the bubble while the $S^2$ remains finite. In terms of the proper radial distance from the bubble,
\begin{equation}
  \ell(\varrho)=\int_0^\varrho\sqrt{\gamma_{\varrho\varrho}(\bar\varrho)}\,d\bar\varrho\,,
  \label{eq:ell}
\end{equation}
the spatial metric near $\ell=0$ reduces to
\begin{equation}
  d\ell^2+\frac{\ell^2}{k^2}\,dw^2+\gamma_{\theta\theta}(0)\,d\Omega_2^2\,.
  \label{eq:tip}
\end{equation}
The $(\ell,w)$ plane is thus the tip of a cigar, which is a smooth plane in polar coordinates for $k=1$ and a $\mathbb{Z}_k$ orbifold for $k>1$. The condition $d\sqrt{\gamma_{ww}}/d\ell\to1/k$ is the regularity condition that fixes the asymptotic radius $R_w$ of each family. The inner boundary of our domain is therefore the tip of the cigar, times a finite $S^2$.

In polar coordinates, the point $(-\ell,w+\pi)$ coincides with $(\ell,w)$, and the radial and circle unit vectors change sign, $\hu[\varrho]\to-\hu[\varrho]$ and $\hu[w]\to-\hu[w]$, while $\hu[\theta]$ and $\hu[\phi]$ are unchanged. Hence, a frame component $u$ with $n_\varrho$ radial and $n_w$ circle indices satisfies
\begin{equation}
  u(-\varrho)=(-1)^{n_\varrho+n_w}\,u(\varrho)\,.
  \label{eq:bubble_rule}
\end{equation}
We impose Eq.~\eqref{eq:bubble_rule} at the inner boundary. Dynamical regularity of the tip requires, in addition,
\begin{align}
  \epsilon_{\varrho\varrho}-\epsilon_{ww}&=\mathcal{O}(\varrho^2)\,,\qquad
  a_{\varrho\varrho}-a_{ww}=\mathcal{O}(\varrho^2)\,,\nonumber\\
  \epsilon_{w\varrho}&=\mathcal{O}(\varrho^2)\,,\qquad
  a_{w\varrho}=\mathcal{O}(\varrho^2)\,,
  \label{eq:tip_conditions}
\end{align}
which guarantee that the circle keeps closing smoothly with the correct orbifold condition. We impose these conditions on the initial data and monitor them during the evolution, where they are violated only at the level of the truncation error.

We use a cell-centered grid, which avoids the coordinate singularity at $\varrho=0$, and enforce Eq.~\eqref{eq:bubble_rule} on the ghost points. At the outer boundary, we impose outgoing (Sommerfeld) boundary conditions. The outer boundary is placed at a large physical distance by a coordinate stretching (see below).

\subsection{\texttt{djinni1D}: a $1+1$ numerical-relativity code for Kaluza--Klein spacetimes}
All simulations are performed with \texttt{djinni1D}, a code that evolves the reference-metric BSSN equations in a non-coordinate frame adapted to the reference metric. It currently supports $SO(3)$-symmetric problems in $D=4$, and $SO(4)$- and $SO(3)\times U(1)$-symmetric problems in $D=5$.

Spatial derivatives are computed with centered finite differences of fourth to eighth order, except for advection terms, which use lopsided (upwind) stencils. The grid is cell centered in a computational coordinate $x\in[0,1]$, which is mapped to the radial coordinate by~\cite{Ruchlin:2017com}
\begin{equation}
  \varrho=\varrho_{\max}\,\frac{\sinh(x/W_0)}{\sinh(1/W_0)}\,,
\end{equation}
with typically $\varrho_{\max}=2048$ and $W_0=0.306$ (such that $(d\varrho/dx)_{\varrho=0}=512$). This concentrates resolution near the bubble while placing the outer boundary far from the dynamical region. In addition, we use $6$--$7$ fixed refinement levels, each halving the grid spacing and extending down to the inner boundary. They are evolved with Berger--Oliger time subcycling and sixth-order prolongation and restriction. Sixth- to eighth-order Kreiss--Oliger dissipation damps noise generated at refinement boundaries. We integrate in time with a fourth-order Runge--Kutta scheme (partially implicit integrators are also available), with Courant factor $0.25$. Typical runs use $N=1280$, $2560$ and $5120$ points on the coarsest level (corresponding to $d\varrho=0.4\,,0.2\,,0.1$ at the bubble, respectively). The code is parallelized with MPI and OpenMP.

The code monitors the constraint norms, computes the ADM mass and extrapolates it in radius, and computes the Newman--Penrose scalars $\Phi_{22}^E$ and $\Phi_{22}^J$ at finite extraction radii (see below). It also implements an apparent-horizon finder that estimates the apparent-horizon mass via $M_{\rm AH}=R_{\rm AH}/2$, where $R_{\rm AH}$ is the
areal radius of the two-sphere at the horizon.

\subsection{Radiation and breathing mode}\label{sec:radiation}
In spherical symmetry there are no tensor gravitational waves. Our solitons nonetheless radiate through the monopole of the four-dimensional scalars: the dilaton and, for $\mathcal{W}$-solitons and axionic TSs, the axion $A_w$. As in scalar-tensor theories, the dilaton couples to the metric felt by a detector, so its monopole radiation appears as a breathing-mode gravitational wave~\cite{Eardley:1973br,Shibata:1994qd,Novak:1997hw,Dima:2021pwx}.

We restrict the radiation analysis to configurations with $g_{\mu w}=0$, i.e., with no Kaluza--Klein monopole charge or momentum. This includes all the evolutions of TSs, neutral $\mathcal{W}$-solitons and axionic TSs in Einstein--Maxwell theory. Reducing along $w$, we then write
\begin{equation}
    ds_5^2=g^J_{\mu\nu}dx^\mu dx^\nu+g_{ww}\,dw^2\,,\qquad g^J_{\mu\nu}=\Omega^2g^E_{\mu\nu}\,,
    \label{eq:frames}
\end{equation}
with $\Omega=g_{ww}^{-1/4}$. In the Einstein frame $g^E_{\mu\nu}$, the reduced theory is four-dimensional General Relativity minimally coupled to the dilaton and the axion, and its asymptotics define the ADM mass. The Jordan frame $g^J_{\mu\nu}$ is the metric induced on slices at fixed $w$. A detector localized in the compact direction follows its geodesics, so this is the frame in which observations are made. The conformal factor $\Omega$ plays the role of the coupling function $A(\phi)$ of scalar-tensor theories~\cite{Dima:2021pwx}.

The response of a detector is encoded in the Newman--Penrose scalars, obtained by projecting the Riemann tensor onto a null tetrad $(l,k,m,\bar m)$ adapted to the outgoing wavefronts~\cite{Newman:1961qr,Eardley:1973br}. In spherical symmetry, the only radiative one is the breathing scalar
\begin{equation}
    \Phi_{22}\equiv-R_{lml\bar m}\,.
    \label{eq:Phi22}
\end{equation}
Its values in the two frames, $\Phi_{22}^J$ and $\Phi_{22}^E$, are related by~\cite{Dima:2021pwx}
\begin{equation}
    \Phi_{22}^J=\Omega^{-2}\left[\Phi_{22}^E+l^al^b\nabla_a\nabla_b\ln\Omega-\left(l^a\nabla_a\ln\Omega\right)^2\right],
    \label{eq:Phi22J}
\end{equation}
with covariant derivatives taken in the Einstein frame. In the Einstein frame there is no breathing polarization: $\Phi_{22}^E$ is sourced only by the stress-energy of the scalars, so it is quadratic in the fields and decays as $1/R^2$, where $R$ is the areal radius. It does not contribute to the strain, but it measures the energy carried by the scalar radiation. In contrast, the second term in Eq.~\eqref{eq:Phi22J} is linear in the dilaton and decays as $1/R$. Normalizing $g_{ww}\to1$ at infinity, so that the two frames coincide asymptotically, the leading contribution is
\begin{equation}
    \Phi_{22}^J\simeq-\frac12\,\partial_t^2g_{ww}+\mathcal{O}\!\left(\frac{1}{R^2}\right).
    \label{eq:Phi22J_lead}
\end{equation}
Defining the breathing strain by $\Phi_{22}^J\equiv\partial_t^2h_s$~\cite{Dima:2021pwx}, we obtain in the wave zone
\begin{equation}
    h_s=2\,\delta\ln\Omega=-\frac12\,\delta g_{ww}\,.
    \label{eq:hb}
\end{equation}
The breathing strain is thus minus the fractional change in the size of the compact circle, the analogue of $2\alpha_0(\phi-\phi_\infty)$ in scalar-tensor theories~\cite{Dima:2021pwx}.

We extract $\Phi_{22}^J$, $\Phi_{22}^E$ and $h_s$ on spheres of areal radius $R_{\rm ext}$, as functions of the retarded time $u=t-R^*$, with $R^*=R+2M\ln(R/2M-1)$. For quantities in the Jordan frame, $R$ is the Jordan-frame areal radius, which coincides with the Einstein-frame one asymptotically. The static dilaton profile of the solitons, $\delta g_{ww}\propto1/R$, gives a constant offset at finite radius, which we subtract. 
We then extrapolate $R\,\Phi_{22}^J$ and $R\,h_s$ to infinite extraction radius with polynomial fits in $1/R_{\rm ext}$, and to infinite resolution with Richardson extrapolation (Appendix~\ref{app:numerics}). Dividing by the luminosity distance $D_L$ places the source at $D_L$.

We estimate the signal-to-noise ratio as
\begin{equation}
    {\rm SNR}^2=\int_{f_0}^\infty\frac{4\,|F_0\,\tilde h_s(f)|^2}{S_n(f)}\,df\,,
    \label{eq:SNR}
\end{equation}
where $\tilde h_s$ is the Fourier transform of the strain, $S_n(f)$ is the one-sided noise power spectral density of the detector, and $F_0$ is its pattern function for the breathing mode. We assume optimal orientation, $F_0=1/2$~\cite{Dima:2021pwx}. The lower cutoff $f_0\simeq1/T$, where $T$ is the duration of the simulation, excludes frequencies that we cannot resolve. We consider Advanced LIGO and the Einstein Telescope as representative detectors (Sec.~\ref{sec:observability}).

\subsection{AI assistance}\label{sec:AI}
We used Claude (Anthropic; model Claude Opus 5.5, accessed through Claude Code) as an assistant in this work. It was used to: (i)~develop, debug and benchmark parts of the \texttt{djinni1D} code, of the analysis and plotting scripts; (ii)~set up, launch and monitor simulations; (iii)~analyze the simulation data, including fits and convergence tests, and support their interpretation; (iv)~cross-check analytical expressions; and (v)~produce figures from the simulation data and check the manuscript for language and consistency. No simulation data or figures were produced by generative models: all numerical results come from \texttt{djinni1D} and from deterministic analysis scripts.

The authors defined the scientific questions, directed the use of the tool, and reviewed its output. The results were validated independently of it, through convergence tests (Appendix~\ref{app:numerics}), monitoring of the constraints, and comparison with linear perturbation theory and with the analytical predictions for the end states and radiated energy (Sec.~\ref{sec:results}). The authors take full responsibility for the content of this work.

\section{Nonlinear dynamics of black-hole microstates}
\label{sec:results}
In this section we present and discuss our main results on the nonlinear dynamics of microstates.
\subsection{Nonlinear stability, collapse, and migration of topological stars}
\label{sec:TS}

We first evolve TSs, which provide a benchmark against linear theory~\cite{Dima:2024cok,Dima:2025zot}. We distinguish TSs of the first kind, $\rS/\rB<2/3$, which have one unstable light ring, from those of the second kind, $\rS/\rB>2/3$, which have a pair of light rings, one of which is stable. In all cases, we perturb the soliton with a constraint-satisfying Gaussian pulse of a minimally coupled scalar field [Eq.~\eqref{eq:xi_perturbation}], centered at the bubble, with width $\sigma=0.5$ and amplitude up to $\xi_0=\mathcal{O}(1)$, so possibly well beyond the linear regime. In addition, we also employ a circle deformation [Eq.~\eqref{eq:circle_perturbation}] to trigger migration, expansion or collapse of the bubbles.

\begin{figure}[t]
  \centering
  \includegraphics[width=1.05\columnwidth]{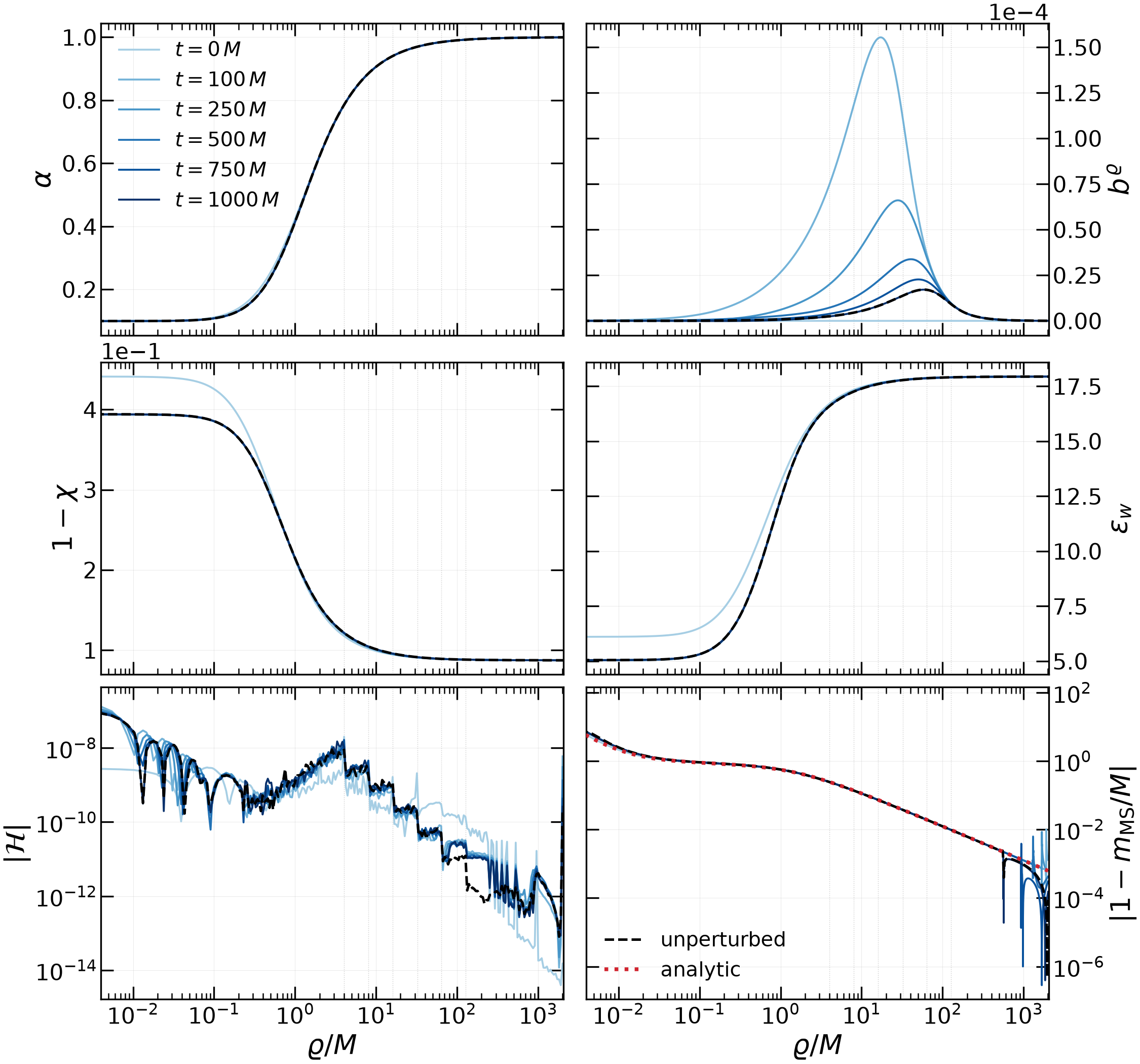}
  \caption{Nonlinear stability of a second-kind TS ($\rS/\rB=0.990$, $\xi_0=0.01$). The simulation employs a reference metric corresponding to the marginally stable TS with $\rB=2$, $\rS=1$. Panels show the lapse, shift, conformal factor, the deviation of the conformal metric from the reference metric along the circle, Hamiltonian constraint and Misner--Sharp mass profiles over the grid (in regular radial coordinate $\varrho$) at several times. The perturbation is partly trapped by the stable light ring, but the geometry relaxes to the unperturbed TS. Constraint violations remain small and convergent (Appendix~\ref{app:numerics}).}
  \label{fig:stability_perturbed_2nd}
\end{figure}

\begin{figure}[t]
  \centering
  \includegraphics[width=\columnwidth]{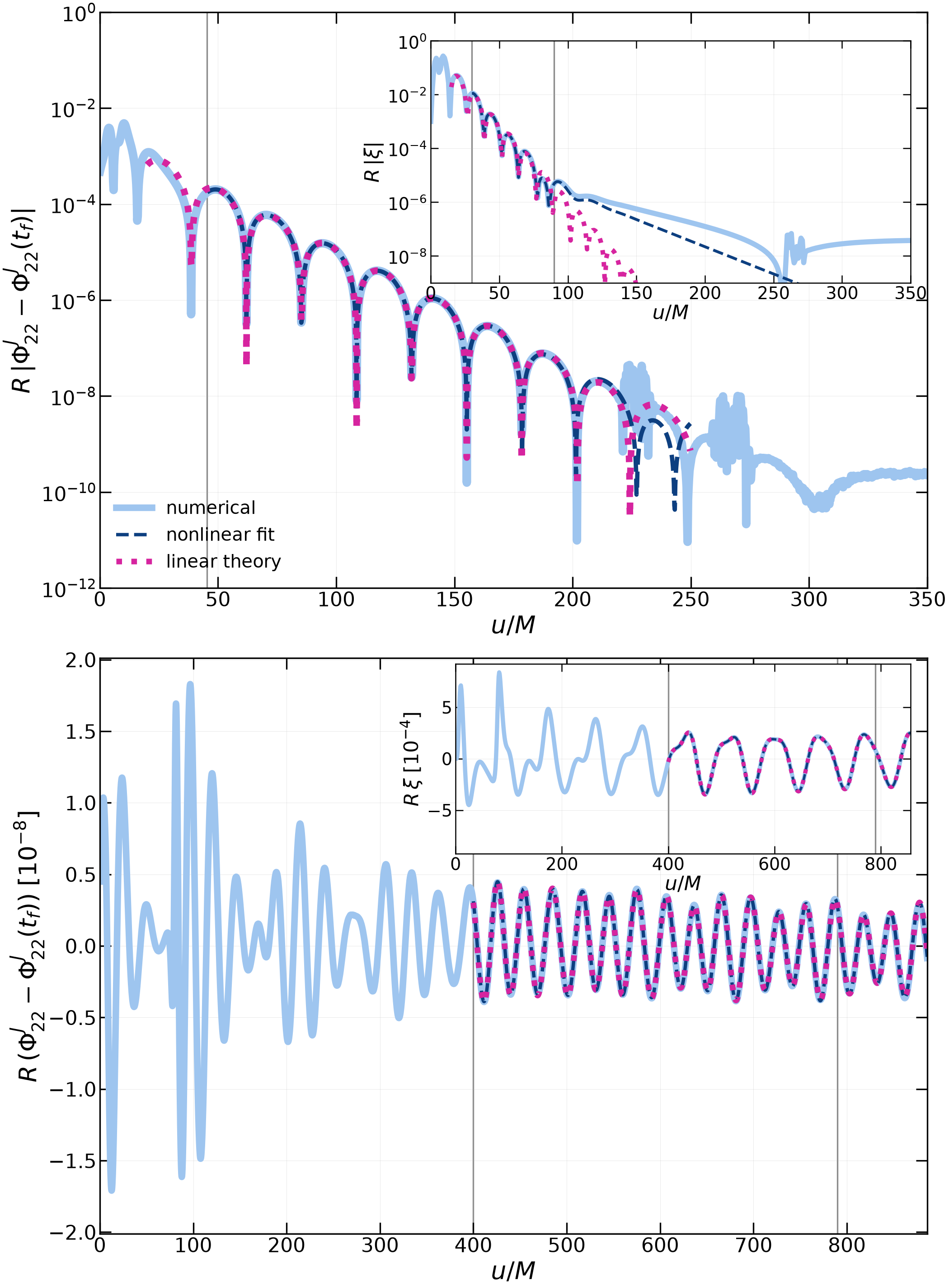}
  \caption{Nonlinear ringdown of a first-kind TS ($\rS/\rB=0.599$, top, $\xi_0=1$) and a second-kind TS ($\rS/\rB=0.990$, bottom, $\xi_0=0.01$), with $M=1$, perturbed by a scalar pulse centered at the bubble with $\sigma=0.5$. Main panels: breathing scalar $\Phi_{22}^J$; insets: scalar field. All signals are extrapolated to infinite extraction radius and resolution. The first-kind TS rings down with strongly damped modes, dominated by $\omega M\simeq0.1348-0.0569\,i$ ($0.2504-0.1322\,i$ for the scalar field). The second-kind TS shows echoes from long-lived modes, dominated by $\omega M\simeq0.1434-1.03\times10^{-5}\,i$ ($0.0729-1.485\times10^{-4}\,i$ for the scalar field).
  }
  \label{fig:TS_ringdown}
\end{figure}

\emph{Stability and ringdown.}
TSs on the stable branch, $\rB<2\rS$, are stable against finite-amplitude perturbations. Figure~\ref{fig:stability_perturbed_2nd} shows a second-kind TS with $\rS/\rB=0.990$. After a transient, the gauge variables settle to a stationary configuration, the geometry relaxes to the unperturbed TS, and the Misner--Sharp mass returns to its analytical profile, with no measurable accretion. First-kind TSs behave in the same way, but relax faster. The two kinds differ in how the perturbation leaves. For first-kind TSs, the pulse is reflected by the bubble and disperses to infinity. For second-kind TSs, part of it is trapped by the stable light ring and leaks out only slowly, leaving a long-lived ``dressed'' TS. Both behaviors are visible in the breathing-mode radiation $\Phi_{22}^J$ measured by an asymptotic observer (Fig.~\ref{fig:TS_ringdown}): first-kind TSs show a standard, strongly damped ringdown, while second-kind TSs show long-lived echoes.

As shown in Fig.~\ref{fig:TS_ringdown}, the ringdown agrees with linear theory. For the first-kind TS, the dominant scalar mode, 
$\omega M\simeq0.2504-0.1322\,i$, matches the fundamental test-scalar mode, $\omega_0M=0.2508-0.1318\,i$, computed with our frequency-domain approach as described in~\cite{Dima:2024cok,Dima:2025tjz} (see also~\cite{Heidmann:2023ojf,Bianchi:2023sfs}). 
For the second-kind TS, the signal is dominated by long-lived modes trapped by the stable light ring, with damping times $\gtrsim10^4M$, which produce the echoes. Higher overtones, suppressed with respect to the fundamental, appear in the power spectrum. 
Long-lived modes have been suggested to trigger nonlinear instabilities of ultracompact objects~\cite{Keir:2014oka,Cardoso:2014sna}. We see no sign of such an instability over the duration of our simulations, $t\sim10^3M$.

\begin{figure}[t]
  \centering
\includegraphics[width=\columnwidth]{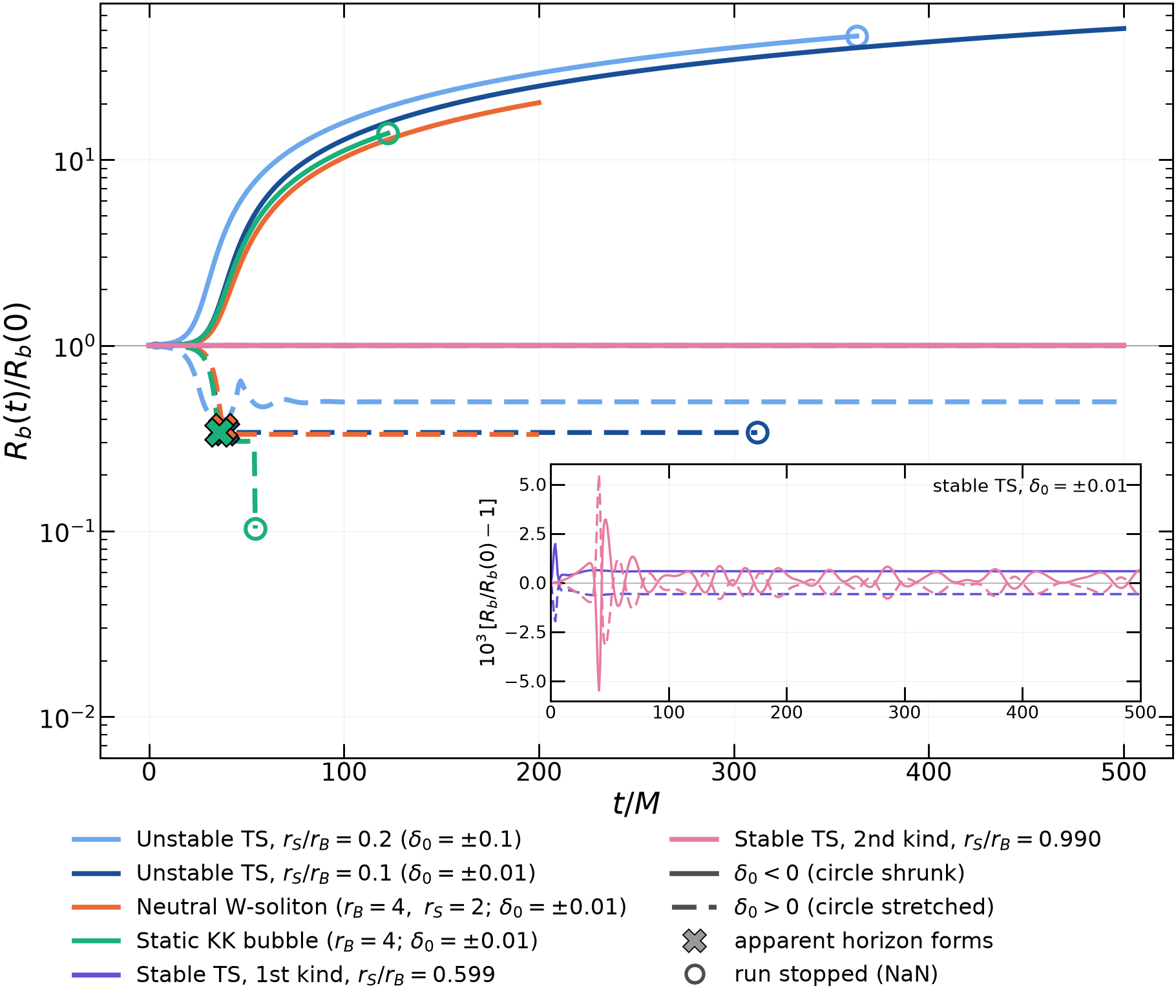}
\caption{Bubble radius versus time for unstable TSs ($\rS/\rB=0.2$, light blue; $0.1$, dark blue), the neutral $\mathcal{W}$-soliton ($\rB=2\rS$), the Kaluza--Klein bubble, and stable first- and second-kind TSs. Compressing the circle (solid) makes unstable bubbles expand without bound; stretching it (dashed) makes them shrink. The $\rS/\rB=0.2$ TS then migrates to the stable branch, while the others collapse to black strings (crosses: apparent-horizon formation; circles: end of runs). Inset: stable TSs show no growth up to $t=500M$.
}
\label{fig:expansion_shrinking}
\end{figure}

\emph{Collapse and migration of unstable bubbles.}
We next evolve unstable first-kind TSs with $\rB/\rS=2.1$, $2.4$, $5$ and $10$, as well as the static Kaluza--Klein bubble ($\rS=0$). We perturb these spacetimes via a deformation in the proper length of the circle as defined in Eq.~\eqref{eq:circle_perturbation}.  As can be seen in Fig.~\ref{fig:expansion_shrinking}, stretching the circle ($\delta_0>0$) leads to shrinking, while compressing it ($\delta_0<0$) leads to expansion (note that a scalar pulse centered on the bubble triggers only shrinking). In all cases, the measured instability growth rate of the bubble agrees with linear theory to better than $1\%$ (Table~\ref{tab:bubble_migration_collapse}). 

The end state depends on the sign of the perturbation of the bubble. If the bubble is perturbed so that it expands, it grows without bound, as in Witten's bubble of nothing~\cite{Witten:1981gj}. If it is perturbed so that it shrinks, its fate depends on whether, and how much, magnetic flux is present. The Kaluza--Klein bubble, which has no flux, collapses and forms an apparent horizon. 

\begin{figure}[t]
  \centering
  \includegraphics[width=\columnwidth]{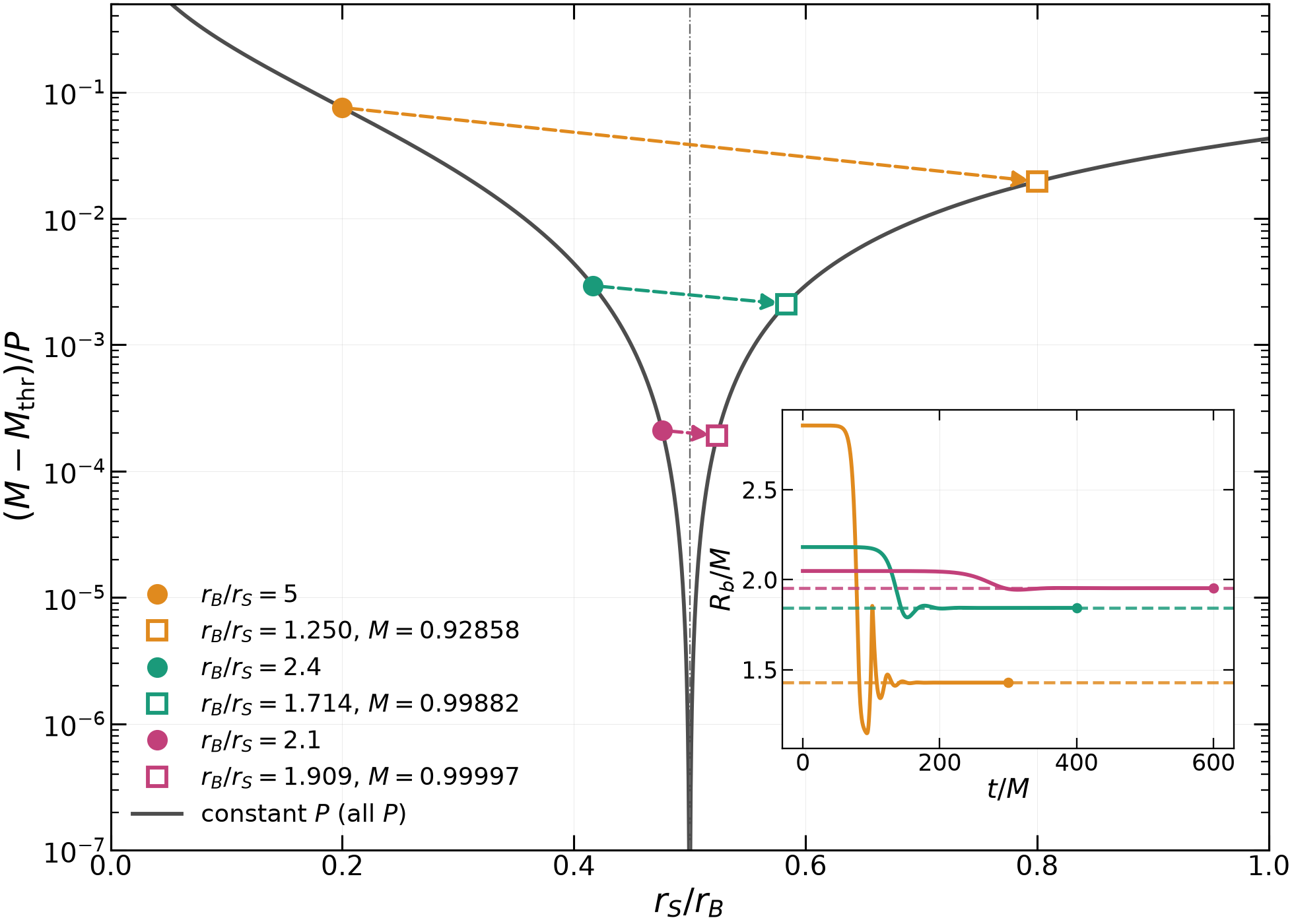}
\caption{Migration of unstable TSs. At fixed $(P,R_w)$, an unstable TS with $x=\rS/\rB$ evolves into the stable TS with $1-x$ and radiates the mass difference. We plot the mass deviation (normalized by the charge, $P$) with respect to $M_{\rm thr}=P/\sqrt2$, the mass of the marginally stable TS ($\rB=2\rS$) that is the lightest TS with a given $P$. The inset shows the shrinking of the bubble sizes.}
  \label{fig:unstableTS_migration}
\end{figure}

Unstable TSs with sufficient flux instead migrate to the stable branch. Migration is fixed by conservation laws. The magnetic charge $P$ is conserved, and $R_w$ cannot change, so the remnant must be the stable TS with the same $(P,R_w)$. Since $P/R_w\propto\sqrt{x(1-x)}$ with $x=\rS/\rB$, this is the TS with $x\to1-x$ (Fig.~\ref{fig:unstableTS_migration}). The radiated fraction of the mass is then fixed analytically,
\begin{equation}
    \frac{\Delta M}{M}=1-\sqrt{\frac{x}{1-x}}\,\frac{3-2x}{1+2x}\,.
    \label{eq:migration_DM}
\end{equation}
Both the remnant and $\Delta M$ agree with the simulations (Table~\ref{tab:bubble_migration_collapse}). The radiated energy is small near the turning point, and reaches $\simeq7\%$ of the mass for $\rB=5\rS$.

Migration is not always possible. For $\rS/\rB=0.2$ ($P/M\simeq1.28$), the stable partner is reached by radiating $\Delta M/M=1/14$, and the TS migrates. For $\rS/\rB=0.1$ ($P/M\simeq1.05$), Eq.~\eqref{eq:migration_DM} would require radiating more than $20\%$ of the mass; the TS collapses instead, and its apparent horizon settles on that of the magnetized black string with the same magnetic charge (Fig.~\ref{fig:expansion_shrinking}).
Since a magnetized black string with the same charge exists for both, the outcome is selected dynamically, and a threshold between $\rB/\rS=5$ and $10$ separates migration from collapse, likely featuring critical behavior at the threshold. In contrast, for $\rS/\rB > \tfrac14$ a shrinking bubble can only migrate, since no black string with the same charge but lighter mass than the unstable bubble exists.

\begin{table}[t]
\centering
\small\setlength{\tabcolsep}{4pt}
\newcommand{\twol}[2]{\begin{tabular}{@{}c@{}}#1\\[-1pt]{\footnotesize(#2)}\end{tabular}}
\begin{tabular}{@{}lcccc@{}}
\toprule
$\rB/\rS$ & $\gamma M$ & $\rB^{\rm rem}/M$ & $\rS^{\rm rem}/M$ & $\Delta M/M\,[\%]$ \\
\midrule
$\infty$ & \twol{$0.21900$}{$0.21904$} & \multicolumn{2}{c}{apparent horizon} & -- \\
$10$  & \twol{$0.22043$}{$0.22042$} & \multicolumn{2}{c}{apparent horizon} & -- \\
$5$   & \twol{$0.20597$}{$0.20620$} & $1.4285$ & $1.144(4)$ & \twol{$7.142$}{$7.143$} \\
$2.4$ & \twol{$0.10665$}{$0.10704$} & $1.8439$ & $1.077(3)$ & \twol{$0.1179$}{$0.1181$} \\
$2.1$ & \twol{$0.04668$}{$0.04696$} & $1.9536$ & $1.022(3)$ & \twol{$0.00266$}{$0.00270$} \\
\bottomrule
\end{tabular}
\caption{Unstable first-kind TSs and the static Kaluza--Klein bubble ($\rB/\rS=\infty$): instability growth rate $\gamma$, remnant $(\rB,\rS)$, and radiated mass fraction. Values in parentheses are the linear-theory growth rates~\cite{Dima:2024cok} and the predictions of Eq.~\eqref{eq:migration_DM}. The TS with $\rB/\rS=10$ collapses into a magnetized black string with the same charge instead of migrating.}
\label{tab:bubble_migration_collapse}
\end{table}

\subsection{Instability of neutral and charged ${\cal W}$-solitons} \label{sec:Wsol}
The turning-point argument of Sec.~\ref{sec:solitons} suggests that all neutral $\mathcal{W}$-solitons are radially unstable: since $\Delta a$ is monotonic along the family, no member can lie on a stable branch. We confirm this with an explicit linear analysis of $\ell=0$ perturbations (see Appendix~\ref{app:Wsol_linear} for details), which shows that the whole neutral family, including the member with the charges of the Schwarzschild black string, has a universal unstable spectrum. The same holds for the charged case. Here, we follow the instability to its end state with nonlinear evolutions, for both neutral and charged $\mathcal{W}$-solitons. We use the same two perturbations as for TSs (Sec.~\ref{sec:TS}): a scalar pulse centered at the bubble, and the deformation $\gamma_{ww}\to(1+\delta)\gamma_{ww}$ of the circle, whose sign selects the direction of the instability.

\emph{Expansion and collapse.}
Figure~\ref{fig:expansion_shrinking} compares the bubble radius of a neutral $\mathcal{W}$-soliton ($\rB=2\rS$) with those of the static Kaluza--Klein bubble and of two unstable TSs  ($\rS/\rB=0.2$ and $0.1$). When the circle is compressed ($\delta_0<0$), all these bubbles expand exponentially and then without bound, eating up the spacetime as in Witten's bubble of nothing~\cite{Witten:1981gj}. When the circle is stretched ($\delta_0>0$), or when the soliton is perturbed by the scalar pulse, all the bubbles shrink. 
For the TS with $\rS/\rB=0.2$, the magnetic flux halts the collapse, and the soliton migrates to the stable branch, whereas for $\rS/\rB=0.1$ the flux is too weak and the TS collapses (Sec.~\ref{sec:TS}).
The Wilson line provides no such barrier. The $\mathcal{W}$-soliton and the Kaluza--Klein bubble collapse, and an apparent horizon forms after $t\approx35$--$40M$ for $\delta_0=0.01$.

\begin{figure}[ht!]
  \centering
  \includegraphics[width=\columnwidth]{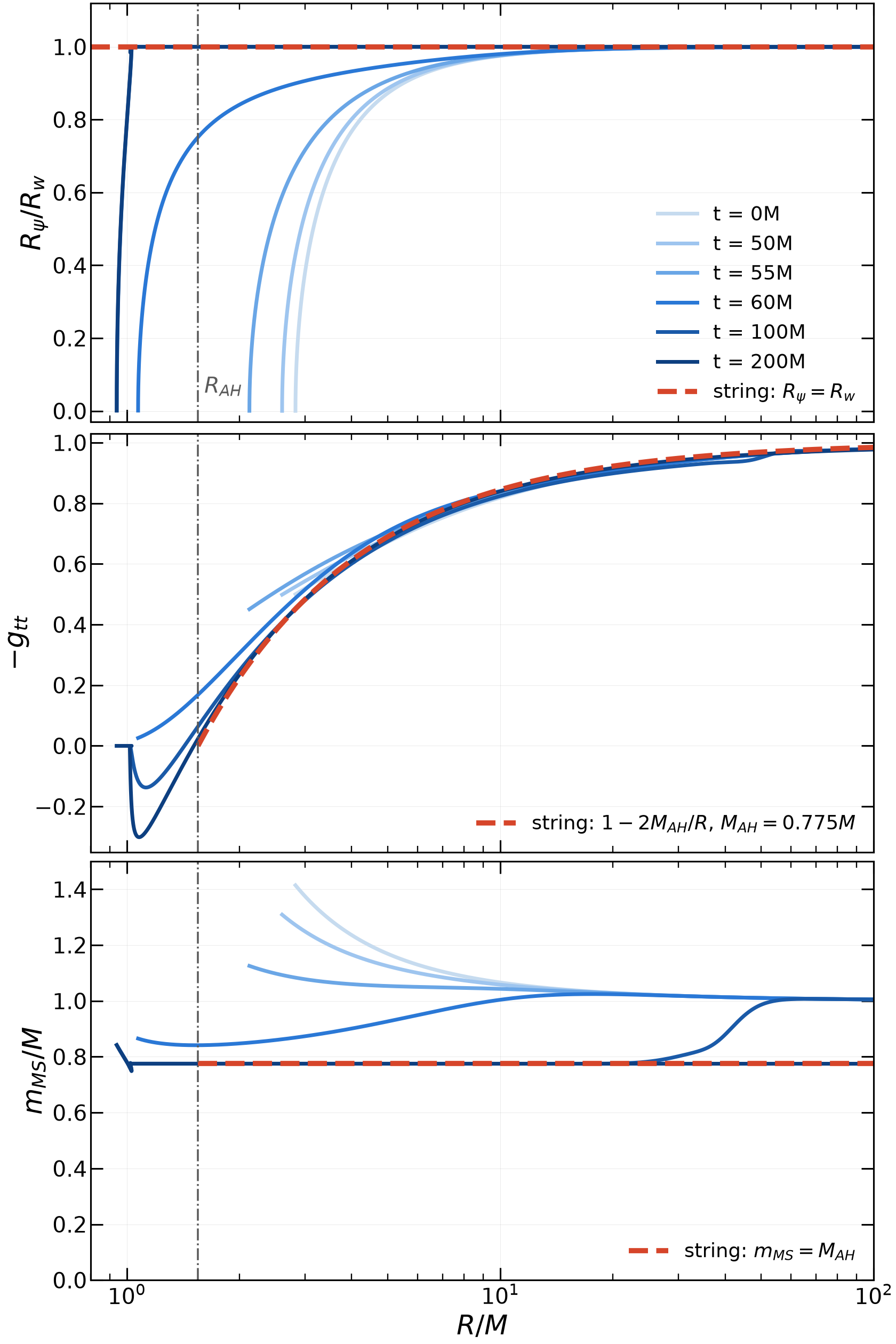}
\caption{Collapse of the neutral $\mathcal{W}$-soliton ($\rB=2\rS$), perturbed by a scalar pulse ($\xi_0=0.01$, $\sigma=0.5$), into a black string: local circle radius $R_\psi\equiv\sqrt{\gamma_{ww}}$ normalized to $R_w$ (top), $-g_{tt}$ (middle) and Misner--Sharp mass (bottom) versus areal radius, at increasing times. After an apparent horizon forms at $t\simeq60M$ (its final radius is marked by the vertical line), all profiles approach those of a Schwarzschild black string with $M_{\rm AH}\simeq0.775\,M$ (dashed).}   
   \label{fig:endstate_instabilty}
\end{figure}

\emph{End state.}
After horizon formation, the spacetime settles into a neutral black string (Fig.~\ref{fig:endstate_instabilty}). Outside the apparent horizon, the circle length approaches its asymptotic value $2\pi R_w$, $g_{tt}$ approaches the Schwarzschild profile $-(1-2M_{\rm AH}/R)$, and the Misner--Sharp mass becomes constant, $m_{\rm MS}=M_{\rm AH}$, with
\begin{equation}
M_{\rm AH}\simeq0.775\,M\,. \label{MAHuniv}
\end{equation}
The remaining $\simeq23\%$ of the mass is radiated away, mostly in the dilaton and axion channels (see Sec.~\ref{sec:radiation} and later discussion in Sec.~\ref{sec:observability}). A smooth, horizonless geometry with the charges of a black string thus dynamically develops the horizon it was built to avoid.

\begin{figure}[ht!]
  \centering
  \includegraphics[width=\columnwidth]{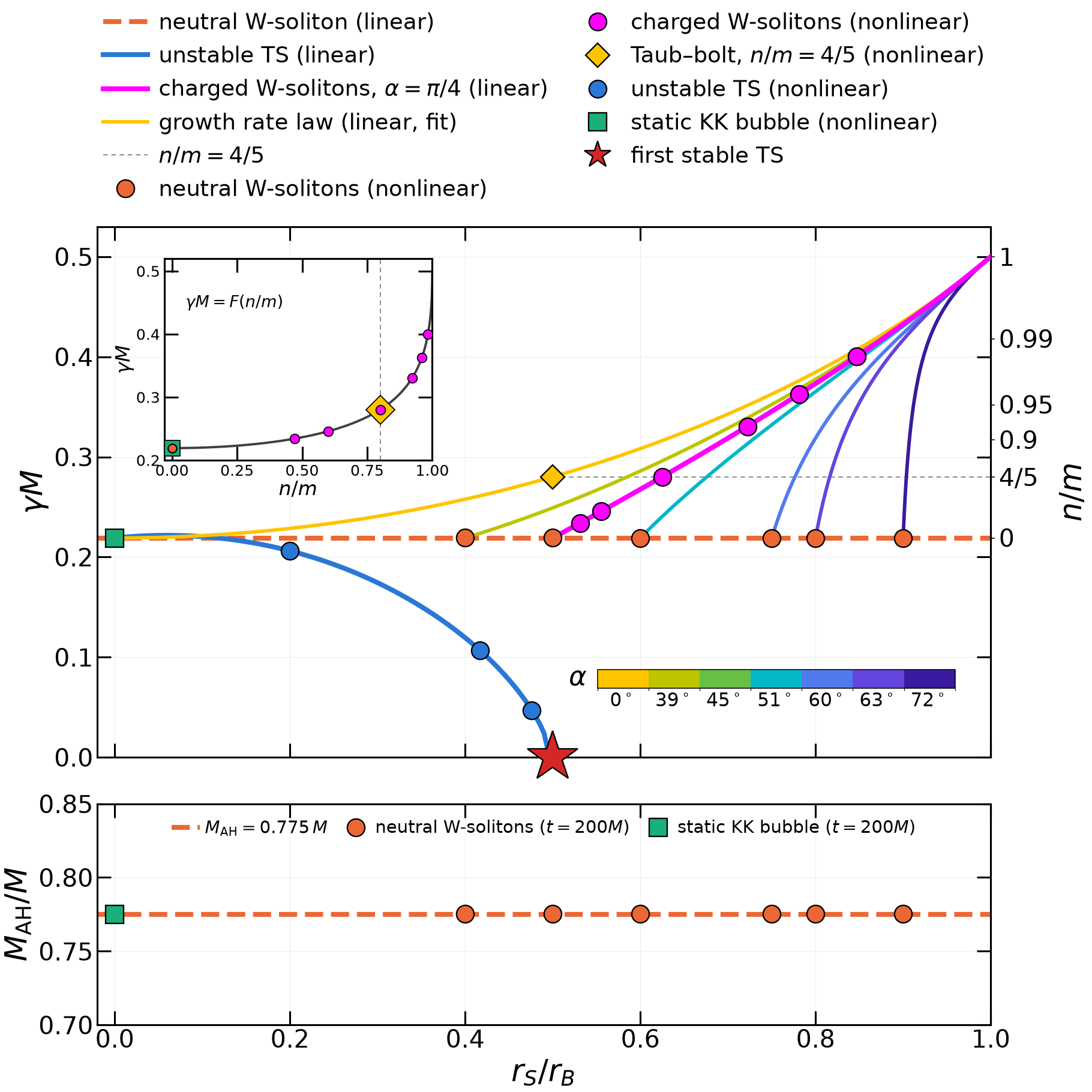}
  \caption{Universal laws of bubble instability. Top: growth rate $\gamma M$ of the unstable radial mode versus $\rS/\rB$, from linear theory (lines) and nonlinear evolutions (markers); for charged $\mathcal{W}$-solitons, $\rB$ and $\rS$ denote the largest roots of $\Delta$ and $H$, respectively. For TSs, $\gamma$ depends on $\rS/\rB$ and vanishes at the turning point $\rB=2\rS$ (star). Neutral $\mathcal{W}$-solitons are mapped onto the Kaluza--Klein bubble by an $SO(2)$ duality, and share its growth rate, $\gamma M\simeq0.219$. Charged ones are mapped onto the Taub-bolt soliton with the same charge-to-mass ratio $n/m$ (right axis), so their growth rate is a single function $\gamma M=F(n/m)$, independent of the angle $\alpha$ (colors), rising from $0.219$ to $\simeq0.5$ toward extremality (inset; diamond: Taub-bolt evolution at $n/m=4/5$). Bottom: every neutral $\mathcal{W}$-soliton collapses to the same black string as the Kaluza--Klein bubble, with $M_{\rm AH}\simeq0.775\,M$.}
\label{fig:universality_instabilty}
\end{figure}

\emph{Universality.}
For TSs, the growth rate depends strongly on $\rS/\rB$ and vanishes at the turning point $\rB=2\rS$ (Fig.~\ref{fig:universality_instabilty}, top). For neutral $\mathcal{W}$-solitons, instead, our linear analysis shows that the growth rate is the same for every member of the family, $\gamma M\simeq0.219$, and coincides with that of the Kaluza--Klein bubble~\cite{Gross:1982cv} (see Appendix~\ref{app:Wsol_linear}). Our nonlinear evolutions reproduce this value. Remarkably, even the end state is universal: every neutral $\mathcal{W}$-soliton collapses to a black string with the mass given in Eq.~\eqref{MAHuniv}, as the Kaluza--Klein bubble does (Fig.~\ref{fig:universality_instabilty}, bottom). Hence the radiated energy is also universal.

This universality has a simple origin. Up to the identification $U=\fB$, $V=\fS$, $R_0=\rB$, $\epsilon_{\rm SL}=\rS/\rB$ (in the notation of Ref.~\cite{Sarbach:2004rm}), the family~\eqref{eq:WS_metric}--\eqref{eq:WS_neutral} coincides with the electrically supported bubbles of Ref.~\cite{Sarbach:2004rm}. Upon reduction along $w$, the dilaton and the axion $A_w$ parametrize the hyperbolic plane $SL(2,\mathbb{R})/SO(2)$, and the four-dimensional Einstein equations depend on them only through its metric. Isometries of this target space therefore map solutions into solutions at the full nonlinear level, without changing the four-dimensional Einstein-frame metric. Indeed, the latter,
\begin{equation}
    ds_4^2=-\sqrt{\fB}\,dt^2+\frac{dr^2}{\sqrt{\fB}}+r^2\sqrt{\fB}\,d\Omega_2^2\,,
\end{equation}
does not depend on $\rS$. The whole family is thus the $SO(2)$ orbit of the static Kaluza--Klein bubble ($\rS=0$). Since the map acts on the full nonlinear evolution, the family inherits the unstable mode of the bubble, $\gamma=0.876/\rB$, i.e., $\gamma M\simeq0.219$ with $M=\rB/4$, as well as its end state and radiated energy. No such map exists for TSs, whose magnetic flux reduces to a four-dimensional vector rather than a scalar, which is why their instability depends on $\rS/\rB$.

\emph{Charged $\mathcal{W}$-solitons.}
The $SO(2)$ duality also acts on charged $\mathcal{W}$-solitons, but it relates solutions with the same charge-to-mass ratio $n/m=|Q|/(\sqrt2M)$, where $0\le n/m\le1$. At fixed $n/m$, varying the angle $\alpha$ rotates the charges $(P_0,P,Q_e,Q_0)$ into one another while leaving the four-dimensional Einstein-frame metric unchanged. Every charged $\mathcal{W}$-soliton is therefore dual to the $\alpha=0$ member with the same $n/m$, which carries only a Kaluza--Klein monopole charge. This member is the Euclidean Taub-bolt instanton times time, which is known to have unstable modes~\cite{Young:1983dn,Holzegel:2007zz}. As a consequence, the growth rate depends on $n/m$ alone, $\gamma M=F(n/m)$, independently of $\alpha$. Figure~\ref{fig:universality_instabilty} confirms this: the linear growth rates for $\alpha=\pi/4$, confirmed by our nonlinear evolutions, and a nonlinear evolution of the Taub-bolt soliton at $n/m=4/5$ all fall on the same curve (inset). For $n/m=0$, the Taub-bolt reduces to the Euclidean Schwarzschild solution, i.e., the static Kaluza--Klein bubble, and we recover $\gamma M\simeq0.219$. The growth rate then increases monotonically with $n/m$, reaching $\gamma M\simeq0.5$ as $n/m\to1$. All non-extremal charged $\mathcal{W}$-solitons are therefore unstable, including the one with the charges of a non-extremal charged black string ($\alpha=\pi/4$).

At extremality, $n/m=1$, the soliton becomes a supersymmetric Gibbons--Hawking center~\cite{Gibbons:1978tef}, which is expected to be marginally stable. This is compatible with the finite limit $\gamma M\to0.5$ in Fig.~\ref{fig:universality_instabilty}: as $n/m\to1$, the bolt shrinks to a point ($R_b\to0$) and the topology changes, so the unstable mode, a deformation of the bolt, has no counterpart at extremality. Any perturbation that adds energy at fixed charges breaks supersymmetry and opens a bolt, producing a soliton that is unstable on a timescale $\gamma^{-1}\simeq2M$.

\subsection{Nonlinear stability of axionic topological stars} \label{sec:axionTS}

\begin{figure}[t]
  \centering
  \includegraphics[width=\columnwidth]{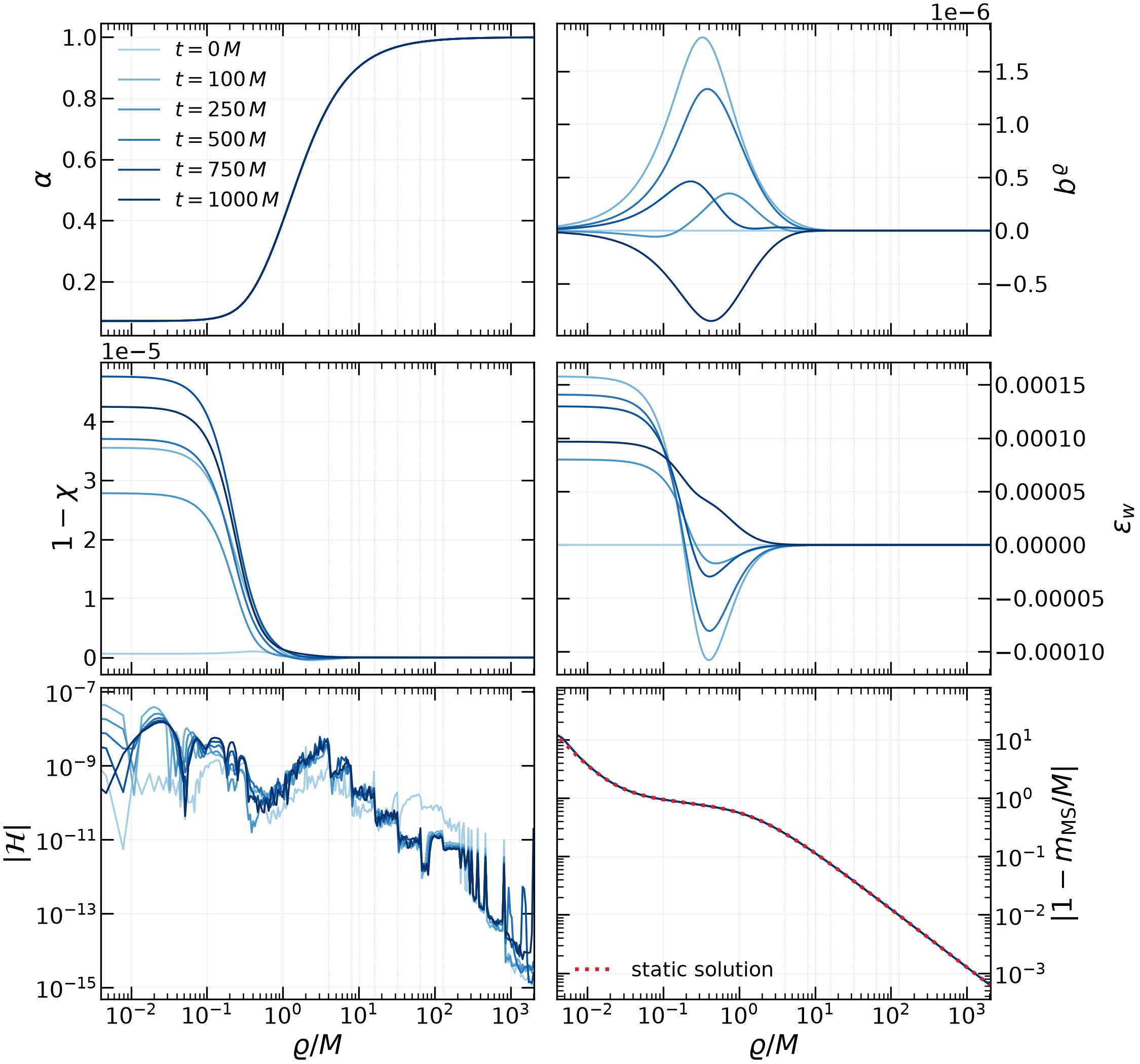}
  \caption{Nonlinear stability of a compact axionic TS with $(P/P_b,\,c/R_b)=(0.964,\,0.65)$ (the (d) marker in Fig.~
  \ref{fig:axionTS_map}), perturbed via a scalar shell with $\xi_0=0.01$. The reference metric is taken to be the same (unperturbed) axionic TS solution. The panels follow the same quantities as Fig.~\ref{fig:stability_perturbed_2nd}.}
  \label{fig:stability_axionicTS}
\end{figure}

\begin{figure}[t]
  \centering
  \includegraphics[width=\columnwidth]{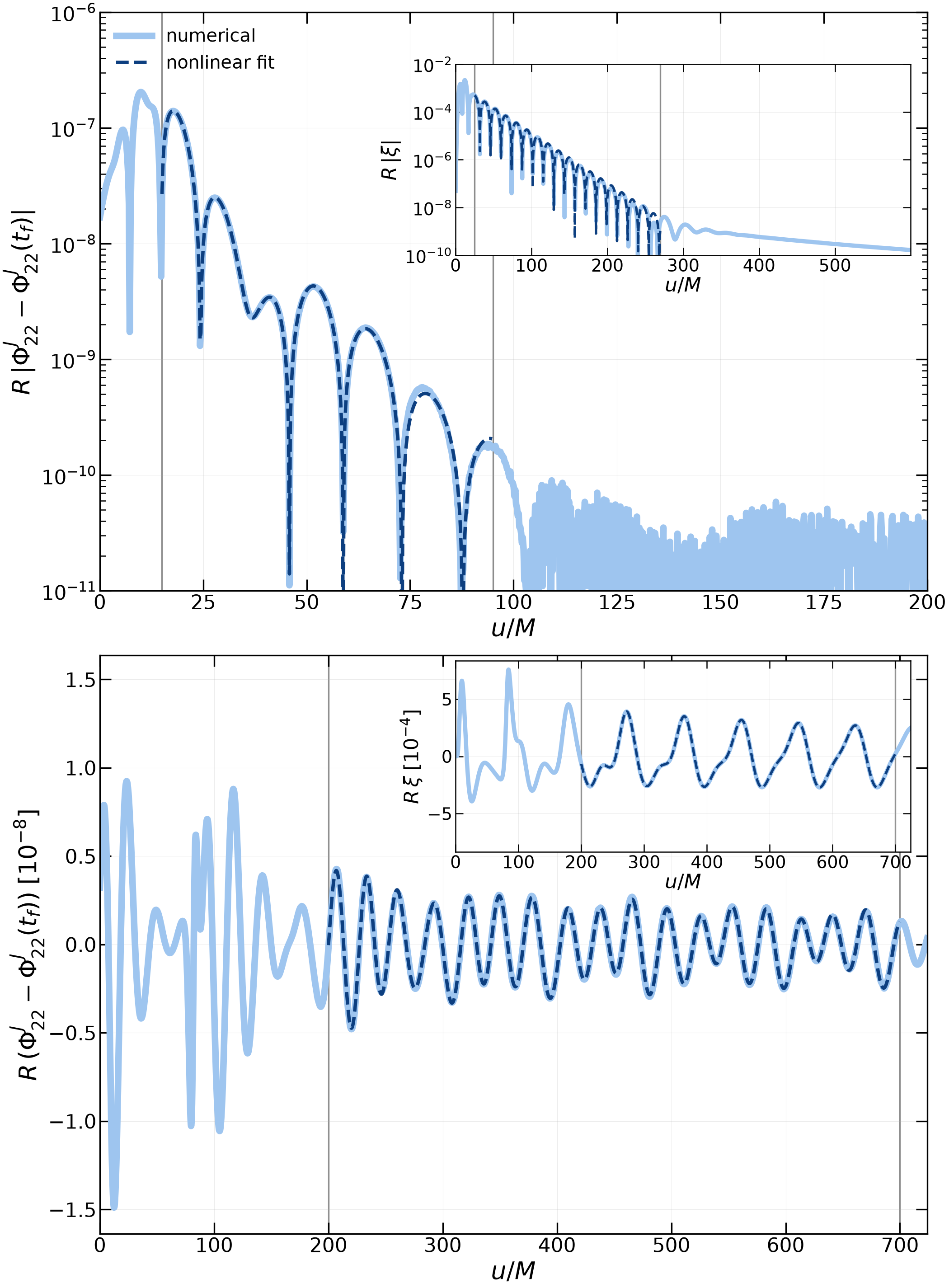}
  \caption{Nonlinear ringdown of the stable axionic TSs (a) (top) and (d) (bottom) of Fig.~\ref{fig:axionTS_map}, with $M=1$, perturbed by a scalar pulse with $\xi_0=0.01$ and $\sigma=0.5$. Main panels: breathing scalar $\Phi_{22}^J$; insets: scalar field. All signals are extrapolated to infinite extraction radius and resolution. As for TSs (Fig.~\ref{fig:TS_ringdown}), the less compact soliton (a) rings down with strongly damped modes, dominated by $\omega M\simeq0.211-0.071\,i$ ($0.226-0.048\,i$ for the scalar field). The compact soliton (d) shows echoes from long-lived modes, dominated by $\omega M\simeq0.1419-8.3\times10^{-6}\,i$ ($0.0607-7.4\times10^{-5}\,i$ for the scalar field).}
  \label{fig:axionTS_ringdown}
\end{figure}

\begin{figure}[t]
  \centering
  \includegraphics[width=\columnwidth]{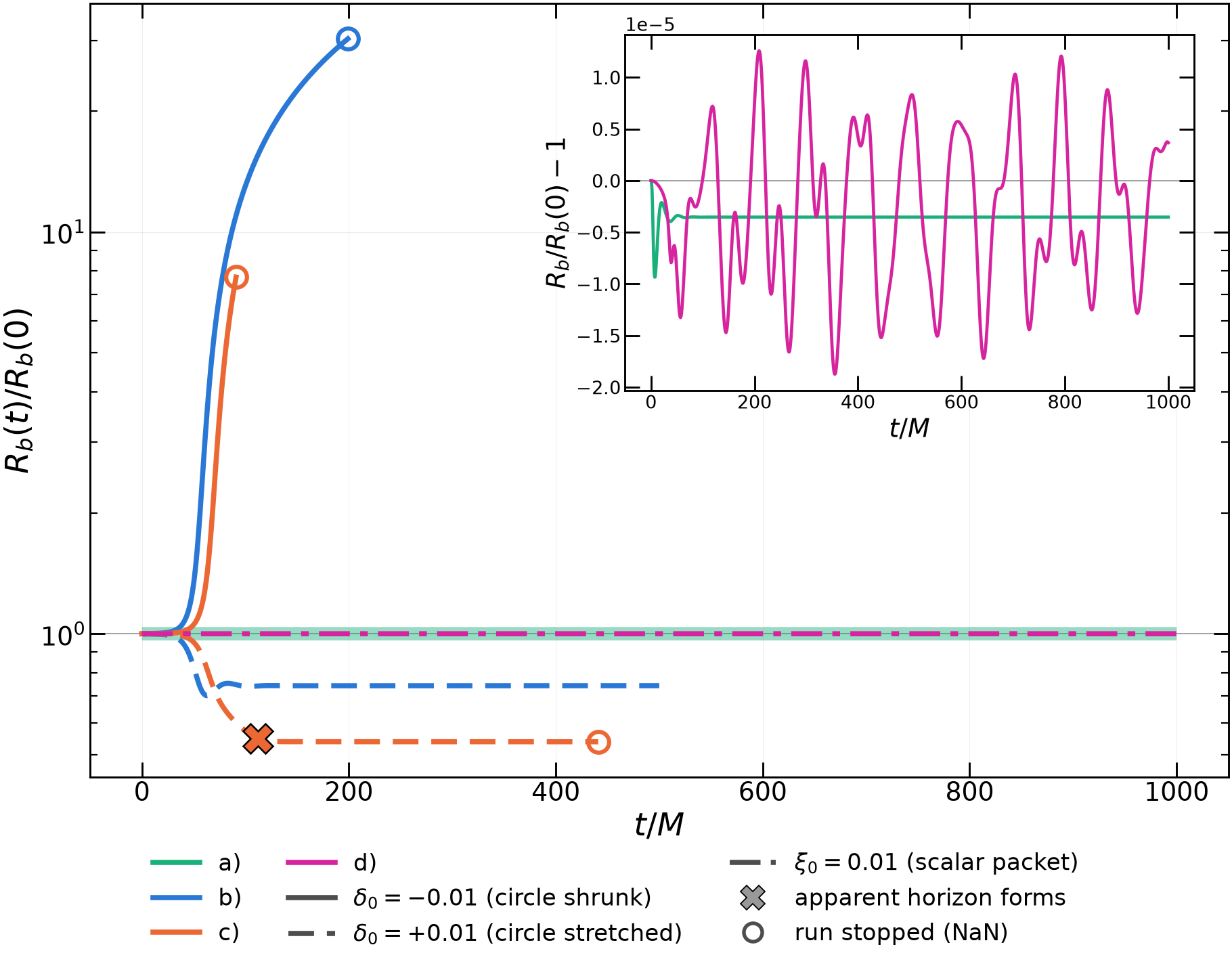}
  \caption{Bubble radius of the axionic TSs (a)--(d) of Fig.~\ref{fig:axionTS_map}. The unstable solitons (b) and (c) are perturbed by compressing (solid) or stretching (dashed) the circle; the stable ones, (a) and (d), by a scalar pulse (dash-dotted). Compression makes (b) and (c) expand without bound (circles: end of runs). Stretching makes (b) migrate to a stable axionic TS with $R_b\simeq0.74\,R_b(0)$, and (c) collapse into a magnetized black string with the same magnetic charge (cross: apparent-horizon formation). Solitons (a) and (d) remain stable up to $t=10^4M$. Inset: (a) settles after a single transient, whereas (d) keeps ringing with its long-lived trapped modes.}
  \label{fig:migration_collapse_axionTS}
\end{figure}

We evolved several axionic TSs and focus here on five representative cases, labeled by their coordinates $(P/P_b,\,c/R_b)$ in Fig.~\ref{fig:axionTS_map}.
Solitons (a) $(0.9,0.25)$, (d) $(0.964,0.65)$, and (g) $(0.9,0.75)$ lie on the stable side of the turning point; (d) and (g) also lie in the yellow region, i.e., they are stable and share the conserved charges of a near-extremal magnetized black string, with $P/M=1.32954$ and $1.31500$, respectively. Perturbed by a scalar pulse, all three remain stable up to $t=10^4M$ (Figs.~\ref{fig:stability_axionicTS} and~\ref{fig:migration_collapse_axionTS}).
Their ringdown depends on compactness. Soliton (a) settles after a single, strongly damped transient. Soliton (d), which has a stable light ring, keeps ringing with long-lived trapped modes and echoes (Fig.~\ref{fig:axionTS_ringdown}). Soliton (g) also has two light rings, but they are too close to each other to trap radiation efficiently, so its ringdown is longer than that of (a) but shows no evident echoes.
Solitons (b) $(0.6,0.25)$ and (c) $(0.6,0.75)$ lie on the unstable side. When the circle is stretched, (b) migrates to the stable axionic TS (e) with the same $(P,R_w,\Delta a)$, while (c), which lies in the black-string region, collapses into a magnetized black string (f) with the same magnetic charge and horizon mass $M_{\rm AH}=0.692M$. Both outcomes confirm the turning-point criterion of Sec.~\ref{sec:solitons}.

\subsection{Prospects on observability} \label{sec:observability}
\begin{figure*}[ht!]
  \centering
  \includegraphics[width=1\textwidth]{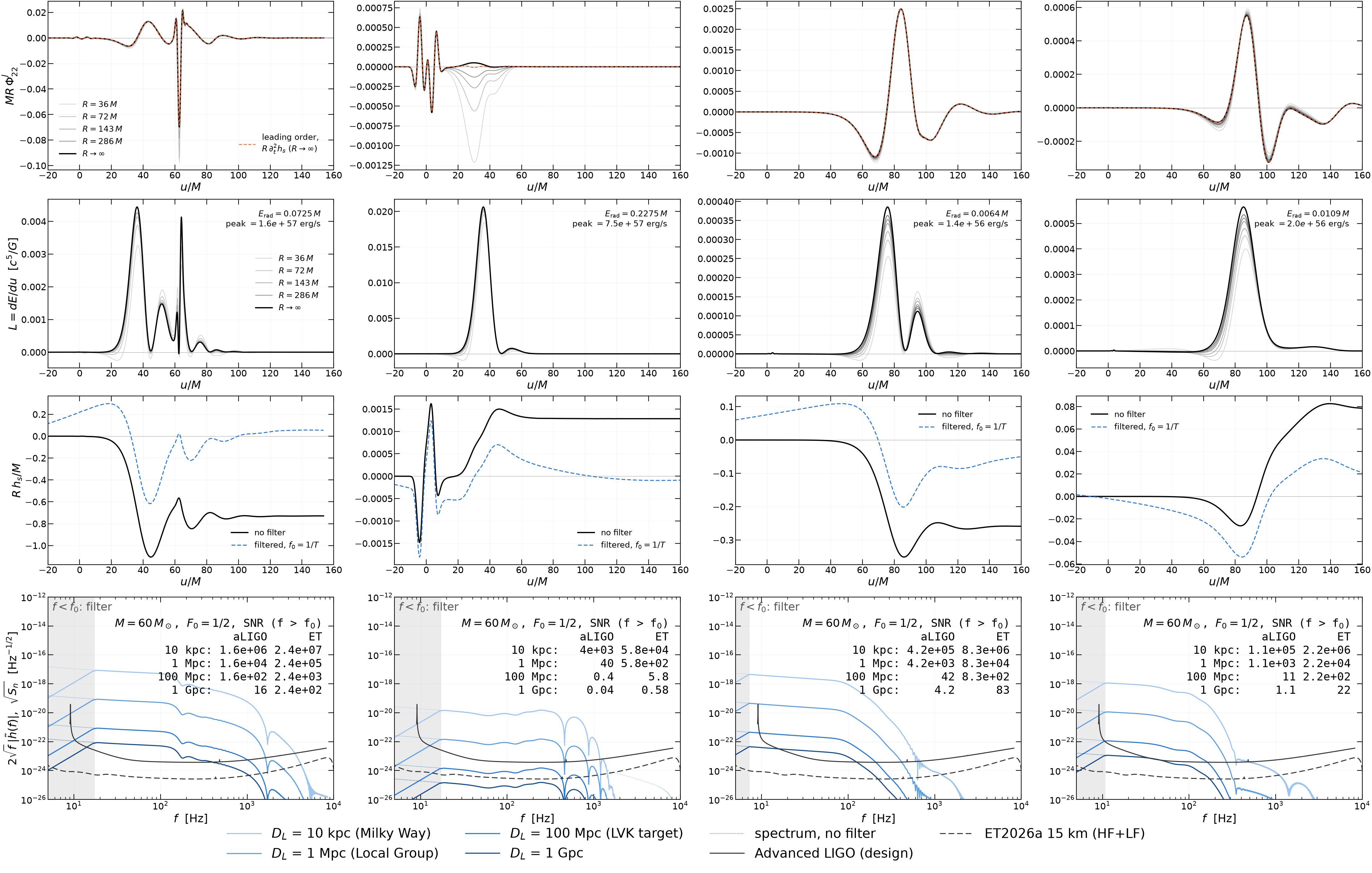}
  \caption{
  Breathing-mode radiation, for $M=60\,M_\odot$, from (left to right) the migration of an unstable TS with $\rB=5\rS$, the collapse of the neutral $\mathcal{W}$-soliton with $\rB=2\rS$, and the migration and collapse of the axionic TSs (b) and (c) of Fig.~\ref{fig:axionTS_map}. Rows, from top to bottom: breathing scalar $\Phi_{22}^J$ at several extraction radii and extrapolated to infinity; luminosity; strain $h_s$, with and without a low-frequency cutoff $f_0=1/T$; and strain spectrum, $2\sqrt{f}\,|\tilde h_s|$ , at luminosity distances $D_L=10\,{\rm kpc}$--$1\,{\rm Gpc}$, compared with the sensitivity of Advanced LIGO and of the Einstein Telescope (ET2026a configuration~\cite{ET2026a}). Insets give the radiated energy, peak luminosity, and SNR.}
  \label{fig:radiation_snr}
\end{figure*}

We now estimate whether the scalar bursts found above could be detected. We consider four representative unstable evolutions: the migration of a TS with $\rB/\rS=5$ (Sec.~\ref{sec:TS}), the collapse of the neutral $\mathcal{W}$-soliton with $\rB=2\rS$ (Sec.~\ref{sec:Wsol}), and the migration and collapse of the axionic TSs (b) and (c) of Fig.~\ref{fig:axionTS_map} (Sec.~\ref{sec:axionTS}). For illustration, we set $M=60\,M_\odot$, comparable to the binary black holes observed by LIGO--Virgo--KAGRA. Figure~\ref{fig:radiation_snr} shows the breathing scalar $\Phi_{22}^J$, the luminosity, the strain $h_s$, and its spectrum, compared with the sensitivity of Advanced LIGO and of the Einstein Telescope~\cite{ET2026a}.

These processes are extremely luminous. The migrating TS radiates $E_{\rm rad}\simeq0.073\,M$, in agreement with Eq.~\eqref{eq:migration_DM}, with peak luminosity $L\simeq1.6\times10^{57}\,{\rm erg/s}$. The collapsing $\mathcal{W}$-soliton radiates $E_{\rm rad}\simeq0.23\,M$, consistently with $M_{\rm AH}\simeq0.775\,M$, with $L\simeq7.5\times10^{57}\,{\rm erg/s}$. The axionic TSs radiate slightly less, $E_{\rm rad}\simeq0.006\,M$ (migration) and $0.011\,M$ (collapse), with $L\simeq(1.4$--$2.0)\times10^{56}\,{\rm erg/s}$. For comparison, the peak gravitational-wave luminosity of GW150914 was $\simeq3.6\times10^{56}\,{\rm erg/s}$~\cite{LIGOScientific:2016aoc}.

The signals differ in how much of this energy reaches a detector, which couples only to the dilaton, through the breathing mode in Eq.~\eqref{eq:hb}, and not to the axion. The TS burst is carried mainly by the dilaton and produces a strong signal, $MR\Phi_{22}^J\simeq0.07$ at peak, with a permanent offset in the strain, a scalar memory, because the static dilaton profile of the remnant differs from that of the initial soliton. Although the collapse of $\mathcal{W}$-solitons is more energetic, most of the energy is carried by the axion, which does not couple directly to detectors, so that $\Phi_{22}^J$ is two orders of magnitude smaller than for TSs. Axionic TSs, which carry both scalars, lie in between: their bursts are weaker than for TSs but, relative to the radiated energy, much more visible than for $\mathcal{W}$-solitons, and both also leave a scalar memory.

For optimally oriented detectors, the TS migration gives ${\rm SNR}\simeq16$ in Advanced LIGO and $\simeq240$ in the Einstein Telescope at $D_L=1\,{\rm Gpc}$, and would therefore be detectable throughout the volume probed by current detectors. The migrating and collapsing axionic TSs give ${\rm SNR}\simeq4$ and $1$ in Advanced LIGO, and $\simeq83$ and $22$ in the Einstein Telescope, at the same distance. The $\mathcal{W}$-soliton collapse gives ${\rm SNR}\simeq40$ in Advanced LIGO and $\simeq580$ in the Einstein Telescope at $1\,{\rm Mpc}$, but only $\simeq0.4$ and $6$ at $100\,{\rm Mpc}$. Most of the signal power lies at $f\sim10^2$--$10^3\,{\rm Hz}$ for $M=60\,M_\odot$, in the most sensitive band of ground-based detectors, and peak frequencies scale as $1/M$. Since we exclude frequencies below the cutoff $f_0=1/T$ set by the duration of the simulations, these estimates are conservative for the memory component.

These numbers are nevertheless optimistic upper bounds, for three reasons. First, we have assumed a massless dilaton. Without a screening mechanism, a massless modulus coupled to matter as assumed here is strongly constrained by fifth-force tests~\cite{Will:2014kxa} and, more weakly, by binary pulsars\footnote{Scalar radiation from binaries requires the two bodies to have different scalar charge-to-mass ratios. Since the dilaton couples universally to ordinary matter, such differences arise only from strong-field effects.}. In realistic compactifications, moduli are massive, and radiation below the mass gap remains confined near the source. Second, solitons with $M=60\,M_\odot$ require large orbifold numbers $k$ to keep $R_w$ above the string scale, especially for TSs, for which $\rB\le kR_w/2$. This requirement is milder for $\mathcal{W}$-solitons and axionic TSs, which can be parametrically larger than $R_w$ (Sec.~\ref{sec:solitons}); at any rate, we have checked that our results are insensitive to $k$ at fixed $M$. 
Third, and most importantly, the signals computed here require an unstable microstate as initial state. How smooth horizonless solitons form is an open question (Sec.~\ref{sec:discussion}), and an isolated unstable configuration, which decays on a timescale $\sim10M$, would in any case require fine tuning to form. A more natural scenario is that such configurations arise transiently, as intermediate states of a dynamical process. Examples are the remnant of a merger of two microstates, which may settle on a short-lived or metastable state before migrating or collapsing, or a stable soliton pushed across the turning point by accretion or by a strong perturbation. In this case, the bursts studied here would be the generic signature of the final relaxation, in the same way as the ringdown follows a binary black-hole merger. Quantifying this scenario requires simulations of microstate mergers, which we leave for future work.
Nonetheless, our results show that the nonlinear dynamics of microstate geometries produces gravitational-wave signals with no counterpart in General Relativity, monopolar breathing bursts with a scalar memory, with amplitudes comparable to those of binary black-hole mergers at the same distance.

\section{Discussion \& Outlook}
\label{sec:discussion}

We have presented the first systematic study of the nonlinear dynamics of black-hole microstate geometries, combining fully nonlinear evolutions in five dimensions, the construction of new solutions, and an analytic turning-point criterion for radial stability. We now discuss the implications for the fuzzball program and the directions this work opens.

\emph{Viable microstates.} Being smooth, horizonless and sharing the charges of a black hole is not enough for a microstate geometry to model a long-lived black hole: it must also be dynamically stable on the relevant timescales. For the known non-supersymmetric families, these requirements are in tension. TSs are stable only where they do not share the charges of a magnetized black string; neutral $\mathcal{W}$-solitons are unstable for all parameters, including the member with exactly the charges of the Schwarzschild black string; and charged $\mathcal{W}$-solitons are unstable away from extremality, where they become supersymmetric.

The axionic TSs constructed here show that this tension is not fundamental. Supported by both a magnetic flux and a Wilson line, they include, in five-dimensional Einstein--Maxwell theory, smooth solitons that are stable and share the conserved charges of a black string, as confirmed by our nonlinear evolutions. To our knowledge, these are the first non-supersymmetric microstate geometries with both properties. In minimal supergravity, however, the Chern--Simons term induces an electric charge and Kaluza--Klein momentum, which raise the extremality bound of the corresponding black strings faster than the soliton mass, and the stable branch lies just outside the black-string region. Whether stable, black-hole-like microstates exist therefore depends on the theory in which they are embedded, and topological couplings that play no role in simpler solitons can decide the outcome. Whether the window reopens in theories with more fields, such as the STU model with unequal charges or supergravities with additional vector multiplets, is an important open question, which can be addressed with the same solution-generating techniques~\cite{Chakraborty:2025ger}.

\emph{Fate of unstable microstates.} Unstable bubbles either expand without bound, as in Witten's bubble of nothing, or shrink. When the bubble shrinks, the outcome is set by its support. A sufficiently strong magnetic flux halts the collapse, and TSs migrate to the stable branch, with remnant and radiated energy fixed analytically by the conservation of $P$ and $R_w$; otherwise, they collapse into a magnetized black string. 
A Wilson line provides no barrier: neutral $\mathcal{W}$-solitons collapse into a Schwarzschild black string, and charged ones are unstable away from extremality. A smooth, horizonless geometry thus dynamically develops the very horizon it was built to replace. These instabilities are controlled by hidden dualities of the reduced theory: an $SO(2)$ duality maps all neutral $\mathcal{W}$-solitons onto the static Kaluza--Klein bubble, making their growth rate, end state and radiated energy universal, and maps charged ones onto the Taub-bolt soliton with the same charge-to-mass ratio, which alone sets their growth rate. More generally, symmetries of the reduced sigma model relate the dynamics of different microstates, so that a single evolution can determine the fate of an entire family.

Migration shows that an unstable, collapsing microstate geometry can settle into another horizonless configuration rather than a black object. This challenges a common expectation, namely that a sufficiently compact, unstable horizonless object must collapse into a black hole when perturbed. Unstable neutron and boson stars can also migrate to their stable branch~\cite{Font:2001ew,Seidel:1990jh,Liebling:2012fv}, but here there is no matter: the structure at the horizon scale is supported only by topology and flux, and the collapse reorganizes it without forming a horizon. Conservation laws fix where a migrating soliton would go, but only the evolution decides whether it gets there. The TS with $\rS/\rB=0.2$ sheds $1/14$ of its mass and leaves the black-string region. The one with $\rS/\rB=0.1$ instead collapses, even though a stable partner with the same $(P,R_w)$ exists.

How should these instabilities be interpreted? Classical microstate geometries describe highly coherent states, much as a classical electromagnetic wave describes a coherent state of photons. A black hole evaporates, so its microstates must have decay channels, and a coherent state is expected to relax collectively, in a fast, laser-like burst, whereas a typical microstate should radiate slowly and incoherently~\cite{Chowdhury:2007jx}. From this perspective, the instabilities found here are not evidence against the solitons as microstates, but a manifestation of their coherence. They show that the known non-supersymmetric, spherically symmetric solitons are highly atypical, which is perhaps unsurprising given the symmetry imposed, and that they are poor models of a long-lived black-hole exterior. We stress, however, that the instability should not be identified with Hawking emission. It acts on a dynamical timescale, $\gamma^{-1}=\mathcal{O}(1\text{--}10)\,M$, rather than $\sim M^3/\ell_{\rm P}^2$. Moreover, unlike the ergoregion instability of non-extremal microstates, 
whose spectrum and rate match the emission from the dual CFT state~\cite{Chowdhury:2007jx} (see also~\cite{Cardoso:2005gj,Bena:2019azk}), the radial mode here is a non-oscillating instability of the static bubble of nothing dressed with flux. It reduces to that of the Kaluza--Klein bubble when the flux vanishes, and is related by a double Wick rotation to the Gregory--Laflamme instability of the magnetized black string~\cite{Emparan:2025ymx}. It can also drive the bubble to expand and eat up the spacetime, which is hard to interpret as the decay of any state. A microscopic interpretation of these instabilities remains an open question, as does that of the stable solitons outside the black-string region. Less symmetric, multi-bubble solutions are expected to be less coherent, and it will be interesting to test whether their instability timescale grows accordingly. Our results therefore do not invalidate the fuzzball paradigm. Rather, they show that dynamical stability is an additional criterion for a microstate geometry to describe a long-lived black hole, and that this criterion can be met: stable, black-hole-like microstate geometries exist away from supersymmetry.

\emph{Radiation.} In four-dimensional General Relativity, Birkhoff's theorem forbids spherically symmetric radiation. Here, instead, the nonlinear dynamics produces strong monopolar bursts in the dilaton and axion channels, carrying up to $\simeq23\%$ of the mass with peak luminosities $\sim10^{57}\,{\rm erg/s}$. Only the dilaton couples to detectors, through a breathing-mode gravitational wave with a scalar memory, so that migrating TSs are far more visible than collapsing $\mathcal{W}$-solitons despite radiating less energy. For a massless dilaton, these signals would be detectable by current detectors up to Gpc distances (Sec.~\ref{sec:observability}). These estimates are upper bounds: in realistic compactifications moduli are massive, and radiation below the mass gap remains confined, possibly forming long-lived scalar clouds around the remnant~\cite{Bah:2025vbr}. Including a moduli potential is a natural next step. 
Such signals would probe the internal structure of microstates independently of the light-ring and echo signatures~\cite{Ikeda:2021uvc,Dima:2024cok,Dima:2025tjz} and of the tidal response~\cite{Bianchi:2026lwm} studied so far.

\emph{Beyond spherical symmetry.} Our stability results concern radial perturbations with zero Kaluza--Klein momentum. The stable axionic TSs must also be tested against non-spherical perturbations, against modes with Kaluza--Klein momentum, which drive the Gregory--Laflamme instability of black strings~\cite{Gregory:1993vy}, and against the nonlinear instabilities suggested for ultracompact objects with stable light rings~\cite{Keir:2014oka,Cardoso:2014sna}. 
These tests are within reach of our framework: breaking the $U(1)$ symmetry or imposing axisymmetry in the remaining four dimensions leads to a $2+1$ problem, to which the key ingredient of our approach, a non-coordinate basis with a reference metric of the same topology as the initial data, is expected to carry over.

Likewise, the black strings formed in the collapse are Gregory--Laflamme unstable when their horizon is small compared to the circle, and their evolution requires breaking the $U(1)$ symmetry~\cite{Lehner:2010pn}. Since magnetized black strings share the charges of stable axionic TSs, an intriguing possibility is that a Gregory--Laflamme pinch-off, which passes through a singular stage and can therefore change the topology, ends in such a soliton.

Our ultracompact TSs and axionic TSs, which have a stable light ring, keep ringing with long-lived trapped modes but show no sign of instability up to $t\sim10^4M$. Preliminary results also indicate that the trapped radiation slightly shifts the mode frequencies, dressing the soliton until it leaks out. Much longer evolutions, now within reach of our framework, could determine whether the conjectured light-ring instability operates in microstate geometries, on what timescale, and how such nonlinear dressing imprints on the ringdown and echoes.

\emph{Toward realistic microstates.} Our framework applies to any microstate geometry for which initial data are available, and can determine whether it is dynamically viable and, if not, identify its end state. Natural targets include rotating TSs~\cite{Bianchi:2025uis,Heidmann:2025pbb,Bianchi:2026lwm},
and other rotating fuzzballs~\cite{Bena:2025usu,Bianchi:2026lwm},
Schwarzschild-like and Kerr-like topological solitons~\cite{Bah:2022yji,Bah:2023ows}, non-BPS bubbling geometries~\cite{Bah:2021owp,Heidmann:2021cms},
and eventually multicenter solutions and superstrata~\cite{Bena:2005va,Bena:2016ypk}, which require $2+1$ or $3+1$ evolutions. A systematic survey of this kind would give the fuzzball program a dynamical selection criterion, complementary to the existence and counting arguments on which it currently rests. A longer-term goal is the coalescence of two microstate geometries, which would provide first-principles inspiral-merger-ringdown waveforms for a quantum-gravity model of black holes, in place of the phenomenological models used so far to search for horizon-scale structure~\cite{Cardoso:2019rvt,Mayerson:2020tpn,Maggio:2021ans}. Such simulations would determine whether the merger of two microstates produces a microstate or a black hole, whether echoes survive, and how much energy is carried by the scalar channels identified here. Head-on collisions, which preserve an $SO(2)\times U(1)$ symmetry and reduce to a $2+1$ problem, are a natural first step, as for boson stars~\cite{Palenzuela:2007dm}.

\emph{Formation.} Finally, a fundamental open question is whether such solitons can form dynamically. Their spatial topology differs from that of standard initial data on $\mathbb{R}^3\times S^1$, and classical evolution of smooth data cannot change the spatial topology without developing singularities~\cite{Geroch:1967fs}, so microstates cannot form from the classical collapse of ordinary matter. Possible routes include quantum tunneling, as in the nucleation of Kaluza--Klein bubbles~\cite{Witten:1981gj} or of microstates from collapsing shells~\cite{Bena:2020yii}; transitions through a singular intermediate stage, such as the pinch-off of a Gregory--Laflamme-unstable black string~\cite{Lehner:2010pn,Bah:2021irr}; or initial data that already contain bubbles. Determining which of these is realized would clarify whether horizonless microstates can exist as astrophysical objects or remain a quantum description of black holes that never manifests classically. Numerical relativity in supergravity, as developed here, is well suited to answer this question.


\begin{acknowledgments}
We thank Katy Clough for illuminating discussions on non-coordinate frames and their use in regularizing singular coordinate charts, and Ibou Bah, Iosif Bena, Massimo Bianchi, Roberto Emparan, Pierre Heidmann, Jorge Santos, and Helvi Witek for useful conversations and comments on the draft.
We acknowledge financial support from the MUR FIS2 Advanced Grant ET-NOW (CUP:~B53C25001080001) and from the INFN TEONGRAV initiative.
A.D. acknowledges financial support from Sapienza University of Rome through the grant ``Avvio alla Ricerca -- Tipo 2'' (Bando 2025), project ``Investigating the Black Hole Microstructure'', protocol No.~AR225199BF317FA8.
M.M. acknowledges financial support from FCT -- Funda\c{c}\~ao para a Ci\^encia e a Tecnologia, I.P., through the ERC-Portugal program Project ``GravNewFields'', and from the Center for Astrophysics and Gravitation (CENTRA/IST/ULisboa) through grants No.~\href{https://doi.org/10.54499/UID/PRR/00099/2025}{UID/PRR/00099/2025} and No.~\href{https://doi.org/10.54499/UID/00099/2025}{UID/00099/2025}.
This project was made possible through the support of Grant 63845 from the John Templeton Foundation. The opinions expressed in this publication are those of the authors and do not necessarily reflect the views of the John Templeton Foundation.
Numerical computations were performed in part on the Vera and CHRONOS clusters, supported by the Italian Ministry of Research and by Sapienza University of Rome.
\end{acknowledgments}

\bibliographystyle{apsrev4-1}
\bibliography{references}

\newpage
\appendix
\section{Axionic topological stars in minimal supergravity}
\label{app:axTS_sugra}

In minimal supergravity ($\lamCS=-1$), axionic TSs cannot be obtained from the ansatz~\eqref{eq:axTS_metric}--\eqref{eq:axTS_gauge}, because the Chern--Simons term induces an electric field and Kaluza--Klein momentum (Sec.~\ref{sec:methods}). Instead, we construct them with the solution-generating technique of Ref.~\cite{Chakraborty:2025ger}, whose notation we closely follow.

\paragraph*{Solution-generating technique.}
We embed minimal supergravity in the STU model. Stationary solutions with commuting Killing vectors $\partial_t$ and $\partial_w$ can be written as [Eq.~(2.3) of Ref.~\cite{Chakraborty:2025ger}, with $\psi\to w$]
\begin{align}
    ds_5^2&=-\frac{\left(dt+\mu(dw+\omega_w)+\omega_t\right)^2}{(Z_1Z_2Z_3)^{2/3}}\nonumber\\
    &\quad+(Z_1Z_2Z_3)^{1/3}\left[\frac{(dw+\omega_w)^2}{Z_0}+Z_0\,ds_3^2\right],\\
    A^I&=A^I_t\left(dt+\mu(dw+\omega_w)+\omega_t\right)+A^I_w(dw+\omega_w)+a^I\,,
\end{align}
where $ds_3^2$ is a three-dimensional base, $\omega_{t,w}$ and $a^I$ are one-forms on it, and minimal supergravity corresponds to $Z_1=Z_2=Z_3$ and $A^1=A^2=A^3=A$. Reducing along $t$ and $w$ gives a three-dimensional sigma model on $SO(4,4)/[SO(2,2)\times SO(2,2)]$. The scalars are collected in a coset matrix $\mathcal{M}$, and the one-forms, after dualization, in a matrix-valued one-form $\mathcal{N}$. A global transformation $g\in SO(4,4)$ acts as
\begin{equation}
    \mathcal{M}\to g^T\mathcal{M}\,g\,,\qquad \mathcal{N}\to g^{-1}\mathcal{N}\,g\,,
\end{equation}
and leaves the base $ds_3^2$ unchanged. The transformations that preserve $\mathbb{R}^{1,3}\times S^1$ asymptotics form a twelve-dimensional subgroup, generated by the $\mathcal{P}$, $\mathcal{Z}$ and $\mathcal{W}$ groups of Eqs.~(3.15)--(3.17) of Ref.~\cite{Chakraborty:2025ger}.

\paragraph*{Seed and transformation.}
We start from the static Kaluza--Klein bubble,
\begin{align}
    Z_0&=\frac{r}{r-2m}\,,\quad Z_I=1\,,\quad \mu=A^I=a^I=\omega_t=\omega_w=0\,,\nonumber\\
    ds_3^2&=dr^2+r(r-2m)\,d\Omega_2^2\,,
\end{align}
which is smooth at ${\rB}=2m$ for $R_w=4m$. Its coset matrix $\mathcal{M}_0$ follows from Eq.~(3.11) of Ref.~\cite{Chakraborty:2025ger}, and $\mathcal{N}_0=2m\cos\theta\,d\phi\;\mathrm{diag}(D,-D)$, with $D=\mathrm{diag}(0,1,0,1)$. Since $\mathcal{M}_0$ depends on $r$ only through $Z_0$, every transformed solution is algebraic in $r$. We act with
\begin{align}
    g=&g_{\mathcal{P}}(\delta)\,g_{\mathcal{W}}(\alpha)\,e^{x_1(\mathcal{O}_{+1}+\mathcal{O}_{-1})}\,e^{x_2(\mathcal{O}_{+2}-\mathcal{O}_{-2})}\nonumber\\
    &e^{x_3(\mathcal{X}_++\mathcal{X}_-)}\,e^{x_4\sum_I(\mathcal{Z}_{+I}+\mathcal{Z}_{-I})}\,,
    \label{eq:axTS_g}
\end{align}
where $g_{\mathcal{P}}$ and $g_{\mathcal{W}}$ are given in Eqs.~(3.15) and (3.17) of Ref.~\cite{Chakraborty:2025ger}, with equal parameters $\delta_I=\delta$ and $\alpha_I=\alpha$, and $\delta_4=\alpha_4=0$. Equal parameters keep the solution in minimal supergravity. The $\mathcal{P}$ boost generates the magnetic flux of the TS, and the $\mathcal{W}$ rotation generates the Wilson line. On its own, the $\mathcal{W}$ rotation would also generate a Kaluza--Klein monopole charge, since it rotates $(P_0,P,Q_e,Q_0)$ into one another, as for the charged $\mathcal{W}$-solitons. The remaining factors are used to impose
\begin{equation}
    P_0=0\,,\qquad \omega_t\big|_{r\to\infty}=0\,,\qquad \mu({\rB})=0\,.
    \label{eq:axTS_conditions}
\end{equation}
These conditions remove, respectively, the Kaluza--Klein monopole charge, the NUT charge along $t$ (whose absence ensures there are no closed timelike curves at infinity), and the singularity at the bubble. We solve them numerically for $x_{1,\dots,4}$. The result is a three-parameter family labeled by $(m,\delta,\alpha)$, which matches the parameter count $({{R_b}},P,c)$ of the Einstein--Maxwell case. It reduces to the TS for $\alpha=0$ and to the neutral $\mathcal{W}$-solitons for $\delta=0$. We verified that $Z_0Z_1Z_2Z_3>0$ and all fields are finite for $r>{\rB}$.

\paragraph*{Physical quantities.}
The five-dimensional fields are reconstructed from $\mathcal{M}=g^T\mathcal{M}_0\,g$ and $\mathcal{N}=g^{-1}\mathcal{N}_0\,g$ through Eqs.~(2.26) and (2.28) of Ref.~\cite{Chakraborty:2025ger}. At large $r$,
\begin{align}
    Z_0Z_1Z_2Z_3&\simeq1+\frac{4M}{r}\,,\qquad A_t\simeq-\frac{Q_e}{r}\,,\nonumber\\ \mu&\simeq-\frac{Q_0}{r}\,,\qquad a\simeq-P\cos\theta\,d\phi\,,
\end{align}
which define the mass $M$, the electric charge $Q_e$, the Kaluza--Klein momentum $Q_0$, and the magnetic charge $P$. The radius of the circle is fixed by smoothness at ${\rB}$:
\begin{equation}
    R_w=2\lim_{r\to {\rB}}\sqrt{\frac{(r-{\rB})^2\,g_{rr}}{g_{ww}}}\,.
\end{equation}
The Wilson line is $\Delta a=\left.(A_w+\mu A_t)\right|_{{\rB}}^{\infty}$, the gauge-invariant holonomy of $A$ along the circle. Integrating Maxwell's equation from the bubble, where the electric flux vanishes, gives
\begin{equation}
    Q_e=2P\,\Delta a\,,
\end{equation}
so the electric charge is determined by the flux and the Wilson line. The solution therefore has the conserved charges $(M,P,Q_e,Q_0)$, with $P_0=0$.

\paragraph*{Turning points and black strings.}
At fixed $R_w$, turning points are located as in Eq.~\eqref{eq:turningpoint}, using $(\delta,\alpha)$ as coordinates on the family. As in Einstein--Maxwell theory, the turning-point curve starts at the TS point $\rB=2\rS$ ($\alpha=0$) and moves to lower $P/M$ as $\alpha$ increases.

To compare with black strings, we generate the non-extremal black strings with the same $(M,P,Q_e,Q_0)$ and $P_0=0$ in the same way. We start from the Schwarzschild black string, $Z_0=Z_I=(1-2m/r)^{-1/2}$, and apply $\mathcal{P}$, $\mathcal{X}$, $\mathcal{Z}$, $\mathcal{O}_1$, $\mathcal{W}$ and $\mathcal{O}_2$ transformations, with $\omega_t$ and $\omega_w$ required to vanish asymptotically. For each soliton, we then search numerically for a regular black string with the same $(P/M,Q_e/M,Q_0/M)$.

On the stable side of the turning point, we find no regular black string with the same $(M,P,Q_e,Q_0)$. Near the turning point, the maximal charge-to-mass ratios of black strings fall short of the soliton values by up to $\simeq6\%$. Deeper in the stable branch, the gap closes asymptotically, as the solitons approach the extremal magnetized black string, $P/M\to4/3$. Black strings with the same charges exist only well inside the unstable branch. Since this conclusion rests on a numerical search, it is not a proof. It nonetheless indicates that the stable solitons lie outside the black-string region, but asymptotically close to it.

\section{BSSN formulation of $D=5$ Einstein--Maxwell--Chern--Simons theory}
\label{app:BSSN}

In this appendix we give the full evolution system of Sec.~\ref{sec:BSSN}: first in the coordinate basis, then its conversion to the non-coordinate frame~\eqref{eq:gen_frame}. We use the conformal decomposition~\eqref{eq:conformal_metric}, $\tgam_{ij}=\chi^2\gamma_{ij}$, and a time-independent (but non-flat) reference metric $\hgam_{ij}$. Indices of tilded quantities are raised and lowered with $\tgam_{ij}$, $\tD_i$ is the covariant derivative of $\tgam_{ij}$ and $\hD_i$ that of $\hgam_{ij}$.

\subsection{Auxiliary quantities}

All derivatives are written in terms of $\hD_i$ and of the tensor
\begin{equation}
  \begin{aligned}
  \Delta^i{}_{jk}&=\tGam^i_{jk}-\hGam^i_{jk}
  =\tfrac12\,\tgam^{il}\big(\hD_j\tgam_{lk}+\hD_k\tgam_{lj}-\hD_l\tgam_{jk}\big),
  \\
  \Delta^i&=\tgam^{jk}\Delta^i{}_{jk},
  \qquad
  \Delta_{ijk}=\tgam_{il}\Delta^l{}_{jk},
  \end{aligned}
\end{equation}
so that every term is manifestly a tensor. For a scalar $\varphi$, $\tD_i\tD_j\varphi=\hD_i\hD_j\varphi-\Delta^k{}_{ij}\partial_k\varphi$ and $\tD^2\varphi=\tgam^{ij}\hD_i\hD_j\varphi-\Delta^k\partial_k\varphi$. The Lagrangian condition $\det\tgam=\det\hgam$ gives $\Delta^k{}_{kj}=0$, so that $\tD_i$ and $\hD_i$ have the same divergence. The conformal Ricci tensor is
\begin{align}
  \tilde R_{ij}={}&-\tfrac12\tgam^{kl}\hD_k\hD_l\tgam_{ij}
    +\tgam_{k(i}\hD_{j)}\tLam^k
    +\Delta^k\Delta_{(ij)k}
    \nonumber\\
    &+\tgam^{kl}\big(2\Delta^m{}_{k(i}\Delta_{j)ml}+\Delta^m{}_{ik}\Delta_{mjl}\big)
    \nonumber\\
    &+\tgam^{kl}\tgam_{m(i}\hat R^m{}_{|k|j)l}\,,
  \label{eq:BSSN_Ricci}
\end{align}
where $\hat R^i{}_{jkl}$ is the Riemann tensor of $\hgam_{ij}$, and the evolved $\tLam^i$ appears only under the derivative, $\Delta^i$ everywhere else. Finally, $\tilde B^{ij}=\tgam^{ik}\tgam^{jl}B_{kl}$, $\tE_i=\tgam_{ij}\tE^j$, and $\hat\epsilon^{ijkl}=[ijkl]/\sqrt{\det\hgam}$, with $[ijkl]$ the alternating symbol, so that $\epsilon^{ijkl}=\chi^{4}\hat\epsilon^{ijkl}$.

\subsection{Matter sources}

Consistently with the field equations~\eqref{eq:D5EMCS_fieldeqs_einstein}, the Maxwell and scalar stress-energy tensors enter with weights $3/2$ and $1/2$. Below, for $X\in\lbrace\rho,S,S_i,S_{ij}\rbrace$, we write $\tfrac32X\equiv\tfrac32X^{(F)}+\tfrac12X^{(\xi)}$, so that the matter terms of Eqs.~\eqref{eq:ADM_kappa}--\eqref{eq:con_M} keep their form. In conformal variables, the Maxwell contributions are
\begin{align}
  \rho^{(F)}&=\tfrac12\chi^6\,\tgam_{ij}\tE^i\tE^j+\tfrac14\chi^4\,\tilde B^{ij}B_{ij}\,,
  \nonumber\\
  S^{(F)}&=\chi^6\,\tgam_{ij}\tE^i\tE^j\,,
  \qquad
  S^{(F)}_i=\chi^4\,\tE^jB_{ij}\,,
  \nonumber\\
  \chi^2\TF{S^{(F)}_{ij}}&=\TF{-\chi^6\,\tE_i\tE_j+\chi^4\,\tgam^{kl}B_{ik}B_{jl}}\,,
\end{align}
and the scalar contributions, with $K_\xi=\Lie_n\xi$, are
\begin{align}
  \rho^{(\xi)}&=\tfrac12K_\xi^2+\tfrac12\chi^2\,\tgam^{ij}\partial_i\xi\,\partial_j\xi\,,
  \nonumber\\
  S^{(\xi)}&=2K_\xi^2-\chi^2\,\tgam^{ij}\partial_i\xi\,\partial_j\xi\,,
  \qquad
  S^{(\xi)}_i=-K_\xi\,\partial_i\xi\,,
  \nonumber\\
  \chi^2\TF{S^{(\xi)}_{ij}}&=\TF{\chi^2\,\partial_i\xi\,\partial_j\xi}\,,
\end{align}
where $\TF{\cdot}$ denotes the trace-free part with respect to $\tgam_{ij}$.

\subsection{Evolution equations}

The geometric sector reads
\begin{align}
  \d_t\chi &=\beta^k\d_k\chi+\frac{\chi}{4}\big(\alpha K-\hD_k\beta^k\big)
  \,,
  \label{eq:BSSN_chi}
  \\[4pt]
  \d_t\tgam_{ij} &= \beta^k\hD_k\tgam_{ij}
   +\tgam_{kj}\hD_i\beta^k
   +\tgam_{ik}\hD_j\beta^k
   \nonumber\\ &\quad
   -\tfrac12\tgam_{ij}\hD_k\beta^k
   -2\alpha\tA_{ij}
   \,,
  \label{eq:BSSN_tgam}
  \\[4pt]
  \d_tK &= \beta^k\d_kK-\chi^2\tD^2\alpha+2\chi\,\tgam^{kl}\d_k\chi\,\d_l\alpha
   \nonumber\\ &\quad
   +\alpha\Big[\tA_{ij}\tA^{ij}+\tfrac14K^2
   +\rho+\tfrac12 S\Big]
  \,,
  \label{eq:BSSN_K}
  \\[4pt]
  \d_t\tA_{ij} &= \beta^k\hD_k\tA_{ij}+\tA_{kj}\hD_i\beta^k
    +\tA_{ik}\hD_j\beta^k-\tfrac12\tA_{ij}\hD_k\beta^k
    \nonumber\\ &\quad
    +\alpha\big(K\tA_{ij}-2\tA_{ik}\tA^k{}_j\big)+\TF{\Sigma_{ij}},
    \nonumber\\
  \Sigma_{ij} &= -\chi^2\tD_i\tD_j\alpha
    -2\chi\,\d_{(i}\chi\,\d_{j)}\alpha
    +\alpha\chi^2\tilde R_{ij}
    \nonumber\\ &\quad
    +2\alpha\chi\,\tD_i\tD_j\chi
    -\tfrac32\alpha\chi^2 S_{ij}
  \,,
  \label{eq:BSSN_tAij}
  \\[4pt]
  \d_t\tLam^i &= \tgam^{jk}\hD_j\hD_k\beta^i
    -\tgam^{jk}\hat R^i{}_{jkl}\beta^l
    +\beta^j\hD_j\tLam^i
    -\tLam^j\hD_j\beta^i
  \nonumber\\ &\quad
    +\tfrac12\tgam^{ij}\d_j\hD_k\beta^k
    +\tfrac12\tLam^i\hD_k\beta^k
  \nonumber\\ &\quad
    -2\tA^{ij}\d_j\alpha
    +(2-\mu_\Lambda)\,\alpha\,\Delta^i{}_{jk}\tA^{jk}
    -\mu_\Lambda\,\alpha\,\hD_j\tA^{ij}
  \nonumber\\ &\quad
    -(2-\mu_\Lambda)\,\alpha\Big[\frac{4}{\chi}\tA^{ij}\d_j\chi
      +\tfrac34\tgam^{ij}\d_jK
  \nonumber\\ &\quad
      +\tfrac32\tgam^{ij}S_j\Big]
  \,.
  \label{eq:BSSN_tLam}
\end{align}
In Eq.~\eqref{eq:BSSN_tLam}, the divergence $-2\alpha\tD_j\tA^{ij}$ arising from the time derivative of $\Delta^i$ has been replaced, with weight $(2-\mu_\Lambda)/2$, by its value on the momentum constraint; $\mu_\Lambda=0$ is the standard, fully substituted form, which we use throughout. The Maxwell and scalar sectors read
\begin{align}
  \d_t\tE^i &= \beta^j\hD_j\tE^i-\tE^j\hD_j\beta^i+\tE^i\hD_k\beta^k
  \nonumber\\ &\quad
    -\hD_j\big(\alpha\tilde B^{ji}\big)
    +\lamCS\,\alpha\chi^2\,\hat\epsilon^{ijkl}\tE_jB_{kl}
  \,,
  \label{eq:BSSN_E}\\[4pt]
  \d_tB_{ij} &= -\d_i\mathfrak E_j+\d_j\mathfrak E_i\,,
  \qquad \mathfrak E_j=\alpha\chi^2\tE_j-\beta^kB_{kj}\,,
  \label{eq:BSSN_B}\\[4pt]
  \d_t\xi &= \beta^k\d_k\xi+\alpha K_\xi\,,
  \label{eq:BSSN_xi}\\[4pt]
  \d_tK_\xi &= \beta^k\d_kK_\xi+\alpha KK_\xi
    +\alpha\chi^2\tD^2\xi
  \nonumber\\ &\quad
    +\chi^2\tgam^{ij}\d_i\alpha\,\d_j\xi
    -2\alpha\chi\,\tgam^{ij}\d_i\chi\,\d_j\xi\,.
  \label{eq:BSSN_Kxi}
\end{align}
In Eq.~\eqref{eq:BSSN_E} the $\alpha KE^i$ term of Eq.~\eqref{eq:ADM_E} has been absorbed by the densitization $\tE^i=\chi^{-4}E^i=\sqrt{\det\gamma/\det\hgam}\,E^i$, and the flux $D_j(\alpha B^{ji})$ has become a divergence with respect to $\hD$, in which all powers of $\chi$ cancel. In Eq.~\eqref{eq:BSSN_B} the shift has been folded into the curl using $\Lie_\beta B=d(i_\beta B)+i_\beta dB$ and $dB=0$, so that Faraday's law preserves the constraint $\CB=0$ exactly rather than merely propagating it.

Finally, we use $1+\log$ slicing and an integrated Gamma-driver shift condition,
\begin{align}
  \d_t\alpha &= \beta^k\d_k\alpha-2\alpha K\,,
  \label{eq:BSSN_alpha}\\[4pt]
  \d_t\beta^i &= \mu_S\,\alpha^p\,\tLam^i-\eta\,\beta^i+\beta^k\hD_k\beta^i\,,
  \label{eq:BSSN_beta}
\end{align}
with $\mu_S=1/2$ and $\eta\,M=2$--$4$. The lapse-weighted coupling, $p=1$, switches the shift driver off where the lapse collapses, and we use it for the simulations that form an apparent horizon; elsewhere $p=0$.

\subsection{Constraints}

In conformal variables, the constraints~\eqref{eq:con_H}--\eqref{eq:adm-con} read
\begin{align}
  \H &= \chi^2\tilde R+6\chi\,\tD^2\chi-12\,\tgam^{kl}\d_k\chi\,\d_l\chi
  \nonumber\\ &\quad
    +\tfrac34K^2-\tA_{ij}\tA^{ij}-3\rho=0\,,
  \nonumber\\
  \M^i &= \hD_j\tA^{ij}+\Delta^i{}_{jk}\tA^{jk}
    -\frac{4}{\chi}\tA^{ij}\d_j\chi
  \nonumber\\ &\quad
    -\tfrac34\tgam^{ij}\d_jK-\tfrac32\tgam^{ij}S_j=0\,,
  \nonumber\\
  \CE &= \hD_i\tE^i+\frac{\lamCS}{4}\,\hat\epsilon^{ijkl}B_{ij}B_{kl}=0\,,
  \nonumber\\
  \CB &= \d_{[i}B_{jk]}=0\,,
  \label{eq:BSSN_constraints}
\end{align}
together with $\CLam=\tLam^i-\Delta^i=0$ and the algebraic constraints $\CtA=\tgam^{ij}\tA_{ij}=0$ and $\Cdet=\det\tgam-\det\hgam=0$. The last two are re-imposed after every time step, while the others are monitored. In $\H$, $\tilde R=\tgam^{ij}\tilde R_{ij}$ is evaluated with $\tLam^k$ in the derivative term, as in the evolution, and $\tD^2\chi$ with $\Delta^k$.

\subsection{Non-coordinate frame}

Every term in the system above is a tensor, so the equations take the same form when all indices are projected onto the frame~\eqref{eq:noncoord_reference}, giving the frame variables $\epsilon_{(i)(j)}$, $a_{(i)(j)}$, $b^{(i)}$, $\lambda^{(i)}$, $\E^{(i)}$ and $\B_{(i)(j)}$ of Sec.~\ref{sec:BSSN}. Since $\hgam_{(i)(j)}=\eta_{(i)(j)}$, the conformal metric is $\tgam_{(i)(j)}=\eta_{(i)(j)}+\epsilon_{(i)(j)}$, and its inverse $\tgam^{(i)(j)}$ is the matrix inverse of $\eta_{(i)(j)}+\epsilon_{(i)(j)}$. The only non-tensorial ingredients are the partial derivatives and the connection coefficients of $\hgam_{ij}$, which must be rewritten rather than projected. Partial derivatives become derivatives along the frame vectors, $\d_{(i)}=\hu[i][j]\d_j$, which do not commute: $[\hu[i],\hu[j]]=C^{(k)}{}_{(i)(j)}\hu[k]$. Since $\hgam_{ij}$ is flat in the frame, its connection coefficients follow from the structure constants alone,
\begin{equation}
  \hGam^{(k)}{}_{(i)(j)}=\tfrac12\Big(C^{(k)}{}_{(i)(j)}
    -C_{(i)(j)}{}^{(k)}-C_{(j)(i)}{}^{(k)}\Big)\,,
\end{equation}
where $\hD_{\hu[i]}\hu[j]=\hGam^{(k)}{}_{(i)(j)}\hu[k]$ and frame indices are moved with $\eta_{(i)(j)}$ (in $C_{(i)(j)}{}^{(k)}$ the first index is lowered and the last raised); $\hD_{(i)}$ is evaluated with these coefficients. For the frame~\eqref{eq:gen_frame}, writing $\kappa_w=\tfrac12\d_{(\varrho)}\ln\hgam_{ww}$, $\kappa_\theta=\tfrac12\d_{(\varrho)}\ln\hgam_{\theta\theta}$ and $\d_{(\varrho)}=\hgam_{\varrho\varrho}^{-1/2}\d_\varrho$, the nonvanishing structure constants are
\begin{align}
  &C^{(w)}{}_{(\varrho)(w)}=-\kappa_w\,,\qquad
  C^{(\theta)}{}_{(\varrho)(\theta)}=C^{(\phi)}{}_{(\varrho)(\phi)}=-\kappa_\theta\,,
  \nonumber\\
  &C^{(\phi)}{}_{(\theta)(\phi)}=-\frac{\cot\theta}{\sqrt{\hgam_{\theta\theta}}}\,,\qquad
  C^{(w)}{}_{(\theta)(\phi)}=\frac{P_0}{R_w}\frac{\sqrt{\hgam_{ww}}}{\hgam_{\theta\theta}}\,,
\end{align}
the last one being present only for the charged \W-soliton. Since the evolved fields depend on $(t,\varrho)$ only, the $\cot\theta$ terms cancel identically, and the reduced equations for the variables listed in Sec.~\ref{sec:BSSN} follow by direct substitution. The coordinate singularities of the chart are now confined to $\kappa_w$, $\kappa_\theta$ and the twist term, which multiply regular frame components: at the bubble, $\kappa_w\sim1/\varrho$ always appears together with fields that vanish as $\varrho$ or in combinations that vanish when the bubble is smooth.

\section{Details on the numerical simulations}
\label{app:numerics}
In this appendix we provide details on our numerical simulations.

\subsection{Initial data}
\label{app:initialdata}
In all cases, we rescale $w$ by $R_w$ so as to have period $2\pi$, and we use the auxiliary functions
\begin{equation}
  g\equiv\sqrt{1+\varrho^2}\,,\qquad G\equiv1+g\,.
\end{equation}

\paragraph{Topological stars.} The regular radial coordinate is related to $r$ in Eq.~\eqref{eq:TS_metric} by
\begin{equation}
  \varrho^2=\frac{4r(r-\rB)}{\rB^2}\,,\qquad r=\frac{\rB}{2}\,G\,.
  \label{eq:regular_radius_TS}
\end{equation}
The initial data are time symmetric,
\begin{equation}
  \alpha=\sqrt{\frac{\mathcal{A}}{G}}\,,\qquad \beta^i=0\,,\qquad K_{ij}=0\,,
\end{equation}
with $\mathcal{A}\equiv G-2\rS/\rB$, and the spatial metric is diagonal, with
\begin{align}
  \gamma_{\varrho\varrho}&=\frac{\rB^2}{4}\,\frac{G^3}{g^2\mathcal{A}}\,,\qquad
  \gamma_{ww}=R_w^2\,\frac{\varrho^2}{G^2}\,,\nonumber\\
  \gamma_{\theta\theta}&=\frac{\gamma_{\phi\phi}}{\sin^2\theta}=\frac{\rB^2}{4}\,G^2\,.
  \label{eq:TS_ID}
\end{align}
The Maxwell fields are $E^i=0$ and $B_{\theta\phi}=P\sin\theta$. Near the bubble, $\gamma_{ww}\simeq R_w^2\varrho^2/4$ and $\gamma_{\varrho\varrho}\simeq\rB^2/(1-\rS/\rB)$. The absence of a conical singularity at $\varrho=0$ then reproduces the regularity condition~\eqref{eq:TS_regularity}, $R_w=2\rB/\sqrt{1-\rS/\rB}$.

\paragraph{Charged $\mathcal{W}$-solitons.} For the family~\eqref{eq:WS_charged_gen}, we define
\begin{equation}
  \varrho^2=\frac{(r-{\rB})(r-r_-)}{\mu^2}\,,\qquad r=2M+\mu\,g\,,
  \label{eq:regular_radius_WS}
\end{equation}
where $r_\pm=2M\pm\mu$ and $\mu=\sqrt{4M^2-2Q^2}$, so that $\Sigma=\mu^2\varrho^2$. We also introduce
\begin{align}
  \mathcal{D}&\equiv r^2-q^2\,,\qquad
  \mathcal{P}\equiv H\mathcal{D}=\mathcal{D}-2s_\alpha^2\left(2Mr-q^2\right),\nonumber\\
  \mathcal{G}&\equiv Mr^2-q^2(r-M)\,,
\end{align}
with $q\equiv\sqrt2\,Q$, $c_\alpha\equiv\cos\alpha$ and $s_\alpha\equiv\sin\alpha$. The neutral family~\eqref{eq:WS_metric}--\eqref{eq:WS_neutral} is recovered for $Q=0$. Since the solutions carry Kaluza--Klein momentum, the shift has a component along the fiber, $\beta^w=\varpi/R_w$. The lapse and the covariant shift are
\begin{equation}
  \alpha=\sqrt{\frac{\mathcal{P}}{\mathcal{D}}}\,,\qquad
  \frac{\beta_w}{R_w}=\frac{\beta_\phi}{P_0\cos\theta}=\frac{\varpi\Delta}{H^2}\,.
\end{equation}
The spatial metric is
\begin{align}
  \gamma_{\varrho\varrho}&=\frac{\mathcal{P}}{g^2}\,,\qquad
  \gamma_{\theta\theta}=\mathcal{P}\,,\qquad
  \gamma_{ww}=\frac{R_w^2\Delta}{H^2}\,,\nonumber\\
  \gamma_{w\phi}&=\frac{R_w\Delta}{H^2}P_0\cos\theta\,,\nonumber\\
  \gamma_{\phi\phi}&=\mathcal{P}\sin^2\theta+\frac{\Delta}{H^2}P_0^2\cos^2\theta\,,
\end{align}
and the only nonvanishing components of the extrinsic curvature are
\begin{equation}
  K_{w\varrho}=\frac{R_w}{P_0\cos\theta}K_{\phi\varrho}=\frac{\gamma_{ww}\,\partial_\varrho\beta^w}{2\alpha}\,,
\end{equation}
so that $K=0$. The Maxwell fields are
\begin{align}
  E^\varrho&=-\frac{2q\,s_\alpha^2c_\alpha\,\mu^3\varrho^3g}{\mathcal{P}^{5/2}\mathcal{D}^{1/2}}\,,\qquad
  B_{\theta\phi}=\frac{2q\,c_\alpha^2s_\alpha\,\mu^2\varrho^2}{\mathcal{P}}\sin\theta\,,\nonumber\\
  \frac{B_{\varrho w}}{R_w}&=\frac{B_{\varrho\phi}}{P_0\cos\theta}=-\frac{4s_\alpha c_\alpha\,\mu\varrho\,\mathcal{G}}{g\,\mathcal{P}^2}\,.
  \label{eq:chargedWsol_ID}
\end{align}

\paragraph{Axionic topological stars.} For the solutions~\eqref{eq:axTS_metric}--\eqref{eq:axTS_gauge}, we define $\varrho$ through
\begin{equation}
  \frac{\varrho^2}{G^2}=\frac{S(r)}{S_\infty}\,,
  \label{eq:regular_radius_axTS}
\end{equation}
which reduces to Eq.~\eqref{eq:regular_radius_TS} for $c=0$. Instead of inverting $r(\varrho)$, we integrate Eqs.~\eqref{eq:axTS_T}--\eqref{eq:axTS_constraint} again, with $\varrho$ as independent variable and $\{r,\partial_\varrho r, T, \partial_\varrho T, N\}$ as unknowns. The integration starts at $\varrho_0$ such that $\varrho_0^2/G(\varrho_0)^2=S({{R_b}}+\delta r)/S_\infty$, with $\delta r=10^{-10}$. Using $dr/d\varrho=2\varrho S_\infty/(gG^2S')$, the time-symmetric initial data read
\begin{align}
  &\alpha=\sqrt{\frac{T}{T_\infty}}\,,\qquad \beta^i=0\,,\qquad K_{ij}=0\,,\nonumber\\
  &\gamma_{\varrho\varrho}=\frac{4\lambda^2S_\infty}{g^2G^2S'^2N}\,,\qquad
  \gamma_{ww}=\frac{R_w^2\varrho^2}{G^2}\,,\nonumber\\
  &\gamma_{\theta\theta}=\frac{\gamma_{\phi\phi}}{\sin^2\theta}=\lambda^2r^2\,,\nonumber\\
  &E^i=0\,,\qquad B_{\theta\phi}=\lambda P\sin\theta\,,\nonumber\\
  &B_{\varrho w}=\frac{R_w\,c}{r^2\sqrt{TNS_\infty}}\,\frac{dr}{d\varrho}\,,
  \label{eq:axionTS_ID}
\end{align}
where $S'=dS/dr$ and $\lambda$ is a rescaling factor we introduce to rescale to unit-mass solutions. As discussed in Sec.~\ref{sec:solitons}, the electric field vanishes because $\lamCS=0$.

\subsection{Constraint-satisfying perturbations}
\label{app:initialpert}
We consider two types of perturbations.

\emph{Scalar shell.} We add an initially static ($K_\xi=0$) scalar wave packet,
\begin{equation}
  \xi(\varrho)=\frac{\xi_0}{2}\Big[e^{-(\varrho-\varrho_0)^2/\sigma^2}+e^{-(\varrho+\varrho_0)^2/\sigma^2}\Big]\,,
  \label{eq:xi_perturbation}
\end{equation}
which is reflected about the bubble so that $\xi$ is even in $\varrho$. We typically take $\varrho_0=0$, and we vary $\sigma\in\{0.2,0.5,1\}$ and $\xi_0\in\{0.01,0.5,1\}$ to check that our results are robust in both the linear and the nonlinear regime.

\emph{Circle deformation.} We rescale the proper length of the circle, $\gamma_{ww}\to(1+\delta)\gamma_{ww}$, with
\begin{equation}
  \delta(\varrho)=\delta_0\left(\frac{\varrho}{\sigma}\right)^2e^{-\varrho^2/\sigma^2}\,.
  \label{eq:circle_perturbation}
\end{equation}
Since $\delta=\mathcal{O}(\varrho^2)$, the deformation itself does not change the bubble radius. A deformation with $\delta(0)\neq0$ would change the rate at which the circle closes and introduce a conical defect, so we use a shell around the bubble rather than a bump on it. We also tested rescalings of the magnetic flux, $P\to\lambda_PP$, and of the axion flux at the bubble. They lead to the same qualitative behavior as the circle deformation, and we do not discuss them further.

\emph{Hamiltonian constraint.} The perturbation is added to the background to give a seed metric $\mathring\gamma_{ij}$. We then rescale the spatial metric, $\gamma_{ij}=\Psi^2\mathring\gamma_{ij}$. In four spatial dimensions, this is the conformal rescaling for which the scalar curvature contains no gradient terms in $\Psi$. We take a time-symmetric slice, $K=0$ and $\partial_t\xi=0$. For the charged $\mathcal{W}$-soliton, whose background has $\bar K=0$ but $\bA_{ij}\neq0$, we use the York scaling $A^{ij}=\Psi^{-6}\mathring A^{ij}$. The densitized electric field and the magnetic fluxes are held fixed. The momentum, Gauss and Bianchi constraints then hold for any $\Psi$, and the magnetic charge is unchanged. The Hamiltonian constraint reduces to the Lichnerowicz equation 
\begin{align}
  &\mathring\Delta\Psi-\frac16\Psi\Big[\mathring R-\tfrac12(\mathring\partial\xi)^2-3\left(\mathring\rho_B\Psi^{-2}+\mathring\rho_E\Psi^{-4}\right)\nonumber\\
  &\qquad-\mathring A_{ij}\mathring A^{ij}\Psi^{-6}\Big]=0\,,
  \label{eq:lichnerowicz}
\end{align}
where $\mathring\Delta$, $\mathring R$, $\mathring A_{ij}$ and $\mathring\rho_{E,B}$ are the Laplacian, scalar curvature, traceless extrinsic curvature and electromagnetic energy densities of the seed. For the unperturbed background, $\Psi=1$ solves Eq.~\eqref{eq:lichnerowicz}, since $\bar R=\bA_{ij}\bA^{ij}+3(\bar\rho_E+\bar\rho_B)$.

For the scalar shell, the seed coincides with the background. Using the proper radial coordinate, $\bgam_{\varrho\varrho}=1$, we have
\begin{equation}
  \mathring\Delta\Psi=\Psi''+\tau\,\Psi'\,,\qquad \tau\equiv\left[\ln\!\left(\bgam_{\theta\theta}\sqrt{\bgam_{ww}}\right)\right]',
\end{equation}
and $\mathring R=\bar R$, $\mathring A_{ij}=\bA_{ij}$, $\mathring\rho_{E,B}=\bar\rho_{E,B}$. The only new source is the scalar gradient energy.

For the circle deformation, the seed differs from the background only in $\mathring\gamma_{ww}=e^{2\eta}\bgam_{ww}$, with $\eta\equiv\frac12\ln(1+\delta)$. Then
\begin{align}
  \mathring\Delta\Psi&=\Psi''+(\tau+\eta')\Psi'\,,\\
  \mathring R&=\bar R-2\left[\eta''+\eta'^2+2\eta'\left(\ln\sqrt{\bgam_{\theta\theta}\bgam_{ww}}\right)'\right],
\end{align}
while $\mathring A_{ij}\mathring A^{ij}=\bA_{ij}\bA^{ij}/(1+\delta)^2$,
$\mathring\rho_E=\tfrac12\bgam_{\varrho\varrho}(\bar E^\varrho)^2/(1+\delta)$, and
$\mathring\rho_B=\tfrac12\left[\bar B_{\theta\phi}\bar B^{\theta\phi}
+\bar B_{\varrho w}\bar B^{\varrho w}/(1+\delta)\right]$.
Here the source is the change in the intrinsic curvature and in the energy of the $(\varrho,w)$ sector.

In both cases, we solve Eq.~\eqref{eq:lichnerowicz} by shooting on $\Psi$, imposing regularity at the bubble, $\Psi'(0)=0$, and the asymptotic falloff $\Psi\to1$ through a Robin condition at the outer boundary. The resulting initial data satisfy the continuum Hamiltonian constraint up to the tolerance of the numerical integration, so the violation measured on the grid is dominated by truncation error and converges away with resolution (see Fig.~\ref{fig:convergence_ham}).

\subsection{Convergence of the simulations}

Since the code uses fourth-order finite differences in space and time, we check that the numerical error decreases at fourth order, by repeating representative simulations at three resolutions, $d\varrho=\lbrace0.4,0.2,0.1\rbrace$ on the coarsest grid level, each finer level halving the spacing of the previous one. We test the evolved fields, the constraints, the regularity of the bubble, and the physical observables.

\begin{figure}[ht!]
  \centering
  \includegraphics[width=\columnwidth]{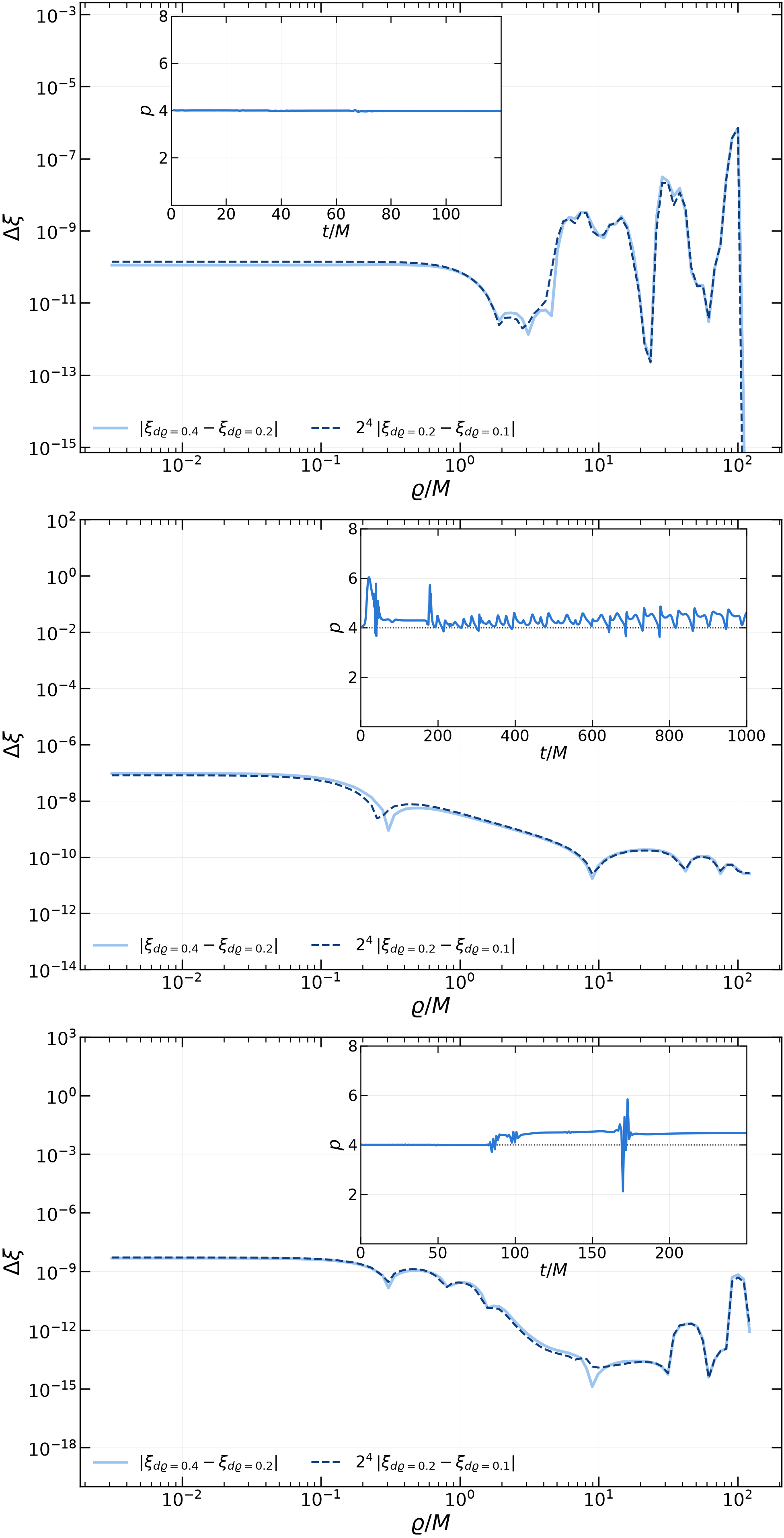}
  \caption{Fourth-order convergence of the scalar field for a first-kind TS ($\xi_0=1$, top), a second-kind TS ($\xi_0=0.01$, middle) and an axionic TS ($\xi_0=0.01$, bottom). Main panels: differences between resolutions, $|\xi_{0.4}-\xi_{0.2}|$ and $2^4|\xi_{0.2}-\xi_{0.1}|$ (subscripts denote $d\varrho$), versus $\varrho/M$ at $t=100M$ (top and bottom) and $t=500M$ (middle); their overlap indicates fourth-order convergence. Insets: measured convergence order versus time.}
  \label{fig:convergence_xi}
\end{figure}

\emph{Evolved fields.} We consider three representative cases: a first-kind TS with a strongly nonlinear scalar shell, $\xi_0=1$, a second-kind TS with $\xi_0=0.01$, and an axionic TS with $\xi_0=0.01$. In all three, the differences between consecutive resolutions of the scalar field, $|\xi_{d\varrho=0.4}-\xi_{d\varrho=0.2}|$ and $2^4|\xi_{d\varrho=0.2}-\xi_{d\varrho=0.1}|$, overlap over the whole grid, and the measured convergence order remains close to four throughout the evolution (Fig.~\ref{fig:convergence_xi}).

\emph{Radiation.} At each retarded time $u$, we Richardson-extrapolate the waveforms, already extrapolated to $R_{\rm ext}\to\infty$, using the two finest resolutions, $h_f=h_c/2$:
\begin{equation}
    y_\infty = y_f + \frac{y_f - y_c}{2^p - 1}\,,
\end{equation}
with $p=4$ the formal order of the scheme. The correction term $(y_f-y_c)/(2^p-1)$ serves as the error estimate. With three resolutions, the measured convergence order is $\log_2\left(\lVert y_{h} - y_{h/2}\rVert/\lVert y_{h/2} - y_{h/4}\rVert\right)$, with $\lVert\cdot\rVert$ the rms over a window in $u$.

\begin{figure}[ht!]
  \centering
  \includegraphics[width=\columnwidth]{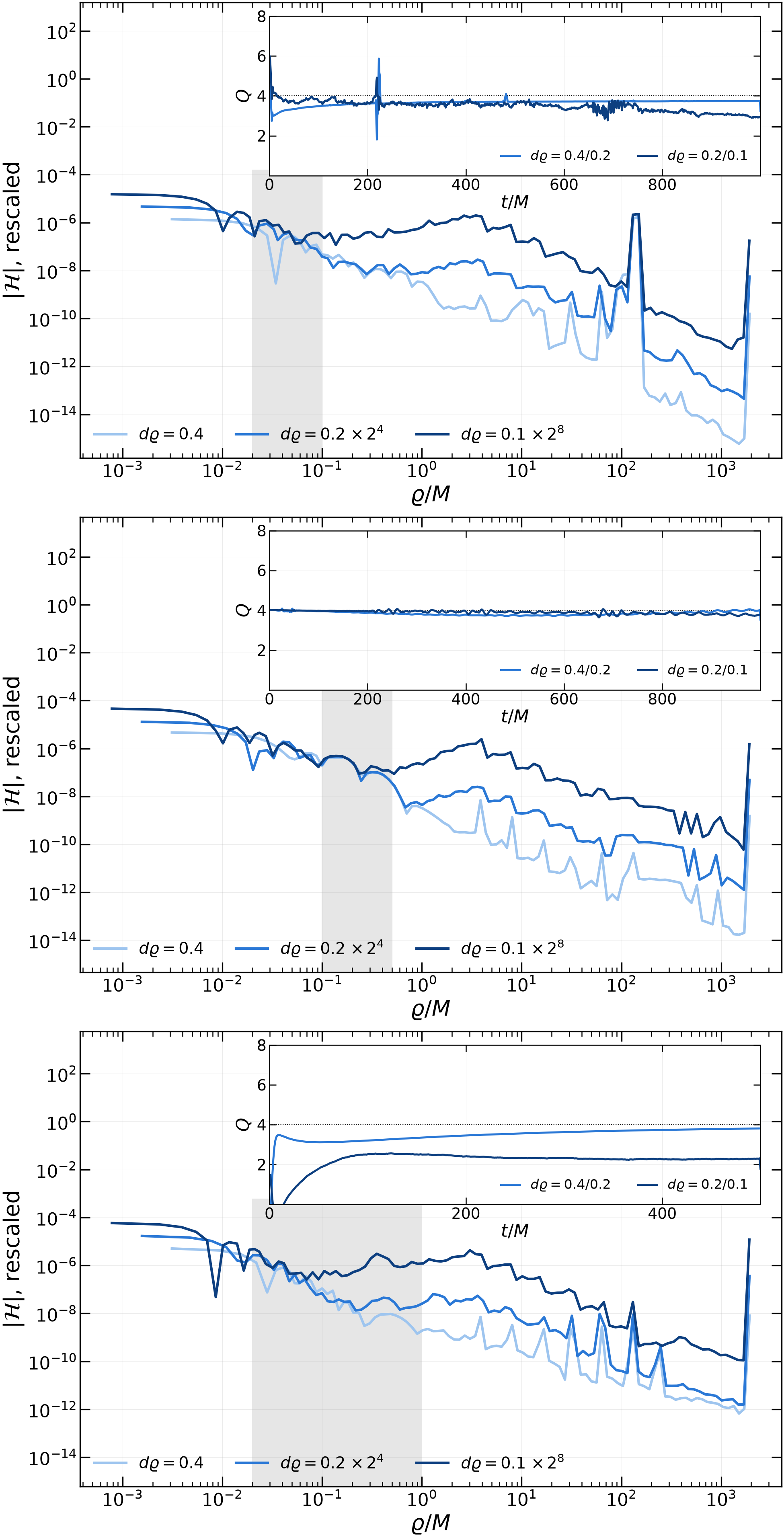}
  \caption{Convergence of the Hamiltonian constraint for the same runs as in Fig.~\ref{fig:convergence_xi}: first-kind TS ($\xi_0=1$, top), second-kind TS ($\xi_0=0.01$, middle) and axionic TS ($\xi_0=0.01$, bottom). Main panels: constraint violation versus radius for coarsest-level spacings $d\varrho=0.4$, $0.2$ and $0.1$, each with seven refinement levels. Insets: measured convergence order versus time, consistent with fourth order. For the axionic TS, whose background is itself integrated numerically, the finest resolutions reach a floor set by the tolerance of that integration.}
  \label{fig:convergence_ham}
\end{figure}

\emph{Constraints.} For the same simulations, the violation of the Hamiltonian constraint converges to zero at fourth order (Fig.~\ref{fig:convergence_ham}). This holds already at $t=0$: the perturbed initial data solve the continuum constraints, nonlinearly, up to the tolerance of the numerical integration and shooting, and what remains on the grid is truncation error, until this drops to the level of that tolerance. The circle-deformation initial data behave in the same way: for the charged \W-soliton, the Hamiltonian, momentum and Gauss constraints at $t=0$ all converge at fourth order.

\emph{Regularity at the bubble.} The smoothness of the bubble requires the conformal metric and traceless extrinsic curvature to be isotropic in the $(\varrho,w)$ plane at $\varrho=0$, $\epsilon_{\varrho\varrho}=\epsilon_{ww}$ and $a_{\varrho\varrho}=a_{ww}$, the first condition being the absence of a conical defect. These conditions are not imposed by the parity boundary conditions, which only fix the behavior of each field under $\varrho\to-\varrho$. We verified that they hold up to truncation error, converging at fourth order. For the second-kind TS, the largest violation of $\epsilon_{\varrho\varrho}=\epsilon_{ww}$ at the bubble over the whole evolution is $2.9\times10^{-6}$, $1.8\times10^{-7}$ and $1.1\times10^{-8}$ at the three resolutions, converging to zero at fourth order, and it decreases during the evolution. The axionic TS behaves the same way.

\begin{figure}[ht!]
  \centering
  \includegraphics[width=0.98\columnwidth]{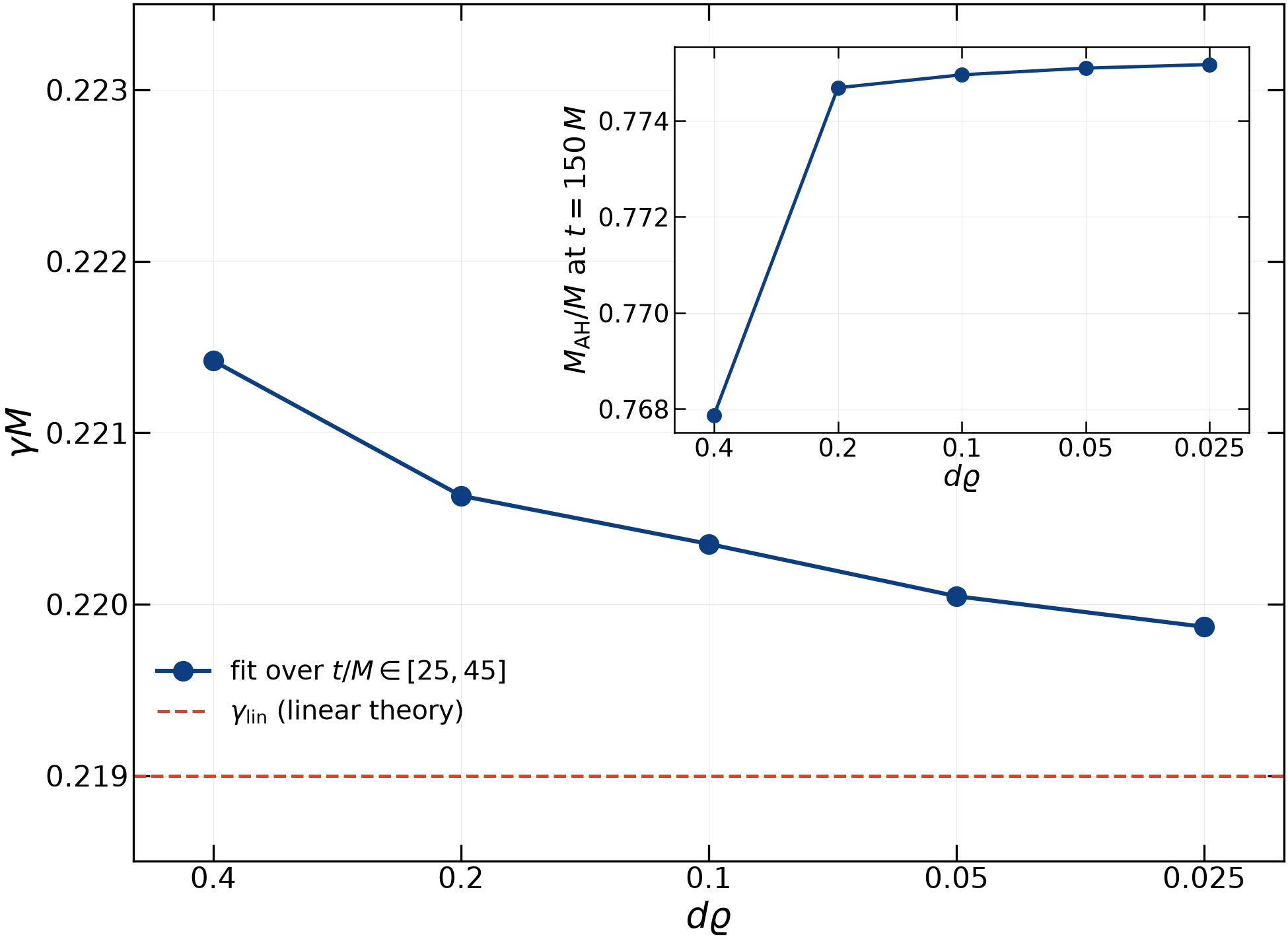}
  \caption{Convergence test: neutral ${\cal W}$-soliton instability. Main plot shows the convergence of the instability timescale as measured from the exponential growth of the bubble size. The inset shows the convergence of the end-state horizon mass, $M_{\rm AH}$.}
  \label{fig:convergence_instability}
\end{figure}

\emph{Physical observables.} The growth rate of the neutral \W-soliton instability, measured from the exponential growth of the perturbation over $25\le t/M\le45$, converges with resolution from $\gamma M=0.2214$ at $d\varrho=0.4$ to $\gamma M=0.2199$ at $d\varrho=0.025$, approaching the value from linear theory, $\gamma M=0.219$ (Fig.~\ref{fig:convergence_instability}). The mass of the apparent horizon that forms in the collapse, $M_{\rm AH}/M=0.775$, is converged to $10^{-4}$. For the charged \W-soliton, the growth rate $\gamma M=0.281$ converges at fourth order. 

\section{Linear perturbation equations of the $\mathcal{W}$-soliton}\label{app:Wsol_linear}
In this appendix we collect some technical results about the linear stability analysis of ${\cal W}$-solitons.
\subsection{Neutral $\mathcal{W}$-soliton}

Linear, spherically symmetric ($\ell=0$) and $w$-independent perturbations of the neutral $\mathcal{W}$-soliton can be written using an extended Regge--Wheeler gauge as
\begin{align}
    \begin{split}\label{eq:l0_lin_pert_metric}
        g_{ab} &= \Bar{g}_{ab} + h_{ab} \,,
    \end{split}\\
    \begin{split}\label{eq:l0_lin_pert_axion}
        A_b &= \Bar{A}_b + \delta A_b \,,
    \end{split}
\end{align}
where $\Bar{g}_{ab}$ and $\Bar{A}_b$ denote the background metric and axion field, respectively, while
\begin{align}
\begin{split}\label{eq:h_l0_neutral}
    h_{ab}=\left(
        \begin{array}{ccccc}
           f_S H_0(r) & H_4(r) & 0 & 0 & 0 \\
            H_4(r) &  f_B / f_S^2 \, H_3(r) & 0 & 0 & 0 \\
           0 & 0 & f_S/f_B \, H_2(r) & 0 & 0 \\
           0 & 0 & 0 & 0 & 0 \\
           0 & 0 & 0 & 0 & 0
        \end{array}
        \right) e^{-i \omega t} \,,
\end{split}
\end{align}
and
\begin{equation}\label{eq:delta_A_l0_neutral}
    \delta A_{b} = (a_0(r), a_2(r), a_1(r), 0 , 0) \, e^{-i \omega t} \,.
\end{equation}
If we denote the Einstein and Maxwell linearized perturbation equations as $\delta \mathcal{E}_{ab} = 0$ and $\delta J_a=0$, the equations for the dynamical degrees of freedom, $H_3$ and $a_2$, are given by $\delta \mathcal{E}_{ww} = 0$ and $\delta J_w=0$. 
After using the remaining equations to derive constraints on the other perturbations and employing a convenient field redefinition
\begin{align}
    \begin{split}\label{eq:field_redefs_neutral}
        H_3(r) & \equiv \frac{2(1+3 f_B) \sqrt{(f_S - f_B)(1-f_S)}}{(1-f_B)(1+f_S)} \hat{a}_2 \\
        & \hspace{1cm} + \frac{2[f_S - (2-f_S)f_B]}{(1-f_B)(1+f_S)f_B}\hat{H}_3 \\
        a_2(r) & \equiv \frac{f_B[(3+f_B)f_S-3f_B-1]}{(1-f_B)(1+f_S)f_S} \hat{a}_2 \\
        & \hspace{1cm} - \frac{2\sqrt{(f_S - f_B)(1-f_S)}}{(1-f_B)(1+f_S)f_S} \hat{H}_3 \,,
    \end{split}
\end{align}
the two coupled equations for $H_3$ and $a_2$ decouple into master equations for $\hat{H}_3$ and $\hat{a}_2$, which do not depend on $r_S$:
\begin{align}
    \begin{split}\label{eq:master_hatH3_neutral}
        \partial_r^2 \hat{H}_3 &+ \frac{[1+f_B(9f_B-2)]}{r f_B(1+3f_B)} \partial_r \hat{H}_3 \\
        &+ \frac{1}{r^2}\left( 1 + \frac{3+r^2 \omega^2}{f_B} - \frac{16}{1+3 f_B} \right)\hat{H}_3 = 0 \,,
    \end{split}\\
    \begin{split}\label{eq:master_hata2_neutral}
        \partial_r^2 \hat{a}_2 &+ \frac{2}{r f_B} \partial_r \hat{a}_2 + \frac{\omega^2}{f_B} \hat{a}_2 = 0 \,.
    \end{split}
\end{align}
Eq.~\eqref{eq:master_hata2_neutral} can be solved analytically to find the mode frequencies after imposing the desired boundary conditions, namely regularity at the cap and outgoing wave at infinity. 
If we consider the change of variables $z = - 2 i \omega (r-r_B)$ and the ansatz $\hat{a}_2 = e^{i \omega (r-r_B)} y(z)$, the equation becomes the Kummer differential equation \cite{Slater1964Kummer} 
\begin{equation}
   z \, \partial_z^2 y(z) + (b-z) \partial_z y(z) - a \, y(z) = 0 \,,
\end{equation}
with $b=2$ and $a=1- i \omega r_B /2$.
The solution of the equation, compatible with the boundary condition at infinity, is the confluent hypergeometric function $U(a,2,z)$, that for large values of $z$ behaves as $U(a,2,z) \sim z^{-a}$, namely in terms of the original perturbation $\hat{a}_2(r) \sim e^{i \omega (r-r_B)} (r-r_B)^{-1 + i \omega r_B/2}$, with the correct Frobenius exponent. 
The behavior of $U(a,2,z)$ near the cap $z=0$ is $U(a,2,z) \sim (\Gamma(a)z)^{-1}$, that in order to be regular requires $1/\Gamma(a) = 0$, i.e. $a=-n$, with $n$ a non-negative integer. 
This condition yields the frequencies $\omega$
\begin{equation}\label{eq:modes_hata2_neutral}
    \omega_n = -\frac{2i(n+1)}{r_B} \,,
\end{equation}
showing the linear stability of the related modes.
Conversely, Eq.~\eqref{eq:master_hatH3_neutral}, after the field redefinition $\hat{H}_3 (r) \equiv (1+3 f_B)\varphi(r)/r$, is equivalent to Eq.~(40) of~\cite{Dima:2024cok} with $r_S = 0$, corresponding to the $\ell=0$ linear perturbation equation of the static Kaluza--Klein bubble.
Therefore, the neutral $\mathcal{W}$-soliton shares the same instability as the static Kaluza--Klein bubble, as stated in the main text.

\subsection{Charged $\mathcal{W}$-soliton}

Let us consider the charged $\mathcal{W}$-soliton with $\alpha=\pi/4$, for which all the charges are equal in magnitude, and adopt the form given in Ref.~\cite{Dima:2025tjz}, which differs from the one of Ref.~\cite{Chakraborty:2025ger} by the gauge shift $\cos\theta \to 1+\cos\theta$.
In this case a rotation of the sphere also shifts $w$, leaving the one-form $dw+P_0(1+\cos\theta)d\phi$ unchanged. As a consequence, the $\ell=0$ ansatz contains an explicit dependence on $\theta$, thus preserving the angular form of the background
\begin{align}
\begin{split}\label{eq:h_l0}
    h_{ab}=\left(
        \begin{array}{ccccc}
          -\Bar{g}_{tt} H_0 & H_4 & 0 & 0 & f(\theta) H_4 \\
            H_4 & \Bar{g}_{ww} H_3 & 0 & 0 & \Bar{g}_{ww} f(\theta) H_3 \\
           0 & 0 & \Bar{g}_{rr} H_2 & 0 & 0 \\
           0 & 0 & 0 & 0 & 0 \\
           f(\theta) H_4 & \Bar{g}_{ww} f(\theta) H_3 & 0 & 0 & \Bar{g}_{ww} f(\theta)^2 H_3
        \end{array}
        \right) \\
        e^{-i \omega t} \,,
\end{split}
\end{align}
and
\begin{equation}\label{eq:delta_A_l0}
    \delta A_{b} = (a_0, a_2, a_1, 0 , f(\theta) a_2) \, e^{-i \omega t} \,,
\end{equation}
with $f(\theta) = P_0(1+\cos\theta)$.
The functions $\Bar{g}_{tt}(r)$, $\Bar{g}_{ww}(r)$ and $\Bar{g}_{rr}(r)$ are the associated components of the background metric. 
The equations for the dynamical degrees of freedom, $H_3$ and $a_2$, given by $\delta \mathcal{E}_{ww} = 0$ and $\delta J_w=0$, can be decoupled with
\begin{align}
    \begin{split}\label{eq:field_redefs}
        H_3(r) &\equiv \frac{2}{1+f_M} \biggl\{ \frac{f_m-f_M}{2f_M-f_m} \hat{H}_3(r) \\
        & \hspace{2cm} - \left[ f_m -f_M (2+f_m) \right] \hat{a}_2(r) \biggr\} \,, \\
        a_2 (r) &\equiv \frac{f_m \left[ (2f_M-f_m)(1-f_M)\hat{a}_2 (r) -\hat{H}_3 (r) \right]}{f_M(1+f_M)} \,,
    \end{split}
\end{align}
that gives the following master equations
\begin{align}
    \begin{split}\label{eq:maste_hatH3_charged}
        [\partial_r^2 + P_H(r) \partial_r + U_H(r,\omega)]\hat{H}_3 &= 0\,,
    \end{split}\\
    \begin{split}\label{eq:maste_hata2_charged}
        [\partial_r^2 + P_a(r) \partial_r + U_a(r,\omega)]\hat{a}_2 &= 0\,,
    \end{split}
\end{align}
where
\begin{align}
    \begin{split}
        P_H &= \frac{2}{r} \left[ 1 + \frac{2}{f_m} +f_M \left( \frac{1}{2f_M-f_m} + \frac{6}{f_m-f_M(2+f_m)} \right) \right] \,, \\ 
        U_H &= -\omega^2 +\frac{2}{r^2} \left[ \frac{1+f_M +r^2 \omega^2 f_M}{2f_M - f_m} - \frac{2}{f_m} +\frac{6(1-f_M)}{f_m - f_M (2+f_m)} \right] \,, \\
        P_a &= \frac{2}{r} \left( \frac{1}{f_m} -2 -\frac{2 f_M}{f_m -2f_M} \right) \,, \\
        U_a &= \frac{4 f_M (f_m + f_m^2 -2) + f_m [4+f_m(2+(r^2 \omega^2 -6)f_m)]}{r^2 (2f_M - f_m) f_m^2} \,,
    \end{split}
\end{align}
and
\begin{equation}
    f_M = 1- \frac{2M}{r} \,, \hspace{1cm} f_m = 1-\frac{2P_0^2}{r^2} \,.
\end{equation}
In the $P_0=0$ limit the equations above coincide with Eqs.~\eqref{eq:master_hatH3_neutral}--\eqref{eq:master_hata2_neutral} for $r_B = 2 r_S$. 
We compute the mode frequencies by solving the decoupled master equations using the methods described in Refs.~\cite{Dima:2024cok,Dima:2025zot,Dima:2025tjz}; the dominant growth rate is shown in Fig.~\ref{fig:universality_instabilty} as a function of $r_S/r_B$.


\end{document}